\def\APODPreprintAuthorList{Ruichen Xu, Siyao Wang, Chloe Ho, Georgios Kementzidis, Haochun Wang, Jingxiang Qu, Jiacheng Qiu, Fang Wan, Wenhan Gao, Tian Xie, Yi Liu, Yuefan Deng}
\def\APODPreprintAuthors{%
  \name Ruichen Xu\textsuperscript{1}, Siyao Wang\textsuperscript{2}, Chloe Ho\textsuperscript{1,\(\dagger\)}, Georgios Kementzidis\textsuperscript{1},\\
  \name Haochun Wang\textsuperscript{1}, Jingxiang Qu\textsuperscript{1}, Jiacheng Qiu\textsuperscript{1}, Fang Wan\textsuperscript{1},\\
  \name Wenhan Gao\textsuperscript{1}, Tian Xie\textsuperscript{3}, Yi Liu\textsuperscript{1}, and Yuefan Deng\textsuperscript{1}\\
  \normalfont\small \textsuperscript{1}Stony Brook University \quad \textsuperscript{2}University of California, Davis\\
  \textsuperscript{3}University of Minnesota Twin Cities \quad \textsuperscript{\(\dagger\)}Present address: Princeton University}
\documentclass[10pt]{article}
\ifdefined\pdfminorversion\pdfminorversion=7\fi
\PassOptionsToPackage{table}{xcolor}
\usepackage[preprint]{tmlr}
\usepackage[utf8]{inputenc}
\usepackage[T1]{fontenc}
\usepackage{amsmath,amssymb,amsfonts,mathtools,bm,amsthm}
\usepackage{booktabs,tabularx,array,multirow}
\usepackage{graphicx}
\usepackage{tikz}
\usetikzlibrary{arrows.meta}
\usepackage{float}
\usepackage{algorithmic}

\newfloat{algorithm}{tbp}{loa}
\floatname{algorithm}{Algorithm}
\floatstyle{ruled}\restylefloat{algorithm}
\usepackage{microtype}
\usepackage{xcolor}
\usepackage{url,xspace,hyperref}
\usepackage{placeins}
\hypersetup{hidelinks,pdftitle={Observation Scheduling and Physical Correction for Partial Differential Equations with Sparse Data}}
\hypersetup{pdfauthor={\APODPreprintAuthorList}}
\newcommand{\APOD}{\textsc{APOD}\xspace}
\newcommand{\DiffPDE}{\textsc{DiffusionPDE}\xspace}

\newcommand{\norm}[1]{\left\lVert#1\right\rVert}

\definecolor{apodTint}{HTML}{FFF2E8}
\definecolor{apodBlue}{HTML}{234E70}
\definecolor{draftGray}{HTML}{F1F3F5}
\newcommand{\obsproj}{P}
\newcommand{\freeproj}{P^{\perp}}
\newcommand{\targetproj}{P_{\mathrm{tar}}}
\newcommand{\stopgrad}{\operatorname{sg}}
\newcommand{\qeval}{q_i^{\mathrm{eval}}}
\newcommand{\zraw}{z_i^{\mathrm{raw}}}
\newcommand{\zcond}{z_i^{\mathrm{cond}}}

\definecolor{apodInk}{HTML}{203442}
\definecolor{apodZero}{HTML}{919191}
\DeclareRobustCommand{\apodzerokey}{\textcolor{apodZero}{\rule{4.4bp}{4.4bp}}}
\definecolor{apodMuted}{HTML}{485C68}
\definecolor{apodRule}{HTML}{CCD5D8}
\definecolor{apodTableRule}{HTML}{4B606C}
\definecolor{apodObservation}{HTML}{116676}
\definecolor{apodPhysics}{HTML}{764667}
\definecolor{apodPhysicsPaper}{HTML}{F6F2F5}
\definecolor{apodRow}{HTML}{F0F4F4}
\definecolor{apodMethodTint}{HTML}{F0EAF0}
\definecolor{apodDown}{HTML}{CEE6E4}
\definecolor{apodDownStrong}{HTML}{93C6C4}
\definecolor{apodUp}{HTML}{EBCBD0}
\definecolor{apodUpStrong}{HTML}{DBA0AA}
\definecolor{apodUnclear}{HTML}{E8E3EC}
\definecolor{apodInactive}{HTML}{F1F2F2}
\definecolor{apodClassLow}{HTML}{D9E6EE}
\definecolor{apodClassHigh}{HTML}{285371}
\definecolor{apodMisclassified}{HTML}{A53F50}

\tikzset{
  apod label/.style={text=apodInk,font=\fontsize{8.4bp}{9.6bp}\selectfont},
  apod group/.style={text=apodInk,font=\fontsize{9.0bp}{10.2bp}\selectfont\bfseries},
  apod rule/.style={draw=apodRule,line width=1.2bp},
  apod badge/.style={fill=apodInk,text=white,rounded corners=1.6bp,
    minimum width=12bp,minimum height=12bp,inner sep=0pt,outer sep=0pt,
    font=\fontsize{9bp}{10bp}\selectfont\bfseries}
}
\newcommand{\apodpanelheading}[4]{%
  \node[apod badge] at (#1+6,#2) {#3};
  \node[anchor=west,text=apodInk,font=\fontsize{10.5bp}{12bp}\selectfont\bfseries]
    at (#1+17,#2) {#4};}

\definecolor{apodTableGray}{gray}{0.95}
\newcommand{\apodtablesetup}{%
  \rmfamily\normalsize
  \setlength{\tabcolsep}{4.5pt}%
  \renewcommand{\arraystretch}{1.10}%
  \setlength{\heavyrulewidth}{0.08em}%
  \setlength{\lightrulewidth}{0.05em}%
  \setlength{\cmidrulewidth}{0.03em}%
}
\newcommand{\apodtablehead}[1]{{\bfseries\boldmath #1}}
\newcommand{\apodownrow}{\rowcolor{apodTableGray}}
\newcommand{\apodowncell}{\cellcolor{apodTableGray}}
\newcommand{\apodtablenote}{\rmfamily\normalsize}

\colorlet{apodComparisonTint}{apodMethodTint}
\newcommand{\apodcomparisonsetup}{%
  \ifdefined\apodcomparisonactive\else
    \par\vspace{2.5pt}\def\apodcomparisonactive{1}%
  \fi
  \apodtablesetup\rmfamily\small
  \setlength{\tabcolsep}{4pt}%
  \renewcommand{\arraystretch}{1.13}%
  \renewcommand{\apodownrow}{\rowcolor{apodComparisonTint}}%
  \renewcommand{\apodowncell}{\cellcolor{apodComparisonTint}}%
  \renewcommand{\apodtablenote}{\rmfamily\small}}

\theoremstyle{plain}
\newtheorem{theorem}{Theorem}[section]
\newtheorem{lemma}[theorem]{Lemma}
\newtheorem{proposition}[theorem]{Proposition}

\theoremstyle{definition}

\theoremstyle{remark}

\title{Observation Scheduling and Physical Correction\\for Partial Differential Equations with Sparse Data\thanks{The authors used ChatGPT for prose, derivation checks and figures, Claude to help write and run supplementary experiment scripts, and Codex for typesetting and consistency checks.}}
\author{\APODPreprintAuthors}
\begin{document}
\maketitle
\begin{abstract}
Sparse measurements of a flow's final state constrain its initial condition through the governing partial differential equation (PDE). In Adaptive PDE--Observation Diffusion (APOD), the sensor loss guides the noisy state through the frozen DiffusionPDE denoiser. APOD moves a copy of the denoised prediction toward the observations and projects the residual gradient onto its unmeasured entries. At matched output stages, changing the sensor-weight schedule accounts for nearly all of APOD's mean error reduction over our implementation of the released sampler in both directions of Darcy and bounded flow, and in Poisson and Helmholtz inversion. Physical correction makes its clearest contribution to recovering initial vorticity in periodic flow. On the raw denoiser path, replacing the released terminal-field penalty with a differentiable rollout changes mean error little at either tested weight. Using the same rollout in a projected update lowers mean initial-field error relative to disabling correction, in both orders of anchoring and correction. On the four forward tasks with a common solver, mean solution error is lower with the selected interpolant than with either sampler's input.
\end{abstract}

\section{Introduction}
\label{sec:introduction}

Suppose sensors record a flow's vorticity at its final time $T$. We seek the initial field $\omega_0$ and the complete terminal field $\omega_T$. Our implementation of the released \DiffPDE sampler, denoted $R$, proposes both fields using a denoiser trained on complete pairs \citep{Huang2024DiffusionPDE}. The sensors constrain terminal vorticity at their locations. The Navier--Stokes (NS) equation links the fields across the domain. If $\mathcal S_{\Delta t}$ evolves the initial field to $T$ with physical time step $\Delta t$, the mismatch at the terminal time is $r=\mathcal S_{\Delta t}(\omega_0)-\omega_T$.

A predicted pair can agree with its own rollout and still miss a terminal reading. Reducing the rollout mismatch alone can steer the initial field toward a faulty endpoint. Adaptive PDE--Observation Diffusion (APOD) uses the measurements to establish a reference for the physical update. The gradient of the Euclidean sensor loss passes through the frozen denoiser to steer the current noisy pair. At diffusion step $i$, we move a copy of the denoised pair $q_i$ toward the sensor values in model coordinates to obtain the anchor $p_i$. We project the gradient of the squared mismatch at $p_i$ onto the unmeasured coordinates, so the correction preserves the anchored sensor values. The integrator uses this corrected pair $c_i$.

The first APOD formulation evaluated PDE penalties in sensor neighborhoods \citep[Section~3]{xu2025apod}. Here we evaluate the PDE residual across the grid and project its gradient onto the unmeasured coordinates. Even a reference field from the dataset can have a nonzero residual under the discrete equation. We use that reference residual and the perturbation due to denoising at the current noise level to set the threshold for a trial correction.

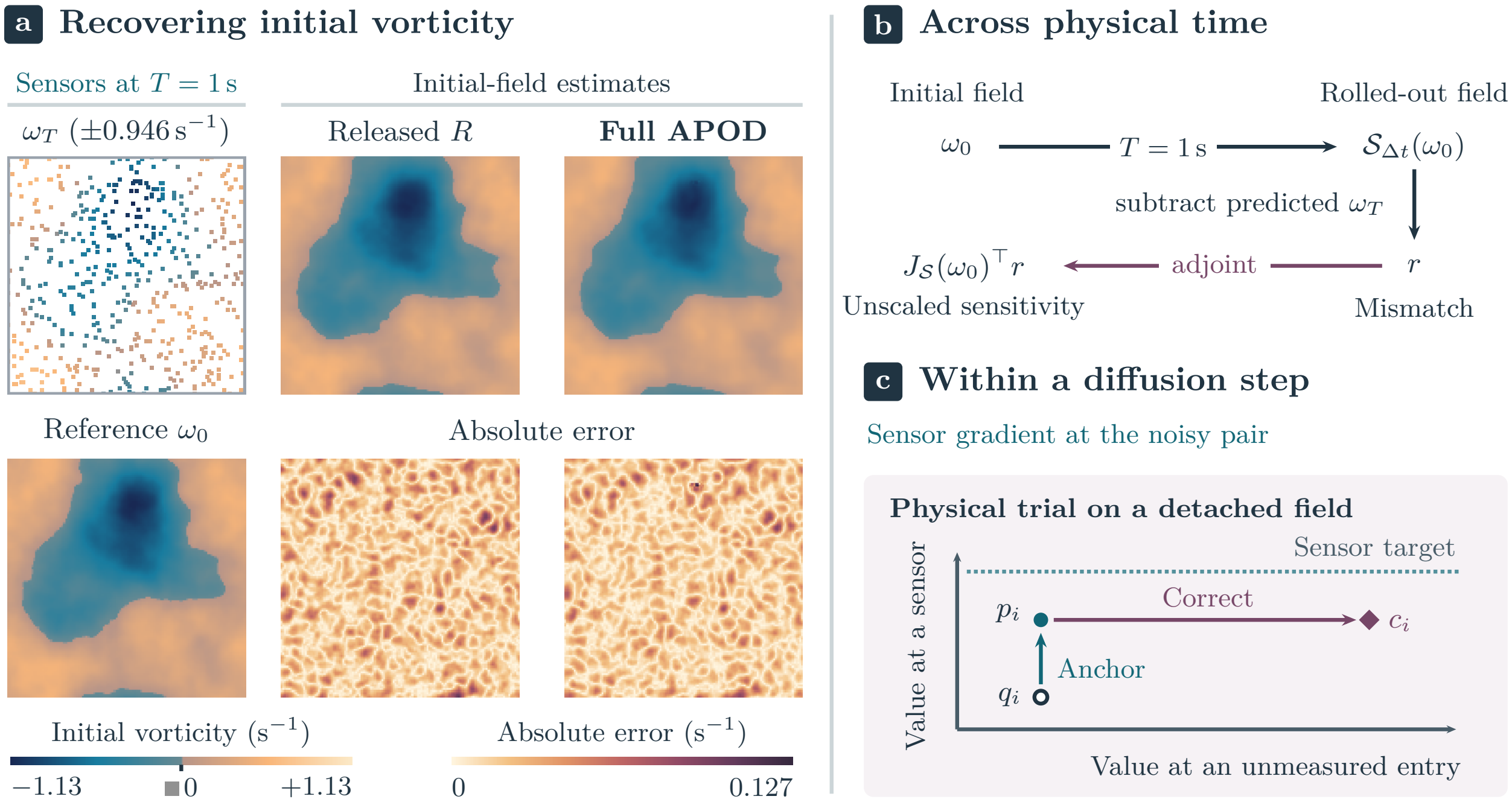
\begin{figure}[H]
\centering
\begingroup
\newcommand{\overviewtile}[4]{%
  \node[anchor=south west] at (#2,#3) {\includegraphics[page=#1,width=#4bp]{figures/print/overview-panels.pdf}};}
\resizebox{\linewidth}{!}{%
\begin{tikzpicture}[x=1bp,y=1bp,inner sep=0pt,outer sep=0pt,
 every node/.style={font=\fontsize{9}{10}\selectfont,text=apodInk},
 title/.style={font=\fontsize{10.5}{12}\selectfont\bfseries},
 smalllabel/.style={font=\fontsize{8.5}{9.5}\selectfont},
 arrow/.style={line width=1.2bp,-{Stealth[length=4.5bp,width=3.6bp]}},
 thinaxis/.style={draw=apodMuted,line width=1.2bp,-{Stealth[length=3bp,width=2.5bp]}}]
 \path[use as bounding box] (0,0) rectangle (468,251);
 \apodpanelheading{0}{243}{a}{Recovering initial vorticity}
 \apodpanelheading{267}{243}{b}{Across physical time}
 \draw[apodRule,line width=1.2bp] (257,4)--(257,246);

 \node[smalllabel,text=apodObservation] at (38,225) {Sensors at $T=1\,\mathrm{s}$};
 \node[smalllabel] at (167,225) {Initial-field estimates};
 \draw[apodRule,line width=1.2bp] (1,218)--(75,218) (86,218)--(248,218);
 \node at (38,210) {$\omega_T\;(\pm0.946\,\mathrm{s}^{-1})$};
 \node at (123,210) {Released $R$};
 \node at (211,210) {\bfseries Full APOD};
 \overviewtile{1}{1}{128}{74}
 \overviewtile{3}{86}{128}{74}
 \overviewtile{4}{174}{128}{74}
 \node at (38,117) {Reference $\omega_0$};
 \node at (167,117) {Absolute error};
 \overviewtile{2}{1}{34}{74}
 \overviewtile{5}{86}{34}{74}
 \overviewtile{6}{174}{34}{74}
 \node[smalllabel] at (55,23) {Initial vorticity ($\mathrm{s}^{-1}$)};
 \node[smalllabel] at (192,23) {Absolute error ($\mathrm{s}^{-1}$)};
 \overviewtile{7}{2}{13}{106}
 \overviewtile{8}{139}{13}{106}
 \node[smalllabel,anchor=west] at (2,6) {$-1.13$};
 \draw[apodInk,line width=1.2bp] (55,13)--(55,11);
 \node[smalllabel] at (55,6) {\apodzerokey\,$0$};
 \node[smalllabel,anchor=east] at (108,6) {$+1.13$};
 \node[smalllabel,anchor=west] at (139,6) {$0$};
 \node[smalllabel,anchor=east] at (245,6) {$0.127$};

 \node[smalllabel] at (296,222) {Initial field};
 \node[smalllabel] at (438,222) {Rolled-out field};
 \node (initial) at (296,205) {$\omega_0$};
 \node (rolled) at (438,205) {$\mathcal S_{\Delta t}(\omega_0)$};
 \draw[arrow,apodInk] (309,205)--(414,205);
 \node[smalllabel,fill=white,inner xsep=3bp] at (360,205) {$T=1\,\mathrm{s}$};
 \draw[arrow,apodInk] (438,198)--(438,176);
 \node[smalllabel,anchor=east] at (429,187) {subtract predicted $\omega_T$};
 \node (residual) at (438,168) {$r$};
 \node (sens) at (298,168) {$J_{\mathcal S}(\omega_0)^\top r$};
 \draw[arrow,apodPhysics] (428,168)--(329,168);
 \node[smalllabel,fill=white,inner xsep=4bp,text=apodPhysics] at (376,168) {adjoint};
 \node[smalllabel] at (298,155) {Unscaled sensitivity};
 \node[smalllabel] at (438,155) {Mismatch};

 \apodpanelheading{267}{132}{c}{Within a diffusion step}
 \node[smalllabel,anchor=west,text=apodObservation] at (268,115) {Sensor gradient at the noisy pair};
 \fill[apodPhysicsPaper,rounded corners=3bp] (267,3) rectangle (467,103);
 \node[smalllabel,anchor=west] at (275,92) {\bfseries Physical trial on a detached field};
 \draw[thinaxis] (296,24)--(296,79);
 \draw[thinaxis] (296,24)--(451,24);
 \node[rotate=90,smalllabel] at (283,50) {Value at a sensor};
 \node[smalllabel] at (395,12) {Value at an unmeasured entry};
 \draw[apodObservation!72,densely dotted,line width=1.2bp] (299,73)--(452,73);
 \node[smalllabel,anchor=east,text=apodMuted] at (451,80) {Sensor target};
 \draw[arrow,apodObservation] (322,38)--(322,54);
 \draw[arrow,apodPhysics] (326,58)--(420,58);
 \filldraw[fill=white,draw=apodInk,line width=1.2bp] (322,34) circle (2bp);
 \fill[apodObservation] (322,58) circle (2.25bp);
 \fill[apodPhysics] (424,61.2)--(427.2,58)--(424,54.8)--(420.8,58)--cycle;
 \node[anchor=east] at (316,34) {$q_i$};
 \node[anchor=east] at (316,60) {$p_i$};
 \node[anchor=west,text=apodPhysics] at (430,57) {$c_i$};
 \node[smalllabel,anchor=west,text=apodObservation] at (327,43) {Anchor};
 \node[smalllabel,text=apodPhysics] at (374,65) {Correct};
\end{tikzpicture}}\par
\endgroup
\caption{\textbf{Inferring initial vorticity from terminal measurements.} (a) Both samplers use the same 500 sensors. Their pre-refinement estimates sit above their errors. Vorticity darker than gray is negative, lighter positive. The samplers differ in observation and physical guidance. Table~\ref{tab:supp-paired}(b) fixes observation handling. (b) The transpose of the rollout Jacobian maps terminal mismatch to initial sensitivity. (c) In model coordinates, the raw prediction $q_i$ moves toward the sensor values to form the anchor $p_i$. The integrator takes $c_i$, equal to $p_i$ unless the physical trial changes its unmeasured entries.}
\label{fig:overview}
\end{figure}

In periodic flow, even a mismatch at an anchored terminal sensor can change the unmeasured initial field (Figure~\ref{fig:overview}). Let $J_{\mathcal S}(\omega_0)$ be the Jacobian of the rollout $\mathcal S_{\Delta t}$ at the initial field. Its transpose maps $r$ to the initial-field gradient $J_{\mathcal S}(\omega_0)^\top r$ of half the squared mismatch. For static equations, a discrete spatial operator supplies the corresponding residual.

To identify where the error changes, we compare observation scheduling, physical correction and the final solve on the same problems. At matched output stages, adopting APOD's observation schedule accounts for nearly all its gain over $R$ on several tasks. The physical correction contributes most clearly in periodic inverse flow. The released physical term uses only spatial derivatives of terminal vorticity \citep[Appendix~E]{yao2025fundps}. Replacing it with the generator's rollout on the same denoiser path changes mean error little at the tested weights. Using that rollout in APOD lowers initial-field error. This comparison changes the energy, the projected update, the integration rule and the timing of physical interventions together.

The final solve matters because the sampler predicts both input and response. In the static problems, $u$ denotes the solution, $a$ the Darcy permeability and $f$ the Poisson or Helmholtz source. $R$ predicts the raw Poisson and Helmholtz responses more accurately than APOD. On each forward task with a common solver, the interpolant chosen on development data gives the lowest mean solution error. In periodic inverse flow we fit the initial field to terminal readings by differentiating through the solver. At comparable measured cost, the fit yields lower error when initialized from an APOD sample than from interpolated readings.

\section{Problem setting and related work}
\label{sec:background}

\label{sec:setting}
Stacking the $d$ entries of the discretized input and response gives the reference pair $x^\star\in\mathbb R^d$. Superscript $\star$ marks a reference value and a hat marks an estimate. Depending on the equation, the input is a coefficient, a source, or an initial state. The response is its solution under the prescribed boundary conditions or its state at a later time. The observed index set $\mathcal I_{\rm obs}\subseteq\{1,\ldots,d\}$ defines the diagonal projector $\obsproj=\operatorname{diag}(\mathbf 1_{\mathcal I_{\rm obs}})$ and its complement $\freeproj=I-\obsproj$, where $\mathbf 1_{\mathcal I_{\rm obs}}$ is the indicator vector and $I$ is the identity. The noiseless data $y=\obsproj x^\star$ store physical values on $\mathcal I_{\rm obs}$ and zeros elsewhere. For bounded flow, $\mathcal I_{\rm obs}$ includes the known cylinder cells in both channels.

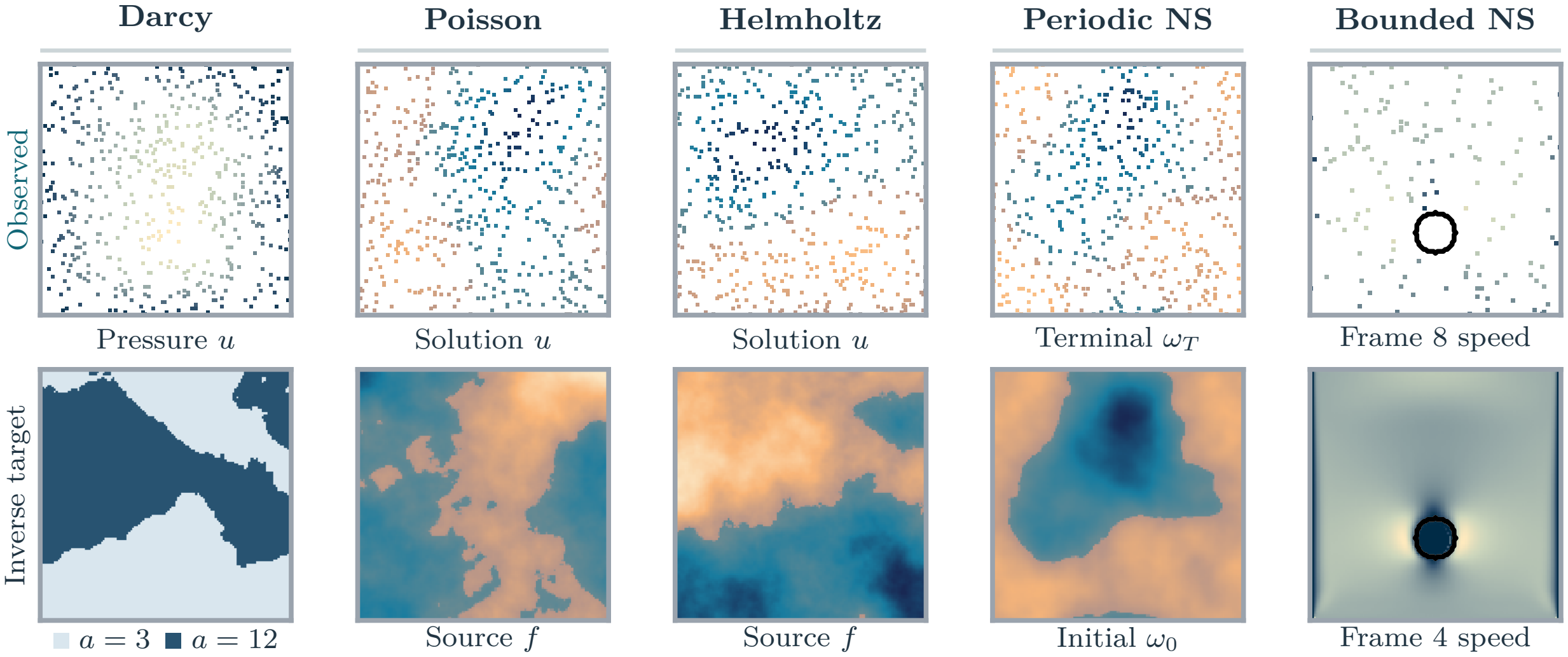
\begin{figure}[!htbp]
\centering
\resizebox{\linewidth}{!}{%
\begin{tikzpicture}[x=1bp,y=1bp,inner sep=0pt,outer sep=0pt,
  every node/.style={apod label}]
  \node[anchor=south west] at (0,0) {\includegraphics{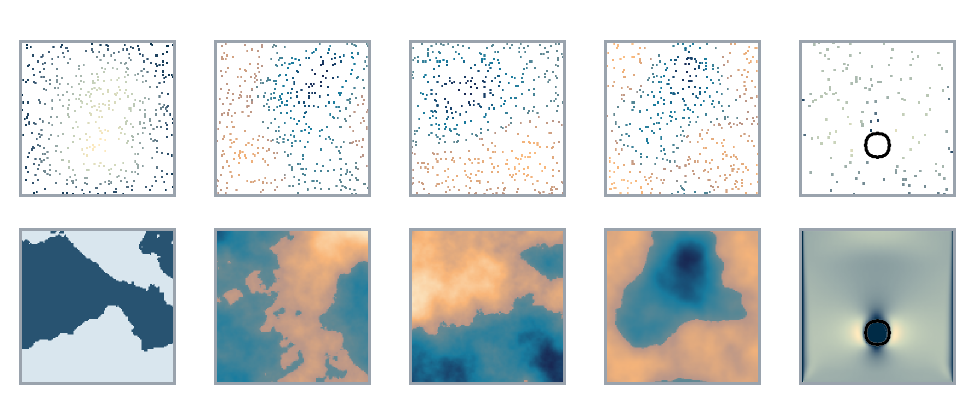}};
  \foreach \xx/\task/\sensor/\target in
    {46.8/Darcy/{Pressure $u$}/{\textcolor{apodClassLow}{\rule{4.6bp}{4.6bp}} $a=3$\enspace\textcolor{apodClassHigh}{\rule{4.6bp}{4.6bp}} $a=12$},
     140.4/Poisson/{Solution $u$}/{Source $f$},
     234/Helmholtz/{Solution $u$}/{Source $f$},
     327.6/{Periodic NS}/{Terminal $\omega_T$}/{Initial $\omega_0$},
     421.2/{Bounded NS}/{Frame 8 speed}/{Frame 4 speed}} {
    \node[apod group] at (\xx,185.5) {\task};
    \draw[apod rule] (\xx-37,176)--(\xx+37,176);
    \node at (\xx,91) {\sensor};
    \node at (\xx,2.5) {\target};
  }
  \node[rotate=90,text=apodObservation] at (3.1,135) {Observed};
  \node[rotate=90] at (3.1,45) {Inverse target};
  \pgfresetboundingbox
  \path[use as bounding box] (0,0) rectangle (468,192);
\end{tikzpicture}}
\caption{\textbf{What the sensors reveal in the five inverse problems.} Measurements (top) and targets (bottom) share a grid. The bounded-flow panels use dataset frames 4 and 8. Blank cells are unobserved or lie in the known cylinder. On signed scales, negative values are darker than zero (\apodzerokey), positive values lighter. Darcy permeability is 3 (light blue) or 12 (dark blue). Appendix~\ref{app:field-evidence} gives each panel's range.}
\label{fig:task-fields}
\end{figure}

Forward reconstruction infers the response from partial input measurements. Inverse reconstruction recovers the input from response measurements, for example Darcy permeability from pressure or initial vorticity from terminal readings. Figure~\ref{fig:task-fields} shows all five inverse tasks.

The selector $\targetproj$ extracts the scored target channel or, for bounded-flow fluid error, its cells outside the cylinder. With $\|\cdot\|_2$ the Euclidean norm, relative $L^2$ error is $\|\targetproj(\hat x-x^\star)\|_2/\max(\|\targetproj x^\star\|_2,10^{-12})$. Darcy inverse counts misclassified cells, assigning permeability $12$ above $7.5$ and $3$ otherwise. The sampler predicts both channels. A forward solve recomputes the response from the inferred input, which can change the ranking. Repeated diffusion draws also vary~\citep{fieldComparison}.

\phantomsection\label{sec:related}
SCOPE (Sparse-Context Observability-aware Predictive Embeddings) decodes a full-field representation inferred from sparse measurements~\citep{scopeFields}. Other representations include functional Tucker coordinates for sparse dynamics~\citep{sparseDynamics}, wavelets for multiscale trajectories, and input-dependent low-rank bases for functions~\citep{Hu2025WDNO,diffusionLastLayer}. Spectral diffusion controls field regularity through frequency-dependent scaling~\citep{gallon2026pisd}.

A forward surrogate maps an inferred coefficient to its response~\citep{lin2026ddis}. With limited data, DeltaPhi learns response differences between nearby training inputs~\citep{yue2025deltaphi}. Spectral operators can encode symmetries through coordinate transforms~\citep{gao2024coordinate}, couple modes with dynamic kernels~\citep{Gao2025DSFNO}, or adapt basis functions to local field values~\citep{yue2025holistic}. Predictions can vary with the input grid~\citep{gao2025discretizationinvariance}. Low-rank tensor completion supplies a dense reference before physical guidance~\citep{loPhyDA}. A joint-field model exposes both input and response to a discrete equation that tests their agreement.

Physics-informed neural networks can weight residuals over neighboring points~\citep{siConvolution2026}. AutoBalance combines updates from one adaptive optimizer per loss~\citep{an2025autobalance}, and SCORE uses a quasi-Newton decrement to select a trial step~\citep{si2026score}. Energy-consistent operators penalize departures from the energy evolution of training trajectories~\citep{energyConsistent}. Diffusion models use residuals in training, weak-form fine-tuning or PDE-constrained distillation~\citep{bastek2025pidm,flowFineTuning,zhang2026piddm}. With frozen weights, terminal-cost control and training-free guidance steer samples~\citep{varianceControl,flowGuidance}. Particle methods condition an ensemble on auxiliary latent observations or field-space observation and PDE residuals~\citep{latentSMC,millard2026particle}.

For a fixed denoiser, decoupled annealing posterior sampling (DAPS) draws conditional clean states between annealing steps \citep{zhang2025daps}. Trust Sampling controls proxy-loss updates through the predicted-noise norm \citep{huang2024trust}. Function-space diffusion posterior sampling (FunDPS) varies its physical loss weight with noise and sets it to zero for Darcy and Poisson \citep[Appendix~G]{yao2025fundps}. These weights control the strength of physical guidance. In APOD the projection also determines which entries that guidance can move.

A clean estimate can itself be conditioned by likelihood optimization \citep{measurementInjection}. Other constraints enter at different points along the sample path. A forward surrogate can adjust the denoiser input by differentiation \citep{pan2026funbcs}. Other methods interleave extrapolation, correction and interpolation or combine intermediate corrections with a final equality projection \citep{cheng2025eci,utkarsh2025pcfm}. The earlier APOD study used adaptive weights and localized enforcement near observations \citep{xu2025apod}. Our correction uses the conditioned field as its reference and changes only unmeasured entries.

\phantomsection\label{sec:definitions}
The invertible channelwise affine decoder $x=\phi(z)$ maps model coordinates to physical values. Thus $z^\star=\phi^{-1}(x^\star)$ and $\bar y=\obsproj z^\star$ are the clean field and observations in model coordinates. A step on $\freeproj$ can change the target and the unmeasured entries of the observed channel.

\phantomsection\label{sec:baseline}
At diffusion steps $i=0,\ldots,N-1$, the noise standard deviations satisfy $\sigma_0\ge\cdots\ge\sigma_{N-1}>0=\sigma_N$ in model coordinates. A standard Gaussian draw $\xi\sim\mathcal N(0,I)$ gives $z_0=\sigma_0\xi$. With frozen weights $\theta$, the denoiser $D_\theta$ maps $z_i$ to the raw estimate $q_i=D_\theta(z_i,\sigma_i)$. Its anchored copy $p_i$ and the estimate $c_i$ used by the integrator are also in model coordinates. Physical rollout time is indexed separately.

For a denoised model field $q$, $R$ and APOD use the sensor loss $\ell_{\rm obs}(q)=\|\obsproj\phi(q)-y\|_2$. In bounded flow this norm pools the two masked speed channels. The upstream script sums their separate norms (Appendix~\ref{app:sampler}). The decoded, normalized PDE residual $\mathcal F(q)$ has $m$ entries including any boundary terms. Its energy $E(q)=\|\mathcal F(q)\|_2^2/(2m)$ can be positive at $z^\star$ because of discretization. This reference energy and the residual's response to denoising set the correction threshold. For bounded speeds $E\equiv0$.

\section{APOD inference}
\label{sec:method}
In Algorithm~\ref{alg:apod-main} the sensor gradient passes through the denoiser to the noisy state. A detached copy of the prediction supplies the anchor and the reference for physical correction.

\subsection{Observation guidance}
\label{sec:obs-schedule}
Let $\qeval$ be the denoiser prediction at the raw Euler step when $\sigma_{i+1}>0$ and the current prediction $q_i$ at the terminal step. The gradient $g_i^{\rm obs}=\nabla_{z_i}[\zeta_i\ell_{\rm obs}(\qeval)]$ passes through the denoiser inputs with its weights fixed. The sensor weight is $\zeta_i=\zeta_0$ through step $i\le f_{\rm gate}N$ and $\lambda\zeta_0$ thereafter. Appendix~\ref{app:impl} gives the initial weight $\zeta_0$, switch fraction $f_{\rm gate}$ and late multiplier $\lambda$ for each task.

The schedule control $R+Z$ replaces these three settings in $R$. Both samplers retain the released integrator, output rules and raw-path PDE term, which starts after $0.8N$ steps. In periodic inverse flow, $R$ lowers the sensor weight from $1.0$ to $0.1$ after $0.8N$. The replacement raises it from $0.5$ to $1.5$ after $0.9N$, giving terminal measurements more weight late in sampling.

Full APOD (denoted $A_4$) combines this schedule, anchoring, terminal overwrite and physical correction. \emph{Uncorrected APOD} switches off only the correction. The \emph{Anchored baseline} uses the same schedule, anchors and overwrite with the released raw-path PDE guidance. Comparing full and Uncorrected APOD isolates the added correction. Comparing full APOD with the Anchored baseline also changes how the equation enters sampling.

\subsection{Conditioned physical correction}
\label{sec:floor}
Write $\stopgrad$ for the identity on values that stops differentiation. With anchor weight $s_i=s(\sigma_i)\in[0,1]$ (Appendix~\ref{app:correction-equations}), the corrector detaches $q_i$ and forms $p_i=q_i+s_i\obsproj(\bar y-q_i)$. At a sensor, anchoring multiplies the mismatch by $1-s_i$. Between sensors it leaves the prediction intact. The physical search starts at $p_i$.

The search operates in model coordinates and evaluates the PDE in physical units. For source $f$ and solution $u$, let $\Delta_h$ be the five-point Laplacian on a grid of spacing $h$. With shift $\kappa=0$ for Poisson or $1$ for Helmholtz, $\mathcal F$ combines the interior mismatch $(\Delta_h+\kappa I)u-f$ with boundary values of $u$. The source scale normalizes the interior term and the solution scale normalizes the boundary term. A trial can adjust missing values of the source or solution, depending on where the sensors lie. Both reconstruction directions use the same spatial operator.

Periodic Navier--Stokes supplies a temporal residual. A differentiable pseudo-spectral operator $\mathcal S_{\Delta t}$ evolves the initial vorticity for one second. The mismatch between evolved and estimated terminal vorticity, divided by a reference root-mean-square vorticity scale $c_\omega$, couples the fields. A projected update can change the inferred initial condition while holding the conditioned terminal sensor values fixed. The bounded-flow checkpoint, by contrast, represents speed magnitudes at two times. We use observation conditioning there and return the decoded pair directly.

Calibration sets $c_{\rm disc}$ to the 95th percentile of reference residual energies. The mean perturbation energy $c_{\rm unc}(\sigma_i)$ measures how the residual changes after noising, denoising and restoring the observations. A multiplier $\mu$ sets the threshold $\tau_i=\mu[c_{\rm disc}+c_{\rm unc}(\sigma_i)]$. At or above the minimum anchor weight $s_{\rm skip}$, the corrector evaluates $E(p_i)$. Writing $[t]_+=\max(t,0)$ for the positive part, the excess is $\Delta_i=[E(p_i)-\tau_i]_+$. Positive excess triggers the projected-gradient calculation. Appendix~\ref{app:calibration} gives the calibration operator and lookup rule.

\label{sec:free-correction}
Let $g_i^\perp=\freeproj\nabla E(p_i)$ be the gradient projected onto the free coordinates, and let $\rho_{\rm pde}\ge0$ scale the displacement budget $B_i=\rho_{\rm pde}\|\freeproj(z_i-q_i)\|_2$. With numerical stabilizer $\epsilon_{\rm num}>0$, the trial displacement is $\delta_i=-\eta_i g_i^\perp$ with step size
\[
\eta_i=s_i\min\!\left\{
\frac{\Delta_i}{\|g_i^\perp\|_2^2+\epsilon_{\rm num}},
\frac{B_i}{\|g_i^\perp\|_2+\epsilon_{\rm num}}
\right\}.
\]
The first term scales the proposed reduction to the energy above threshold. The second ties the displacement to the size of the denoising step on free coordinates. Starting with the full proposal, backtracking shrinks the step until it satisfies the Armijo test. The corrector returns the first accepted field as $c_i$. When the gate skips the search or all trials fail, $c_i=p_i$ (Algorithm~\ref{alg:local-corrector}).

\label{sec:hybrid}
Write $\mathcal C_i(z_i,q_i)=c_i$ for this local correction. The integrator uses $c_i$ to take an Euler step. For $\sigma_{i+1}>0$, it denoises and corrects the Euler state at the next noise level and averages the two slopes to form the Heun proposal $H_i^{\rm corr}$. At the terminal step $H_i^{\rm corr}$ is the Euler proposal. The sampler then updates $z_{i+1}=\stopgrad(H_i^{\rm corr}-g_i^{\rm obs})$. Thus the sensor gradient acts on $z_i$ through the raw path, while the PDE gradient acts on $p_i$ through the decoder and the numerical operator.

Once sampling ends, $\hat z=\freeproj z_N+\bar y$ restores the measured entries exactly. The output map $\mathcal T_{\rm task}$ keeps the decoded pair, replaces the response by a forward solve, or refines the initial field against terminal sensors (Appendix~\ref{app:numerical}). We write $\hat x=\mathcal T_{\rm task}(\phi(\hat z))$ for the resulting pair and score its target $\targetproj\hat x$.

\begin{algorithm}[!tbp]
\caption{APOD sampling with a fixed DiffusionPDE prior}
\label{alg:apod-main}
\normalsize
\let\AND\relax
\begin{algorithmic}[1]
\REQUIRE Frozen $D_\theta$; observations $(\obsproj,y,\bar y)$; decoder $\phi$;
noise levels $\sigma_0\ge\cdots\ge\sigma_{N-1}>0=\sigma_N$;
local correctors $\mathcal C_i$, observation weights $\zeta_i$,
and output operation $\mathcal T_{\rm task}$.
\ENSURE Reconstructed physical fields $\hat x$.
\STATE Sample $\xi\sim\mathcal N(0,I)$; set $z_0\gets\sigma_0\xi$ and $\freeproj\gets I-\obsproj$.
\FOR{$i=0,\ldots,N-1$}
    \STATE Make $z_i$ a fresh autodifferentiation leaf.
    \STATE $q_i\gets D_\theta(z_i,\sigma_i)$; $c_i\gets\mathcal C_i(z_i,q_i)$.
    \STATE \emph{Advance with the conditioned field and differentiate along the raw path.}
    \STATE Form the corrected integration proposal $H_i^{\rm corr}$ (Heun at positive next noise, Euler otherwise).
    \STATE Set $\qeval$ to the denoised raw Euler look-ahead at positive next noise, or to $q_i$ otherwise.
    \STATE $g_i^{\rm obs}\gets\nabla_{z_i}[\zeta_i\ell_{\rm obs}(\qeval)]$.
    \STATE $z_{i+1}\gets\stopgrad(H_i^{\rm corr}-g_i^{\rm obs})$.
\ENDFOR
\STATE $\hat z\gets \freeproj z_N+\bar y$.
\STATE \textbf{return} $\mathcal T_{\rm task}(\phi(\hat z))$.
\end{algorithmic}
\vspace{2pt}
\noindent
The raw prediction retains its computation graph. The corrector detaches its input. The second Heun slope uses the conditioned Euler state. Algorithms~\ref{alg:apod} and~\ref{alg:local-corrector} specify both paths.
\end{algorithm}

\phantomsection\label{sec:theory}
In the Euclidean inner product $\langle\cdot,\cdot\rangle$, orthogonal projection gives $\langle\nabla E(p_i),g_i^\perp\rangle=\|g_i^\perp\|_2^2$. For trial fraction $\alpha\in[0,1]$, the field $t_\alpha=p_i-\alpha\eta_i g_i^\perp$ therefore preserves $\obsproj p_i$, moves at most $s_iB_i$ in model coordinates, and predicts an energy reduction of at most $s_i\Delta_i$. For Armijo coefficient $c_{\rm A}\in(0,1)$, an accepted trial in exact arithmetic satisfies
\[
 E(p_i)-E(t_\alpha)\ \geq\ c_{\rm A}\alpha\eta_i\|g_i^\perp\|_2^2 .
\]
If $\nabla E$ is $L$-Lipschitz along a nonzero trial, the descent lemma bounds the quadratic remainder by $L(\alpha\eta_i)^2\|g_i^\perp\|_2^2/2$. For $L>0$, a tested step with $\alpha\eta_i\le 2(1-c_{\rm A})/L$ therefore passes in exact arithmetic. If $\nabla E$ is constant along the segment, the first trial passes. The finite search returns the anchor when no trial passes (Theorem~\ref{thm:free-armijo}). As noise vanishes, the gate approaches its activation-dependent limit and the threshold uses the lowest calibration noise (Proposition~\ref{prop:annealing}).

Whether this decrease helps reconstruction depends on which fields the sensors and residual can distinguish \citep{inverseOperators}. Under the local stability condition in Proposition~\ref{prop:metric-control}, an accepted nonzero step within the admissible set lowers the bound's residual term and preserves its observation term. We measure target error directly. The required stability has not been established for these checkpoints, and Section~\ref{sec:cost} gives a static inverse counterexample.

\section{Evaluation}
\label{sec:protocol}

\label{sec:experimental-setup}\label{sec:evaluation-protocol}
On the released \DiffPDE test fields, methods share observations as in PDE-OBS~\citep{pdeOBS}. Component comparisons also fix the prior, initial noise and scoring stage. In tables, $n$ counts cases and Fwd./Inv.\ denote forward/inverse. In the Darcy controls, \emph{No PDE} sets the PDE weight of $R$ to zero. $R_{\rm C}$ uses the generator-consistent residual, and $R_{\rm CT}$ also adjusts its weight. Adjusted $R$ changes only the initial and late sensor weights.

The published comparisons include the Fourier neural operator (FNO), physics-informed neural operator (PINO), deep operator network (DeepONet) and physics-informed neural networks (PINNs). The denoising diffusion null-space model (DDNM) restores observed entries during sampling \citep{wang2023ddnm}.

\begin{table}[t]
\centering
\caption{\textbf{Sparse reconstruction errors (\%, lower is better).} Our metric is relative $L^2$, except for Darcy inverse cell error. Published rows retain source metrics. Bold numbers in (c)--(e) mark comparable minima.}
\label{tab:literature-and-locked}\label{tab:final-main}
\apodtablesetup
\setlength{\tabcolsep}{3.25pt}
\begin{tabular}{@{}l*{10}{r}@{}}
\toprule
& \multicolumn{2}{c}{\apodtablehead{Darcy}}
& \multicolumn{2}{c}{\apodtablehead{Periodic NS}}
& \multicolumn{2}{c}{\apodtablehead{Bounded NS}}
& \multicolumn{2}{c}{\apodtablehead{Poisson}}
& \multicolumn{2}{c}{\apodtablehead{Helmholtz}}\\
\cmidrule(lr){2-3}\cmidrule(lr){4-5}\cmidrule(lr){6-7}
\cmidrule(lr){8-9}\cmidrule(lr){10-11}
\apodtablehead{Method}
& \apodtablehead{Fwd.} & \apodtablehead{Inv.}
& \apodtablehead{Fwd.} & \apodtablehead{Inv.}
& \apodtablehead{Fwd.} & \apodtablehead{Inv.}
& \apodtablehead{Fwd.} & \apodtablehead{Inv.}
& \apodtablehead{Fwd.} & \apodtablehead{Inv.}\\
\midrule
\multicolumn{11}{@{}l}{\emph{Published results from DiffusionPDE, \citet[Table~1]{Huang2024DiffusionPDE}}}\\
FNO          & 28.2 & 49.3 & 101.4 & 96.0 & 82.8 & 69.6 & 100.9 & 232.7 & 98.2 & 218.2\\
PINO         & 35.2 & 49.2 & 101.4 & 96.0 & 81.1 & 69.5 & 107.1 & 231.9 & 106.5 & 216.9\\
DeepONet     & 38.3 & 41.1 & 103.2 & 97.2 & 97.7 & 91.9 & 155.5 & 105.8 & 123.1 & 132.8\\
PINNs        & 48.8 & 59.7 & 142.7 & 146.8 & 100.1 & 105.5 & 128.1 & 130.0 & 142.3 & 160.0\\
DiffusionPDE & 2.5 & 3.2 & 6.9 & 10.4 & 3.9 & 2.7 & 4.5 & 20.0 & 8.8 & 22.6\\
\addlinespace[2pt]
\multicolumn{11}{@{}l}{\emph{Published direct outputs from FunDPS, \citet[Table~1]{yao2025fundps}}}\\
FunDPS (500 steps) & 2.49 & 5.18 & 3.32 & 8.48 & 4.90 & 4.08 & 1.99 & 20.47 & 2.13 & 17.16\\
\midrule
\multicolumn{11}{@{}l}{\emph{(a) End-to-end reconstruction\quad 1,000 problems per direction, 428 masks for bounded NS}}\\
Released (raw) & 6.37 & 7.59 & 4.41 & 9.67 & 2.72 & 2.61 & 7.81 & 18.91 & 14.05 & 18.33\\
Released + solver & 2.72 & -- & 3.21 & -- & -- & -- & 2.25 & -- & 2.25 & --\\
\apodownrow
\textbf{APOD} & 2.50 & 5.05 & 3.13 & 6.38 & 1.82 & 1.64 & 2.21 & 14.52 & 2.22 & 16.81\\
\midrule
\multicolumn{11}{@{}l}{\emph{(b) Common-stage samplers\quad 200 problems per direction, 428 masks for bounded NS}}\\
DDNM & 7.79 & 47.6 & 5.08 & 19.11 & 24.09 & 18.75 & 3.20 & 38.38 & 3.86 & 40.27\\
FunDPS (our mask) & 2.90 & 9.78\rlap{\textsuperscript{\dag}} & 5.88 & 27.74 & 4.79 & 16.58 & 6.39 & 26.2 & 5.30 & 30.79\\
\apodownrow \textbf{APOD} & 2.59 & 5.20 & 3.23 & 9.30 & 1.82 & 1.64 & 2.20 & 13.88 & 2.31 & 16.69\\
\addlinespace[2pt]
\multicolumn{11}{@{}l}{Periodic inverse after the same refinement ($n=200$): released $6.95$, APOD $6.53$.}\\
\bottomrule
\end{tabular}
\par\vspace{3pt}
\begin{minipage}[t]{.365\linewidth}
\raggedright\emph{(c) Inverse samplers, $n=200$}\par
\setlength{\tabcolsep}{2pt}
\begin{tabularx}{\linewidth}{@{}l*{2}{>{\raggedleft\arraybackslash}X}@{}}
\toprule
& \apodtablehead{Poisson} & \apodtablehead{Per.\ NS}\\
\midrule
DAPS & 80.4 & 73.9\\
Trust Sampling & 17.6 & 9.81\\
\apodownrow \textbf{APOD} & \textbf{13.88} & \textbf{9.30}\\
\bottomrule
\end{tabularx}
\end{minipage}\hfill
\begin{minipage}[t]{.61\linewidth}
\raggedright\emph{(d) Interpolation and solve, 20 problems}\par
\setlength{\tabcolsep}{2.0pt}
\begin{tabularx}{\linewidth}{@{}l*{4}{>{\raggedleft\arraybackslash}X}@{}}
\toprule
& \apodtablehead{Darcy} & \apodtablehead{Per.\ NS} & \apodtablehead{Poisson} & \apodtablehead{Helm.}\\
\midrule
Linear & 5.20 & 4.45 & 2.89 & 2.40\\
Nearest & \textbf{2.49} & 3.94 & 2.60 & 2.10\\
Cubic & 4.48 & \textbf{2.51} & \textbf{2.30} & \textbf{1.90}\\
$R$ + solver & 2.97 & 3.11 & 2.49 & 2.32\\
\apodownrow \textbf{APOD} & 2.73 & 3.03 & 2.32 & 2.27\\
\bottomrule
\end{tabularx}
\end{minipage}
\par\vspace{3pt}
\noindent\makebox[\linewidth][l]{\emph{(e) Darcy operator and budget controls, 200 problems per direction}}\par
\setlength{\tabcolsep}{2.5pt}
\begin{tabular*}{\linewidth}{@{\extracolsep{\fill}}lrrrrrr@{}}
\toprule
\multicolumn{1}{@{}l}{} & \multicolumn{1}{c}{Fixed} & \multicolumn{4}{c}{Eight candidates per method} & \multicolumn{1}{r@{}}{Full study}\\
\cmidrule(lr){2-2}\cmidrule(lr){3-6}\cmidrule(l){7-7}
\apodtablehead{Darcy target} & \apodtablehead{No PDE} & \apodtablehead{Tuned $R_{\rm CT}$} & \apodtablehead{Adjusted $R$} & \apodtablehead{DDNM} & \apodtablehead{APOD} & \apodtablehead{APOD}\\
\midrule
Forward & 2.76 & \textbf{2.76} & 2.81 & 7.79 & 2.92 & 2.59\\
Inverse & 7.95 & 7.95 & \textbf{6.55} & 47.6 & 7.55 & 5.20\\
\bottomrule
\end{tabular*}
\vspace{3pt}
\parbox{\linewidth}{\apodtablenote
(a) APOD includes four forward solves and periodic inverse refinement. Dashes mark inapplicable solver outputs. (b) Forward scores use common solvers except for bounded flow (full grid). Inverse scores precede refinement unless indicated. DDNM uses 2,000 steps throughout.
\textsuperscript{\dag}FunDPS and APOD score $9.78\%$ and $5.14\%$ on the same 197/200 finite Darcy inverse cases. FunDPS uses the repaired adapter for periodic and Helmholtz inverse. With native masks, the corresponding errors are $27.65\%$ and $30.94\%$.
(d) Each interpolant gives one output per problem and each sampler ten. (e) $R_{\rm CT}$ adjusts the corrected residual's weight. At the released weight, $R_{\rm C}$ diverged on all 200 cases per direction.}
\end{table}

\arrayrulecolor{apodTableRule}

Published Darcy forward/inverse errors are $2.5/3.2\%$~\citep{Huang2024DiffusionPDE}. Our released-sampler runs give $6.37/7.59\%$ and \citet[Appendix~I]{yao2025fundps} report $6.07/7.87\%$. Table~\ref{tab:literature-and-locked}(a) uses 1,000 cases per non-bounded direction and 428 masks on two wakes. Excluding development and earlier evaluation cases leaves 791 Darcy or periodic problems, 871 static problems and 219 masks (Table~\ref{tab:x1k-subsets}).

DDNM, DAPS and Trust Sampling share the \DiffPDE prior. FunDPS uses its own. Of its 197 finite Darcy inverse outputs in panel~(b), nine came from batches that stopped early (Table~\ref{tab:supp-external}). Table~\ref{tab:solver-controls} extends the interpolation control to 1,000 cases per task. Table~\ref{tab:supp-darcy} lists the Darcy settings.

\subsection{Component effects}
\label{sec:observation-evidence}\label{sec:ablation}\label{sec:inverse-results}
For samplers $U,V$ on matched cases at one stage, write $\bar e_V$ for mean target error and $U-V$ for the paired difference $\bar e_U-\bar e_V$ on the reported scale. The schedule share is $(\bar e_{R+Z}-\bar e_R)/(\bar e_{A_4}-\bar e_R)$ (Tables~\ref{tab:common-samplers} and~\ref{tab:supp-paired}).

\begin{samepage}
In both Darcy and bounded-flow directions and in Poisson and Helmholtz inverse, the share is $95$--$102\%$. Above $100\%$, changing the schedule alone gives the larger reduction.
\end{samepage}

In periodic flow the shares are $51\%$ (raw forward), $91\%$ (solved), $52\%$ (sampled inverse) and $49\%$ (refined, $95\%$ interval $41$--$56\%$). Solved Poisson forward and sampled Helmholtz inverse favor $R+Z$. The paired $A_4-(R+Z)$ intervals include zero for solved Darcy and Helmholtz forward and sampled Darcy and Poisson inverse (Table~\ref{tab:supp-paired}).

With observation handling fixed, correction lowers periodic inverse error from $9.629\%$ to $9.301\%$ before refinement. The paired change is $-0.328$ percentage points ($95\%$ interval $[-0.363,-0.293]$), with 187 of 200 cases improving. On the released path, replacing the surrogate with the rollout changes mean error by $-0.014$ or $+0.015$ points at the tested weights. Full APOD lowers error by $0.296$ and $0.325$ points relative to those controls (Tables~\ref{tab:supp-paired}(b) and~\ref{tab:rollout-controls}).

Section~\ref{sec:cost} compares correction before and after anchoring. In periodic forward flow, the displacement cap lowers solved error from $3.31\%$ to $3.23\%$ (Table~\ref{tab:ablation}).

\begin{table}[H]
\centering
\caption{\textbf{Mean target error on matched cases (\%).} Each non-bounded direction uses 200 problems, bounded flow 428 masks (full grid). Forward scores use the common solver where available. Inverse scores precede refinement. Shading identifies full APOD. Bold marks each column minimum at the displayed precision, including ties.}
\label{tab:common-samplers}
\apodcomparisonsetup
\setlength{\tabcolsep}{3.25pt}
\renewcommand{\arraystretch}{1.13}
\begin{tabularx}{\linewidth}{l*{10}{>{\centering\arraybackslash}X}}
\toprule
& \multicolumn{2}{c}{\apodtablehead{Darcy}} & \multicolumn{2}{c}{\apodtablehead{Periodic NS}} & \multicolumn{2}{c}{\apodtablehead{Bounded NS}} & \multicolumn{2}{c}{\apodtablehead{Poisson}} & \multicolumn{2}{c}{\apodtablehead{Helmholtz}}\\
\cmidrule(lr){2-3}\cmidrule(lr){4-5}\cmidrule(lr){6-7}
\cmidrule(lr){8-9}\cmidrule(lr){10-11}
\apodtablehead{Sampler} & \multicolumn{1}{c}{\apodtablehead{Fwd.}} & \multicolumn{1}{c}{\apodtablehead{Inv.}} & \multicolumn{1}{c}{\apodtablehead{Fwd.}} & \multicolumn{1}{c}{\apodtablehead{Inv.}} & \multicolumn{1}{c}{\apodtablehead{Fwd.}} & \multicolumn{1}{c}{\apodtablehead{Inv.}} & \multicolumn{1}{c}{\apodtablehead{Fwd.}} & \multicolumn{1}{c}{\apodtablehead{Inv.}} & \multicolumn{1}{c}{\apodtablehead{Fwd.}} & \multicolumn{1}{c}{\apodtablehead{Inv.}}\\
\midrule
Released ($R$) & 2.81 & 7.95 & 3.32 & 9.98 & 2.72 & 2.61 & 2.23 & 17.97 & 2.28 & 18.17 \\
$R+Z$ & \textbf{2.59} & 5.21 & 3.24 & 9.63 & 1.85 & 1.67 & \textbf{2.12} & \textbf{13.86} & \textbf{2.26} & \textbf{16.66} \\
\apodownrow Full APOD ($A_4$) & \textbf{2.59} & \textbf{5.20} & \textbf{3.23} & \textbf{9.30} & \textbf{1.82} & \textbf{1.64} & 2.20 & 13.88 & 2.31 & 16.69 \\
\bottomrule
\end{tabularx}
\end{table}

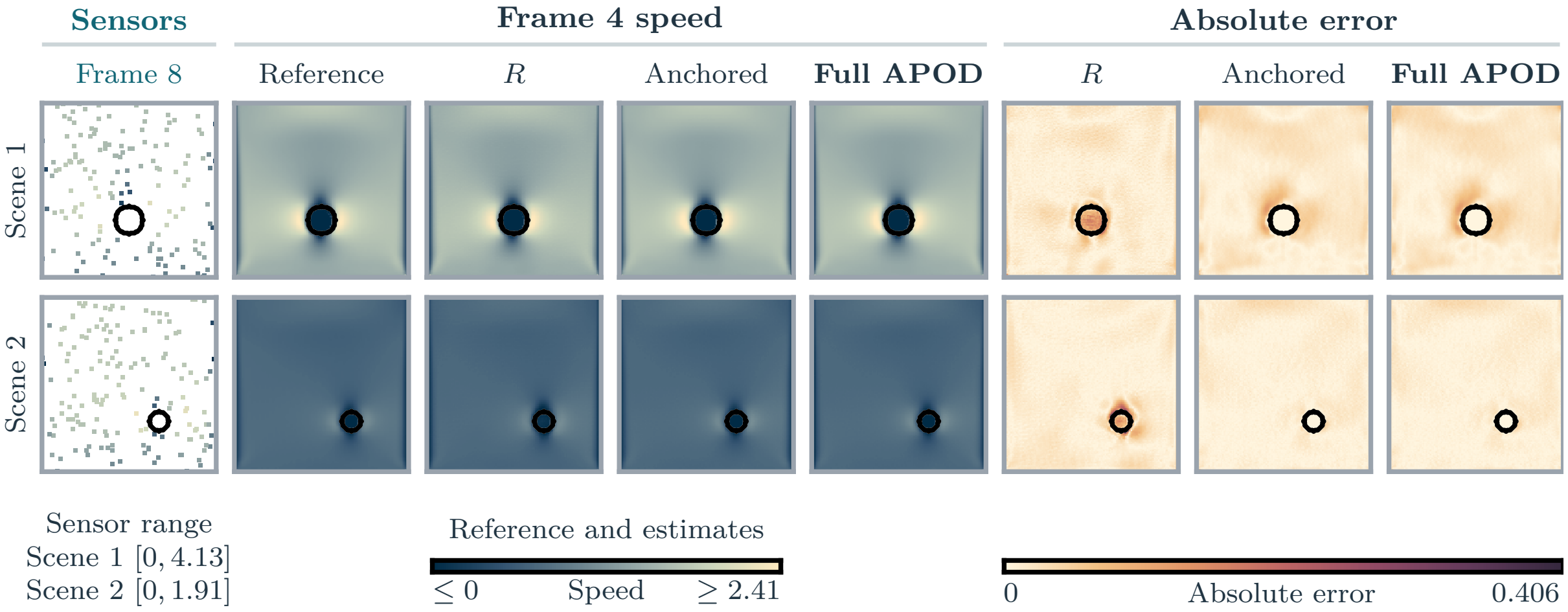
\begin{figure}[H]
\centering
\begingroup
\newcommand{\wakeart}{\includegraphics{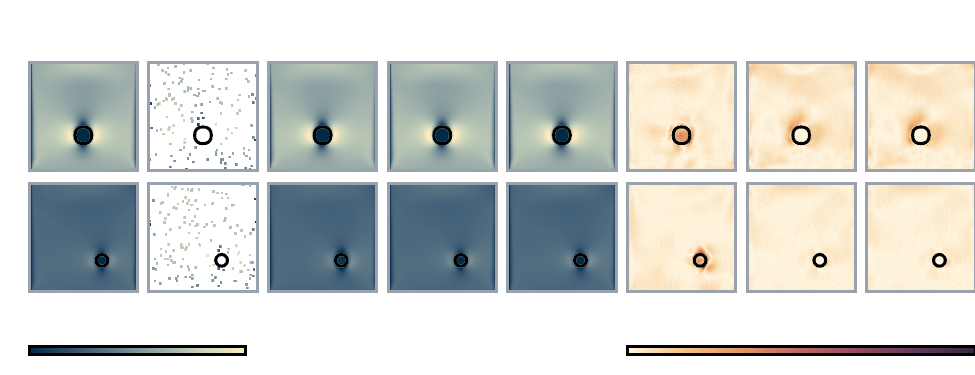}}
\resizebox{.97\linewidth}{!}{%
\begin{tikzpicture}[x=1bp,y=1bp,inner sep=0pt,outer sep=0pt,
  every node/.style={apod label,align=center}]
  \begin{scope}
    \clip (13,38.5) rectangle (67.5,152);
    \node[anchor=south west] at (-57.4286,0) {\wakeart};
  \end{scope}
  \begin{scope}
    \clip (70,38.5) rectangle (124.5,152);
    \node[anchor=south west] at (57.4286,0) {\wakeart};
  \end{scope}
  \begin{scope}
    \clip (126,0) rectangle (468.5,152);
    \node[anchor=south west] at (0,0) {\wakeart};
  \end{scope}
  \begin{scope}
    \clip (129,8.5) rectangle (236,15);
    \node[anchor=south west] at (116.5,0) {\wakeart};
  \end{scope}
  \node[apod group,text=apodObservation] at (40,175) {Sensors};
  \node[apod group] at (183.5,175) {Frame 4 speed};
  \node[apod group] at (384.6,175) {Absolute error};
  \draw[apod rule] (14,167.5)--(66,167.5) (71.4,167.5)--(296,167.5) (301,167.5)--(467,167.5);
  \node[text=apodObservation] at (40,159) {Frame 8};
  \foreach \xx/\labeltext in {97.4/Reference,154.9/{$R$},212.3/Anchored,269.7/{\bfseries Full APOD},
    327.1/{$R$},384.6/Anchored,442/{\bfseries Full APOD}}
    \node at (\xx,159) {\labeltext};
  \node[rotate=90] at (6,124) {Scene 1};
  \node[rotate=90] at (6,66) {Scene 2};
  \node at (40,24) {Sensor range};
  \node at (40,14) {Scene 1 $[0,4.13]$};
  \node at (40,4) {Scene 2 $[0,1.91]$};
  \node at (182.5,23) {Reference and estimates};
  \node[anchor=west] at (130.5,4) {$\leq0$};
  \node[anchor=east] at (234.5,4) {$\geq2.41$};
  \node at (182.5,4) {Speed};
  \node[anchor=west] at (301,4) {$0$};
  \node[anchor=east] at (467,4) {$0.406$};
  \node at (384,4) {Absolute error};
  \pgfresetboundingbox
  \path[use as bounding box] (0,0) rectangle (468,180);
\end{tikzpicture}}
\endgroup
\caption{\textbf{Reconstructing earlier speed in two cylinder wakes.} Speed and absolute error use decoded data units. Reference and estimated speeds share the reference color limits. Errors use unclipped predictions. For the scene~1 mask, fluid-only errors are $1.31\%$ ($R$), $1.49\%$ (Anchored) and $1.50\%$ (Full APOD, correction off).}
\label{fig:cylinder-fields}
\end{figure}

For bounded flow, APOD disables PDE correction ($E\equiv0$). Overwrite restores cylinder speed without changing fluid error. With the transplanted schedule, anchoring lowers fluid error in both directions. Under the released schedule, the paired interval for that change includes zero in each direction (Tables~\ref{tab:supp-path-bounded} and~\ref{tab:supp-other}). The anchored pipelines agree on all 16 replays once the released surrogate is disabled (Appendix~\ref{app:bounded-replay}).

Inverse fluid error falls from $1.60\%$ to $1.54\%$ in scene~1 (136/218 masks improve) and $3.01\%$ to $1.74\%$ in scene~2 (205/210). Figure~\ref{fig:cylinder-fields} shows a scene~1 mask on which APOD does worse. Forward means ($R$/APOD) are $1.97/1.53\%$ in scene~1 and $2.99/2.12\%$ in scene~2.

\clearpage

\subsection{Output stages}
\label{sec:matched-controls}
\begin{figure}[H]
\centering
\begingroup
\resizebox{.99\linewidth}{!}{%
\begin{tikzpicture}[x=1bp,y=1bp,inner sep=0pt,outer sep=0pt,
    every node/.style={apod label}]
  \node[anchor=south west] at (0,14) {\includegraphics{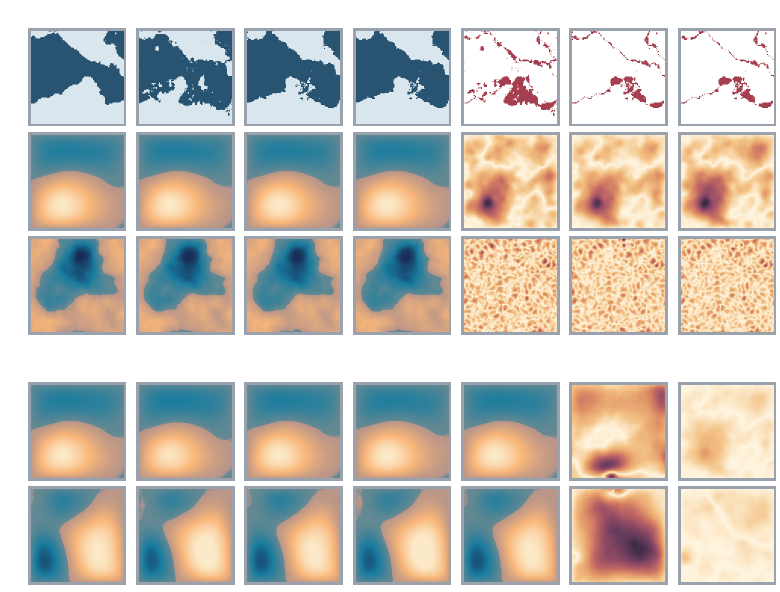}};
  \node[apod badge] at (6,292) {a};
  \draw[apod rule] (217,145)--(217,283) (270,22)--(270,119);
  \foreach \xx/\labeltext in {37/Reference,89/{$R$},141/{$R+Z$},193/{\bfseries Full APOD},245/{$R$ error},297/{$R+Z$ error},349/{APOD error}}
    \node at (\xx,292) {\labeltext};
  \foreach \yy/\labeltext in {260/{Darcy class},210/{Poisson solve},160/{NS raw},91/Poisson,41/Helmholtz}
    \node[rotate=90] at (3.5,\yy) {\labeltext};
  \node[apod badge] at (6,129) {b};
  \foreach \xx/\labeltext in {37/{Reference $u$},89/{$R$ raw $\hat u$},141/{$R$ solver},193/{APOD\\raw $\hat u$},245/{APOD\\solver},297/{APOD\\raw error},349/{APOD\\solved error}}
    \node[align=center] at (\xx,127.5) {\labeltext};
  \foreach \shade/\yy/\labeltext in {apodClassHigh/276/{$a=12$},apodClassLow/264/{$a=3$},apodMisclassified/252/{misclassified}} {
    \filldraw[fill=\shade,line width=1.2bp] (380,\yy) rectangle ++(6,6);
    \node[anchor=west] at (390,\yy+3) {\labeltext};
  }
  \foreach \yy/\flabel/\elabel/\spanval/\errval in
    {192/{$u$ ($10^{-2}$)}/{$|\hat u-u^\star|$}/1.81/{2.31{\cdot}10^{-4}},
     142/{$\omega_0$ ($\mathrm{s}^{-1}$)}/{$|\hat\omega_0-\omega_0^\star|$}/1.13/0.143,
     72/{$u$ ($10^{-2}$)}/{$|\hat u-u^\star|$}/1.81/{7.3{\cdot}10^{-4}},
     22/{$u$ ($10^{-3}$)}/{$|\hat u-u^\star|$}/8.52/{1.09{\cdot}10^{-3}}} {
    \node[anchor=south west] at (380,\yy) {\includegraphics[page=7,angle=90,width=3.5bp,height=32bp]{figures/print/overview-panels.pdf}};
    \node[anchor=south west] at (426,\yy) {\includegraphics[page=8,angle=90,width=3.5bp,height=32bp]{figures/print/overview-panels.pdf}};
    \node[anchor=west] at (380,\yy+38) {\flabel};
    \node[anchor=west] at (426,\yy+38) {\elabel};
    \node[anchor=west] at (386,\yy+29) {$+\spanval$};
    \draw[apodInk,line width=1.2bp] (383.5,\yy+16)--(385.2,\yy+16);
    \node[anchor=west] at (386,\yy+16) {$0$};
    \node[anchor=west] at (386,\yy+3) {$-\spanval$};
    \node[anchor=west] at (432,\yy+29) {$\errval$};
    \node[anchor=west] at (432,\yy+3) {$0$};
  }
\end{tikzpicture}}
\endgroup
\caption{\textbf{Matched reconstructions and the common forward solve.} (a) Darcy shows permeability classes (threshold $7.5$), Poisson the solved response, and periodic flow initial vorticity before refinement. (b) The common solver uses each sampler's source. Static responses and errors use decoded data units. Raw and solved APOD errors share a scale within each row. The Poisson error range is wider in (b) than in (a).}
\label{fig:matched-reconstructions}
\end{figure}

Across 1,000 cases, raw released/APOD errors average $7.81/16.44\%$ for Poisson and $14.05/17.54\%$ for Helmholtz. Solving from each inferred source narrows the gap between samplers. On the 1,000-case cohorts, the intervals for the mean paired APOD-to-released solved-error ratio include one for both Poisson and Helmholtz (Table~\ref{tab:paired-controls}). On 1,000 cases per forward task, the selected interpolant gives lower mean error than either sampler with the same solver (Table~\ref{tab:solver-controls}). Table~\ref{tab:raw-and-solved} compares both stages on 200 matched cases. Figure~\ref{fig:matched-reconstructions} illustrates the change in the response field.

\begin{table}[H]
\centering
\caption{\textbf{Raw and common-solver forward errors (\%).} Relative $L^2$ means use the same 200 matched problems per task. The common solver uses each method's own inferred input. Bold marks the lowest displayed mean separately within each task and output stage, including ties at the displayed precision.}
\label{tab:raw-and-solved}
\apodcomparisonsetup
\setlength{\tabcolsep}{5pt}
\renewcommand{\arraystretch}{1.13}
\begin{tabular*}{\linewidth}{@{\extracolsep{\fill}}lrrr@{\hspace{16pt}}rrr@{}}
\toprule
& \multicolumn{3}{c}{\makebox[0pt]{\apodtablehead{Sampled response (\%) $\downarrow$}}} & \multicolumn{3}{c}{\makebox[0pt]{\apodtablehead{Common solver (\%) $\downarrow$}}} \\
\cmidrule(lr){2-4}\cmidrule(lr){5-7}
\apodtablehead{Task} & \multicolumn{1}{c}{\apodtablehead{$R$}} & \multicolumn{1}{c}{\apodtablehead{$R+Z$}} & \multicolumn{1}{c}{\apodtablehead{$A_4$}} & \multicolumn{1}{c}{\apodtablehead{$R$}} & \multicolumn{1}{c}{\apodtablehead{$R+Z$}} & \multicolumn{1}{c}{\apodtablehead{$A_4$}} \\
\midrule
Darcy & 6.62 & \textbf{4.98} & 5.00 & 2.81 & \textbf{2.59} & \textbf{2.59} \\
Periodic NS & 4.54 & 4.34 & \textbf{4.16} & 3.32 & 3.24 & \textbf{3.23} \\
Poisson & \textbf{7.24} & 13.76 & 14.43 & 2.23 & \textbf{2.12} & 2.20 \\
Helmholtz & \textbf{12.81} & 16.03 & 16.07 & 2.28 & \textbf{2.26} & 2.31 \\
\bottomrule
\end{tabular*}
\end{table}

For 933 of 1,000 initial vorticity fields, cubic interpolation followed by the flow solver gives lower error than the APOD pipeline.

\clearpage

\subsection{Which inverse targets respond to correction?}
\label{sec:cost}\label{sec:reproduction-gap}

\begin{figure}[H]
\centering
\resizebox{.96\linewidth}{!}{%
\begin{tikzpicture}[x=1bp,y=1bp,inner sep=0pt,outer sep=0pt,
  every node/.style={apod label}]
  \path[use as bounding box] (0,0) rectangle (449,260);
  \node[anchor=north west] at (0,248) {\includegraphics[page=1]{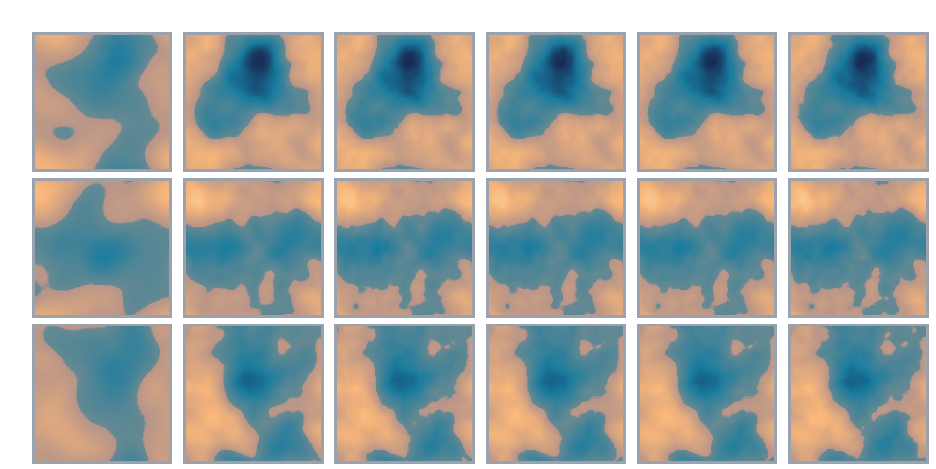}};
  \node[apod group] at (158,254) {Diffusion step $i$ at fixed $T=1\,\mathrm{s}$};
  \node[apod group] at (375.5,254) {Endpoint comparison};
  \draw[apod rule] (16,246.5)--(300,246.5) (306.5,246.5)--(445,246.5);
  \foreach \xx/\step in {49/1000,121.5/1600,194/1900,266.8/1990}
    \node at (\xx,238.7) {$\step$};
  \node at (339.5,238.7) {Before refinement};
  \node at (412,238.7) {Reference};
  \foreach \yy/\problem in {199/1,129/2,59/3}
    \node[rotate=90] at (5.5,\yy) {Problem \problem};
  \draw[apodInk,line width=1.2bp] (273,14)--(273,12);
  \node[anchor=east] at (196,12) {Initial vorticity $\omega_0$ ($\mathrm{s}^{-1}$)};
  \node[anchor=south west] at (207,14) {\includegraphics[page=2,width=132bp,height=3.6bp]{figures/print/apod-periodic-cases.pdf}};
  \node[anchor=west] at (207,6) {$-1.13$};
  \node at (273,6) {$0$};
  \node[anchor=east] at (339,6) {$+1.13$};
\end{tikzpicture}}
\caption{\textbf{Initial vorticity emerges over the course of sampling.} Each row tracks one periodic inverse problem. Four snapshots of the decoded initial-vorticity channel of the corrected pair $c_i$ are followed by the sampler output before refinement and the reference. All rows share a vorticity scale in inverse seconds. The indices count diffusion steps from zero ($N=2000$). The terminal observations come from the same physical time in every column.}
\label{fig:inverse-trajectory}
\end{figure}

Periodic inverse flow observes terminal vorticity. A change in the unmeasured initial field can reach a distant sensor. Figure~\ref{fig:inverse-trajectory} follows three reconstructions through sampling.

For $m=128^2$ terminal-grid values and rollout mismatch $r=\mathcal S_{\Delta t}(\omega_0)-\omega_T$, the normalized residual energy in physical field variables is $E_{\rm phys}(\omega_0,\omega_T)=\|r\|_2^2/(2mc_\omega^2)$. Its gradients are
\[
 \nabla_{\omega_0}E_{\rm phys}=\frac{J_{\mathcal S}(\omega_0)^\top r}{m c_\omega^2},
 \qquad \nabla_{\omega_T}E_{\rm phys}=-\frac{r}{m c_\omega^2}.
\]
For the decoded pair $x=\phi(z)$ and decoder Jacobian $J_\phi$, the model-coordinate gradient is $\nabla_z E(z)=J_\phi^\top\nabla_x E_{\rm phys}(\phi(z))$. Projection keeps the entire initial gradient and removes the terminal sensor components. A mismatch at a fixed sensor still enters the initial gradient through the rollout Jacobian.

The inverse correction uses $\Delta t=0.0025\,\mathrm{s}$ and calibration uses $0.005\,\mathrm{s}$. With the correction rollout fixed, correcting before anchoring gives lower sampled error in two disjoint 200-problem cohorts. After refinement both paired intervals for the ordering difference include zero (Appendix~\ref{app:rollout-controls}).

To refine initial vorticity $w$, let $P_T$ extract the sensor entries of a terminal grid field and $y_T$ be the corresponding vector of physical readings. We minimize $\|P_T\mathcal S_{\Delta t}(w)-y_T\|_2^2/\max\{\|y_T\|_2^2,10^{-12}\,\mathrm{s}^{-2}\}$ with 1,000 Adam steps at learning rate $0.003$. On 200 matched problems, APOD reaches $6.534\%$. From interpolated readings, 6,128 steps give $7.621\%$ at similar measured cost. On 1,000 problems the same 1,000-step refinement gives $6.755\%$ for $R$ and $6.376\%$ for APOD (Appendix~\ref{app:solver-controls}).

\clearpage

\begin{figure}[H]
\centering
\begingroup
\resizebox{.99\linewidth}{!}{%
\begin{tikzpicture}[x=1bp,y=1bp,inner sep=0pt,outer sep=0pt,
    every node/.style={apod label}]
  \node[anchor=south west] at (0,176) {\includegraphics{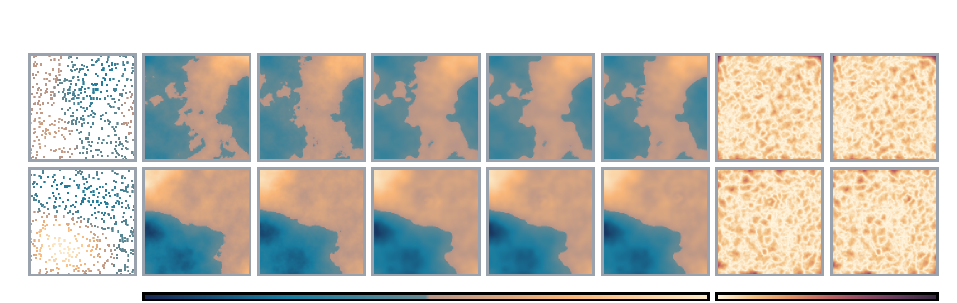}};
  \node[anchor=south west] at (0,42) {\includegraphics{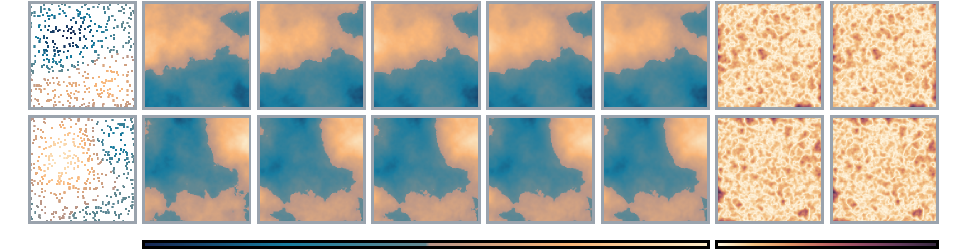}};
  \node[apod group,text=apodObservation] at (39.5,330) {Observed};
  \node[apod group] at (204.5,330) {Reference and estimated sources};
  \node[apod group] at (397,330) {Absolute error};
  \draw[apod rule] (14,322)--(65,322) (69,322)--(340,322) (344,322)--(450,322);
  \foreach \xx/\columnname in {39.5/{Solution $u$\\($10^{-2}$)},94.5/{Source $f$},149.5/{$R$},
    204.5/{$R+Z$},259.5/{Uncorrected\\APOD},314.5/{\bfseries Full APOD},
    369.5/{Uncorrected\\APOD},424.5/{\bfseries Full APOD}}
    \node[align=center] at (\xx,308.5) {\columnname};
  \foreach \yy/\equation/\panelid in {239/Poisson/a,105/Helmholtz/b} {
    \node[apod badge] at (6.5,\yy+48) {\panelid};
    \node[rotate=90] at (5,\yy) {\equation\ inverse};
  }
  \foreach \yy/\solution/\source/\err in {177/{1.30}/{1.01}/{0.281},43/{1.03}/{0.796}/{0.222}} {
    \node[anchor=south west] at (14,\yy) {\includegraphics[page=7,width=51bp,height=3bp]{figures/print/overview-panels.pdf}};
    \node[anchor=west] at (11,\yy-6) {$-\solution$};
    \node at (39.5,\yy-6) {$0$};
    \node[anchor=east] at (66,\yy-6) {$+\solution$};
    \node[anchor=west] at (69,\yy-6) {$-\source$};
    \draw[apodInk,line width=1.2bp] (39.5,\yy)--(39.5,\yy-2) (204.5,\yy)--(204.5,\yy-2);
    \node at (204.5,\yy-6) {$0$};
    \node[anchor=east] at (340,\yy-6) {$+\source$};
    \node[anchor=west] at (344,\yy-6) {$0$};
    \node at (393,\yy-6) {absolute error};
    \node[anchor=east] at (450,\yy-6) {$\err$};
  }
\end{tikzpicture}}
\endgroup
\caption{\textbf{Inferring a source from sparse solution values.} Each equation contributes two examples. Observed solutions, source estimates and absolute source errors use separate scales in decoded data units. Each scale is shared across its two examples and all methods in the group. Comparing Uncorrected and Full APOD holds observation conditioning fixed.}
\label{fig:static-inverse-fields}
\end{figure}

For Poisson and Helmholtz inverse, the sensors measure the solution $u$ and the target is its source $f$. Figure~\ref{fig:static-inverse-fields} shows two problems for each equation. Reconstructions can capture the broad source pattern while differing in local detail between solution measurements.

The five-point stencil explains an ambiguity in these reconstructions. For a small amplitude $\epsilon$ and a field $v$ supported on one unobserved interior node, perturb $u$ by $\epsilon v$ and the source by $\epsilon(\Delta_h+\kappa I)v$. The observations, boundary values and equation residual stay fixed although the source changes. The prior must distinguish such pairs. In the four displayed cases, switching correction on preserves the broad source structure, and local errors remain visible in both APOD error columns. A target-error bound requires the additional restricted stability condition in Appendix~\ref{sec:theory-target}.

Across 200 problems, the schedule transplant and full APOD both reduce mean inverse source error relative to $R$. Against the Anchored baseline, full APOD increases Helmholtz inverse error by $0.033$ percentage points. On Poisson forward, the same comparison increases solved-response error by $0.077$ points. Both methods use the same interior stencil for each task. APOD adds normalized boundary residuals and changes where the gradient enters sampling (Appendix~\ref{app:supplementary-matches}).

The external comparisons depend on the output stage for DDNM and on the adapter for FunDPS. At 2,000 steps, DDNM gives lower raw Poisson forward error than APOD ($12.81\%$ versus $14.43\%$) and higher solved error ($3.20\%$ versus $2.20\%$). The corrected FunDPS adapter returns finite samples on all 200 Helmholtz and all 200 periodic inverse problems. It also completes both bounded directions on all 428 masks. Table~\ref{tab:supp-external} distinguishes these common-mask runs from the published evaluations.

\clearpage

\FloatBarrier

\section{What the physical update changes}
\label{sec:discussion}\label{sec:conclusion}
Terminal vorticity constrains the initial field through the flow map. The raw-path controls differentiate through the denoiser. APOD differentiates a squared rollout error at a detached field, projects onto free entries and integrates with the corrected estimate. The gain over both raw-path controls persists after refinement. The compared updates differ in objective, gradient path, integration and timing. In 200 trajectories traced in both orders, every estimate admitted by the noise gate cleared the energy threshold. Backtracking shortened some trials before anchoring and none afterward (Appendix~\ref{app:rollout-controls}). The threshold also affects trial size through the excess energy. Omitting the threshold, effective cap and acceptance test together gives $9.27\%$ sampled inverse error. Omitting only the test gives $9.30\%$, as does the full rule (Table~\ref{tab:ablation}).

With zero Dirichlet data, the error in a recomputed Poisson response is the inverse discrete Laplacian applied to the source error. In an eigenmode $v_k$ of $-\Delta_h$ with eigenvalue $\lambda_k>0$, a source error $\alpha_k v_k$ contributes $-(\alpha_k/\lambda_k)v_k$ to the response error. Across 200 FunDPS cases, the highest measured band contains on average $84.4\%$ of the interior squared error in the sampled response. After solving from the inferred source, the lowest two bands contain $95.7\%$ on average (Appendix~\ref{app:solver-controls}). This shift in the distribution of error is consistent with attenuation of high-frequency source errors.

The Darcy comparison depends on the target metric. In the eight-candidate Darcy study, adjusted $R$ and Darcy-specific APOD give forward errors of $2.81\%$ and $2.92\%$, respectively, and inverse cell errors of $6.55\%$ and $7.55\%$. Relative to the released defaults, adjusting the sampler lowers cell misclassification from $7.95\%$ to $6.55\%$ and raises coefficient relative $L^2$ error from $33.8\%$ to $39.7\%$. With the generator-consistent residual and its adjusted weight, $R_{\rm CT}$ gives nearly the same means as turning PDE guidance off (Appendix Table~\ref{tab:supp-darcy}).

In a separate cost study on periodic inverse problems $900$--$999$, we rescaled guidance for shorter runs of $R$ and used a different APOD correction weight. Three $R$ draws averaged in field space give $7.76\%$ mean error, versus $9.34\%$ for one APOD draw, with $6.0\%$ less measured sampling time. After one refinement the errors are $5.547\%$ and $6.564\%$, respectively (Appendix~\ref{app:solver-controls}).

Applying the correction requires a residual for the fields represented by the prior and a mask of their measured coordinates. The bounded-flow prior represents speed alone. APOD restores the known cylinder speed, and its physical correction is inactive. Disabling the released speed surrogate reconciles the two anchored sampling paths in the replay and slightly raises mean fluid error in both directions (Table~\ref{tab:supp-path-bounded}(c)). Other field representations expose different physical constraints, as in geometry-aware finite-element neural fields \citep{structurePreserving}.

\paragraph{Limitations.} The raw-path comparison covers two weights for one time-dependent inverse problem. The solver-only comparison uses three prespecified initialization rules and a single sensor-fit objective. Most of the bounded-flow inverse gain comes from the second of two wakes. Each protocol uses noiseless sensors and one observation budget. Experimental measurements, such as those in RealPDEBench, carry sensor noise \citep{realPDEBench}. At a fixed prediction the anchor passes a fraction $s_i$ of an additive sensor perturbation to the field (Lemma~\ref{lem:masked-proximal}). The final overwrite copies the measured value in full.

\section*{Broader impacts}
In subsurface monitoring, wells constrain pressure locally. Inferred permeability between wells depends on the flow equation and the prior, so decisions there should account for reconstruction uncertainty.

\section*{Reproducibility}
The \href{https://github.com/generativepde/DiffusionPDE/tree/1e2bc8b9e312f3a936630a30d2f49aedabf0cea7}{DiffusionPDE release} supplies the test fields and checkpoints. Paired runs use the masks and seeds in Appendix~\ref{app:protocol} and either the baseline update~\eqref{eq:baseline} or Algorithm~\ref{alg:apod} with the coefficients in Table~\ref{tab:calibration-values}. Appendices~\ref{app:artifact-inventory} and~\ref{app:field-evidence} specify the estimators and field selection.

\FloatBarrier
\label{page:main-text-end}
\clearpage
\label{page:references-start}
\bibliography{apod_tmlr}
\bibliographystyle{tmlr}
\label{page:references-end}
\clearpage
\appendix
\raggedbottom
\setcounter{figure}{0}
\setcounter{table}{0}
\setcounter{algorithm}{0}
\renewcommand{\thealgorithm}{A\arabic{algorithm}}
\providecommand{\theHalgorithm}{}
\renewcommand{\theHalgorithm}{appendix.\arabic{algorithm}}
\renewcommand{\thetable}{A\arabic{table}}
\renewcommand{\theHtable}{appendix.\arabic{table}}
\renewcommand{\thefigure}{A\arabic{figure}}
\renewcommand{\theHfigure}{appendix.\arabic{figure}}
\label{page:appendix-start}
\section{Local guarantees and their proofs}
\label{app:theory-full}
\label{sec:theory-full}
\label{app:proofs}
Let $\obsproj=\obsproj^\top=\obsproj^2$ project onto the observed entries of a model field $z$, and let $\freeproj=I-\obsproj$ project onto the remaining entries. The observation vector $\bar y$ in model coordinates satisfies $\obsproj\bar y=\bar y$. We denote the reference model field by $z^\star$ and its decoded physical field by $x^\star=\phi(z^\star)$.
The implemented numerical energy is $E(z)=\|\mathcal F(z)\|_2^2/(2m)$,
with $m$ residual components. For bounded speed-only fields, $E\equiv0$,
so the local corrector returns its anchored field.

\subsection{Relaxed anchoring and threshold limits}
\label{sec:theory-anchor}
\begin{lemma}[Contraction of observation error]
\label{lem:masked-proximal}
For a prediction $q$ and anchor weight $s\in[0,1]$, the anchored field $p=q+s\obsproj(\bar y-q)$ satisfies
\begin{equation}
\freeproj p=\freeproj q,\qquad \obsproj p-\bar y=(1-s)(\obsproj q-\bar y).
\label{eq:th-mask-contraction}
\end{equation}
Let $e_y$ denote additive sensor noise in model coordinates, supported on the measured entries. For $\bar y=\obsproj z^\star+e_y$ and $\obsproj e_y=e_y$,
$\|\obsproj(p-z^\star)\|_2\le(1-s)\|\obsproj(q-z^\star)\|_2+s\|e_y\|_2$.
Given a noise bound $\epsilon_y\ge\|e_y\|_2$, the discrepancy weight
$s=[1-\epsilon_y/\|\obsproj q-\bar y\|_2]_+$, with $s=0$ at zero denominator,
gives observed mismatch $\min\{\|\obsproj q-\bar y\|_2,\epsilon_y\}$.
\end{lemma}
\begin{proof}
Apply $\freeproj$ and $\obsproj$ to $p$ using $\freeproj\obsproj=0$.
The triangle inequality for $\obsproj(p-z^\star)=(1-s)\obsproj(q-z^\star)+se_y$
gives the noisy-data bound. Substituting the discrepancy choice in
\eqref{eq:th-mask-contraction} gives the identity.
\end{proof}
This identity gives a discrepancy rule for noisy sensors. The experiments use noiseless data and the gate in \eqref{eq:gate-schedule}.

The switch and reference fractions $f_{\rm gate}$ and $f_{\rm ref}$ index the noise schedule and select positive levels $\sigma_{\rm gate}$ and $\sigma_{\rm ref}$ on the noise schedule. With activation $\psi:\mathbb R\to[0,1]$ nondecreasing, log-noise width $\ell_{\rm g}>0$, activation floor $\epsilon_{\rm g}\in(0,1)$ and inverse-noise exponent $\gamma_{\rm g}>0$, the anchor weight at positive noise $\sigma$ is
\begin{equation}
s(\sigma)=\left[\epsilon_{\rm g}+(1-\epsilon_{\rm g})
\psi\!\left(\frac{\log(\sigma_{\rm gate}/\sigma)}{\ell_{\rm g}}\right)\right]
\min\!\left\{1,\left(\frac{\sigma_{\rm ref}}{\sigma}\right)^{\gamma_{\rm g}}\right\}.
\label{eq:gate-schedule}
\end{equation}
\begin{samepage}
\begin{proposition}[Gate and threshold limits]
\label{prop:annealing}
For the activation in \eqref{eq:gate-schedule}, write $\psi_\infty=\lim_{t\to\infty}\psi(t)$. As $\sigma$ decreases to zero, the gate increases monotonically to $\epsilon_{\rm g}+(1-\epsilon_{\rm g})\psi_\infty$. Its limit is one when $\psi_\infty=1$. Endpoint clamping at the smallest positive
table noise $\sigma_{\rm cal,min}$ gives the following limit for the threshold $\tau(\sigma)$
\begin{equation}
\lim_{\sigma\downarrow0}\tau(\sigma)
=\mu[c_{\rm disc}+c_{\rm unc}(\sigma_{\rm cal,min})].
\label{eq:th-floor-limit}
\end{equation}
For $\mu>0$, either positive bracketed term makes this limit positive.
\end{proposition}
\end{samepage}
\begin{proof}
Both nonnegative factors are nondecreasing as noise falls.
The inverse-noise factor is one for $\sigma\le\sigma_{\rm ref}$,
and the activation tends to $\psi_\infty$. Endpoint clamping returns
$c_{\rm unc}(\sigma_{\rm cal,min})$ throughout $0<\sigma\le\sigma_{\rm cal,min}$.
\end{proof}

\subsection{Free-coordinate descent by finite search}
\label{sec:theory-correction}
At one denoising call, let $v$ be the noisy state, $q$ its prediction, $p$ the anchor, and $\tau$ the threshold. Set $\Delta=[E(p)-\tau]_+$, $g=\nabla E(p)$, $g^\perp=\freeproj g$,
$G=\|g^\perp\|_2^2$, and $B=\rho_{\rm pde}\|\freeproj(v-q)\|_2$ with $\rho_{\rm pde}\ge0$.
For $0\le s\le1$ and $\epsilon_{\rm num}>0$, the proposal is
\begin{equation}
\eta=s\min\!\left\{\frac{\Delta}{G+\epsilon_{\rm num}},
                    \frac{B}{\sqrt G+\epsilon_{\rm num}}\right\},
\qquad \delta=-\eta g^\perp.
\label{eq:th-active-step}
\end{equation}

\begin{theorem}[Support, step bounds, and finite descent]
\label{thm:free-armijo}
Every trial $t_\alpha=p+\alpha\delta$, $0\le\alpha\le1$, satisfies
\begin{equation}
\obsproj t_\alpha=\obsproj p,\qquad
\|t_\alpha-p\|_2\le sB,\qquad
-\alpha\langle g,\delta\rangle=\alpha\eta G\le s\Delta .
\label{eq:th-free-bound}
\end{equation}
The final bound limits predicted first-order reduction. Accepted Armijo
trials with $c_{\rm A}\in(0,1)$ satisfy
\begin{equation}
E(t_\alpha)\le E(p)-c_{\rm A}\alpha\eta G,\qquad
[E(t_\alpha)-\tau]_+\le[\Delta-c_{\rm A}\alpha\eta G]_+.
\label{eq:th-excess-descent}
\end{equation}
Assume a nonzero proposal enters the trial loop and $\nabla E$ is
$L$-Lipschitz on the segment from $p$ to $p+\delta$. With contraction factor $\beta\in(0,1)$ and at most $K\ge0$ reductions, the search tests $\alpha=1,\beta,\ldots,\beta^K$. A trial passes in exact arithmetic
if $L=0$ or $\beta^K\eta\le2(1-c_{\rm A})/L$.
If every trial fails, the routine returns $p$.
\end{theorem}
\begin{proof}
Using $\obsproj\delta=0$ and $\langle g,g^\perp\rangle=G$, the two branches of
\eqref{eq:th-active-step} give the trial bounds. Subtracting $\tau$
from the Armijo energy inequality and taking the positive part gives
the excess bound. For finite acceptance, the descent lemma gives
\[
E(t_\alpha)\le E(p)-\alpha\eta G+
                 \tfrac{L}{2}(\alpha\eta)^2G.
\]
The stated condition ensures $L\alpha\eta\le2(1-c_{\rm A})$ at
$\alpha=\beta^K$, so Armijo holds. All comparisons keep
$p$, $E$, and $\tau$ fixed.
\end{proof}

\subsection{From residual energy to target error}
\label{sec:theory-target}
\begin{proposition}[Target error under local stability]
\label{prop:metric-control}
Let $\mathcal M\subseteq\mathbb R^d$ be a specified admissible set of model fields containing $z^\star$, and write $B_{r_{\rm loc}}(z^\star)$ for the Euclidean ball of radius $r_{\rm loc}>0$ centered at $z^\star$. Suppose a finite stability constant $C$ satisfies the following inequality for every $z\in\mathcal M\cap B_{r_{\rm loc}}(z^\star)$, where $\targetproj$ selects the physical target.
\begin{equation}
\|\targetproj(\phi(z)-\phi(z^\star))\|_2
\le C\bigl(\|\obsproj(z-z^\star)\|_2+
\|\mathcal F(z)-\mathcal F(z^\star)\|_2\bigr).
\label{eq:th-stability-assumption}
\end{equation}
For $\bar y=\obsproj z^\star+e_y$ and
$d_\star=\max\{\|\targetproj\phi(z^\star)\|_2,10^{-12}\}$,
the relative error of the decoded target satisfies
\begin{equation}
\frac{\|\targetproj(\phi(z)-x^\star)\|_2}{d_\star}
\le \frac{C}{d_\star}\bigl(\|\obsproj z-\bar y\|_2+\|e_y\|_2+
\sqrt{2mE(z)}+\sqrt{2mE(z^\star)}\bigr).
\label{eq:th-relative-control}
\end{equation}
\end{proposition}
\begin{proof}
Apply the triangle inequality to the observation and residual differences
in \eqref{eq:th-stability-assumption}, then divide by $d_\star$.
\end{proof}
When both $p$ and its accepted nonzero trial belong to $\mathcal M\cap B_{r_{\rm loc}}(z^\star)$, the trial preserves the observation term and reduces the energy term in \eqref{eq:th-relative-control}. The two bounds can be ordered even when the realized target errors have the opposite order. One explicit choice of admissible set is $\mathcal M=z^\star+V$, where $V$ is a prescribed linear space of perturbations. Write $J_{\mathcal F}$ for the Jacobian of an affine residual, $J_\phi$ for the affine decoder's Jacobian and $\|\cdot\|_{\rm op}$ for the induced Euclidean operator norm. If $\|(\obsproj v,J_{\mathcal F}v)\|_2\ge\lambda_{\rm stab}\|v\|_2$ for every $v\in V$ and some $\lambda_{\rm stab}>0$, then $C=\|\targetproj J_\phi\|_{\rm op}/\lambda_{\rm stab}$ suffices.

Consider the actual Poisson or Helmholtz inverse target $f$. Take a field $v$ supported at one unobserved interior solution node, and set $L_{h,\kappa}=\Delta_h+\kappa I$ with $\kappa=0$ or $1$. For scalar amplitude $\epsilon$, perturb the solution by $\epsilon v$ and the interior source by $\epsilon L_{h,\kappa}v$, keeping the boundary entries fixed. The measured solution values, the Dirichlet data and the residual $L_{h,\kappa}u-f$ are identical before and after the perturbation. The source changes because $L_{h,\kappa}v\ne0$. Applying the inverse of the affine decoder to these physical pairs gives model fields arbitrarily close to $z^\star$ as $\epsilon\to0$. Thus \eqref{eq:th-stability-assumption} fails on the unrestricted joint-field space for these inverse targets. Applying the bound to a learned set of fields would require establishing the restricted stability condition for that set. Darcy cell labels and subsequent forward solves use separate output maps.

\section{Sampling implementation}
\label{app:implementation}
Hyperparameters and calibration tables are fixed before final evaluation.
The current state and observations determine each local step coefficient
in the sampler of Section~\ref{sec:method}.

\subsection{Conditioned reference and gating}
\label{app:correction-equations}
At evaluation index $j$ with noise $\sigma_j>0$, the corrector receives a state $v$ and its raw denoised prediction $q$. It detaches both arguments before constructing the reference
\begin{equation}
p=q+s_j\obsproj(\bar y-q).
\label{eq:projection}
\end{equation}
The identities $\obsproj=\obsproj^\top=\obsproj^2$, $\freeproj=I-\obsproj$, and $\obsproj\bar y=\bar y$ give $\freeproj p=\freeproj q$ and $\obsproj p-\bar y=(1-s_j)(\obsproj q-\bar y)$, with exact projection at $s_j=1$. For $s_j<1$, direct substitution with $\lambda_{\rm a}=s_j/(1-s_j)$ gives $p-q+\lambda_{\rm a}\obsproj(\obsproj p-\bar y)=0$, the optimality condition for minimizing $\|w-q\|_2^2/2+\lambda_{\rm a}\|\obsproj w-\bar y\|_2^2/2$ over candidate fields $w$. Thus $p$ is the proximal point.

At the $j$th evaluation the gate is $s_j=s(\sigma_j)$ from \eqref{eq:gate-schedule}. For scalar bounds $a\le b$, define $\operatorname{clip}(t,a,b)=\min(b,\max(a,t))$. Let $t=\log(\sigma_{\rm gate}/\sigma_j)/\ell_{\rm g}$ and $\chi=\operatorname{clip}((t+1)/2,0,1)$. The activation is the clipped logistic $(1+\exp[-\operatorname{clip}(t,-700,700)])^{-1}$, arctangent $1/2+\arctan(t)/\pi$, smoothstep $3\chi^2-2\chi^3$, or smootherstep $6\chi^5-15\chi^4+10\chi^3$.
A schedule fraction $f$ selects the positive noise level at index
$\min(N-1,\lfloor fN\rfloor)$. The gate limit follows the activation limit in Proposition~\ref{prop:annealing}. For the clipped logistic this limit uses $(1+\exp(-700))^{-1}$, which rounds to one in floating-point arithmetic. Terminal overwrite imposes exact agreement after the finite schedule.

\subsection{Residual calibration}
\label{app:calibration}
The normalized runtime residual $\mathcal F$ includes physical decoding
and defines $E(z)=\|\mathcal F(z)\|_2^2/(2m)$ over $m$ components.
Calibration energies use a fixed-reference operator $\mathcal F_{\rm cal}$
with $m_{\rm cal}$ components. The intervention threshold is
\begin{equation}
\tau_j=\mu[c_{\rm disc}+c_{\rm unc}(\sigma_j)],\qquad \mu\ge0.
\label{eq:floor}
\end{equation}
The discrepancy scale $c_{\rm disc}$ is the empirical $0.95$ quantile
of reference-field energies under $\mathcal F_{\rm cal}$.
For each calibration field $z^\star$, estimate the residual response
with its own observations. The affine projector $\Pi_{\bar y}(w)=\freeproj w+\bar y$ restores these measurements exactly.
Let $\widehat{\mathbb E}_{\rm cal}$ denote the empirical average over fields and their recorded Gaussian draws $\xi$. The change in the residual vector, $\delta\mathcal F_\sigma$, and its mean energy are
\begin{subequations}
\label{eq:calibration-main}
\begin{align}
\delta\mathcal F_\sigma
&=\mathcal F_{\rm cal}\!\left(\Pi_{\bar y}(D_\theta(z^\star+\sigma\xi,\sigma))\right)
-\mathcal F_{\rm cal}(\Pi_{\bar y}(z^\star)),\\
c_{\rm unc}(\sigma)
&=\widehat{\mathbb E}_{\rm cal}\frac{\|\delta\mathcal F_\sigma\|_2^2}{2m_{\rm cal}}.
\label{eq:calibration}
\end{align}
\end{subequations}
At each noise level, the calibration draws one Gaussian noise realization per field.
Calibration evaluates $\mathcal F_{\rm cal}$ on reference fields with the measurements restored exactly. During sampling, $E(p)$ uses the runtime operator and the current relaxed anchor. The table supplies an empirical energy scale for the decision to intervene.

All ten task directions use reference indices $0$--$4$, per-problem masks with base seed zero, Gaussian noise seed $1729$, and the ascending noise grid
$\{0.002,\allowbreak 0.01,\allowbreak 0.05,\allowbreak 0.2,\allowbreak 1,\allowbreak 4,\allowbreak 16,\allowbreak 80\}$.
The static Poisson and Helmholtz masks select 500 positions in the observed channel. The bounded calibration source-scene sequence is $(1,2,1,2,1)$.
Calibration uses the reference discretization.
Table~\ref{tab:calibration-values} gives the numerical coefficients. Runtime lookup interpolates linearly in log noise and clamps endpoints.
For bracketing levels $a\le\sigma\le b$, the weight
$w=(\log\sigma-\log a)/(\log b-\log a)$ gives
$(1-w)c_{\rm unc}(a)+wc_{\rm unc}(b)$.
Below the smallest table noise $\sigma_{\rm cal,min}$, the threshold remains
$\mu[c_{\rm disc}+c_{\rm unc}(\sigma_{\rm cal,min})]$.

Periodic NS calibration uses reference rollout step $\Delta t=0.005$,
with separate fixed steps for the forward and inverse correctors.
Both runtime rollouts use the threshold fitted at this common reference time step.
All ten calibrations use reference truth from the released testing files. For the eight non-bounded directions, indices $0$--$4$ belong to the full $0$--$999$ evaluation and are disjoint from the paired study on $500$--$699$. For bounded flow the same two scenes appear in calibration and evaluation. Three calibration (scene, mask-index) keys coincide with evaluation keys, $(1,0)$, $(1,2)$ and $(1,4)$. The APOD energy for those speed fields is identically zero. Table~\ref{tab:x1k-subsets} also reports errors after excluding calibration indices.

Five of the eight active task directions use $\mu\leq0.01$. Figure~\ref{fig:field-detail} illustrates three accepted updates with $E(p_i)/\tau_i$ between about $290$ and $5{,}700$. In the 200 periodic inverse trajectories with both orders of correction recorded, every estimate admitted by the noise gate exceeded the energy threshold (Appendix~\ref{app:rollout-controls}).

\subsection{Displacement bounds and finite acceptance}
\label{app:proposal}
At the fixed reference $p$, define the residual excess
$\Delta=[E(p)-\tau_j]_+$, gradient $g=\nabla_pE(p)$, free component
$g^\perp=\freeproj g$, and budget $B=\rho_{\rm pde}\|\freeproj(v-q)\|_2$.
Differentiation with respect to the denoised field retains decoder
and numerical-residual derivatives, with the denoiser detached.
For $\epsilon_{\rm num}>0$, form the proposal
\begin{equation}
\eta=s_j\min\!\left\{
\frac{\Delta}{\|g^\perp\|_2^2+\epsilon_{\rm num}},
\frac{B}{\|g^\perp\|_2+\epsilon_{\rm num}}\right\},
\qquad \delta=-\eta g^\perp.
\label{eq:trust}
\end{equation}
The orthogonal projector $\freeproj$ gives $\langle g,g^\perp\rangle=\|g^\perp\|_2^2$.
The first branch limits the predicted first-order energy reduction
$\alpha\eta\|g^\perp\|_2^2$ to $s_j\Delta$ for every trial multiplier $\alpha\in[0,1]$.
The second bounds displacement in model coordinates using the free part of the denoising displacement as the reference length.

With backtracking factor $\beta\in(0,1)$ and reduction limit $K$, the implementation tests
$\alpha\in\{1,\beta,\ldots,\beta^K\}$ in order, forming
$t_\alpha=\freeproj(p+\alpha\delta)+\obsproj p$ to restore conditioned entries.
It accepts the first trial satisfying
\begin{equation}
E(t_\alpha)\le E(p)+c_{\rm A}\alpha\langle g,\delta\rangle
=E(p)-c_{\rm A}\alpha\eta\|g^\perp\|_2^2,\qquad 0<c_{\rm A}<1.
\label{eq:armijo}
\end{equation}
Backtracking varies $\alpha$ across trials. The reference, gradient, threshold,
and initial coefficient remain fixed. It tests at most $K+1$ trials,
including the full step, and returns $p$ if all fail.

Every call conditions the observations. The gate $s_j<s_{\rm skip}$
bypasses residual evaluation. Zero excess, zero free gradient, or negligible
displacement also returns $p$. In exact arithmetic, every trial satisfies
$\obsproj t_\alpha=\obsproj p$ and $\|t_\alpha-p\|_2\le s_jB$.
Since $\freeproj\delta=\delta$ and $\freeproj+\obsproj=I$, the trial is
$t_\alpha=p+\alpha\delta$, as analyzed in Theorem~\ref{thm:free-armijo}.
Explicit restoration enforces the conditioned entries numerically.
Theorem~\ref{thm:free-armijo} bounds accepted-step energy and gives a
sufficient smoothness condition for finite acceptance.

\subsection{Sampling and differentiation paths}
\label{app:sampler}
Each iteration detaches $z_i$ from earlier iterations and makes it a
fresh differentiable leaf for observation guidance. Define
the noise increment $\Delta\sigma_i=\sigma_{i+1}-\sigma_i$ and the raw prediction $q_i=D_\theta(z_i,\sigma_i)$.
The observation path retains the raw computation graph. For
$\sigma_{i+1}>0$, it computes $\zraw=z_i+\Delta\sigma_i(z_i-q_i)/\sigma_i$ and
$\qeval=D_\theta(\zraw,\sigma_{i+1})$. Otherwise,
$\qeval=q_i$. Differentiating the observation mismatch in physical units
$\ell_{\rm obs}(q)=\|\obsproj\phi(q)-y\|_2$ supplies the observation gradient.

The conditioned integrator computes $c_i=\mathcal C_i(z_i,q_i)$,
the slope $k_i=(z_i-c_i)/\sigma_i$, and the Euler state $\zcond=z_i+\Delta\sigma_ik_i$.
At positive next noise, the integrator's second denoiser call evaluates detached
$\zcond$ and produces $q_i'$. Its corrected value $c_i'$ uses the gate and threshold at $\sigma_{i+1}$.
The Heun proposal averages the two corrected slopes. At zero next
noise, the Euler state supplies the integration proposal. The full
update is
\begin{equation}
z_{i+1}=\stopgrad\!\left(
H_i^{\rm corr}-\nabla_{z_i}[\zeta_i\ell_{\rm obs}(\qeval)]
\right).
\label{eq:hybrid}
\end{equation}
Appendix~\ref{app:impl} gives the two observation weights and their
switch iteration. The local corrector differentiates $E$ with respect
to a fresh conditioned field through the decoder and numerical residual.
The observation gradient follows the raw path through both denoiser
inputs when $\sigma_{i+1}>0$, with network parameters frozen.
The look-ahead derivative retains
$\partial \zraw/\partial z_i
=I+(\Delta\sigma_i/\sigma_i)(I-\partial q_i/\partial z_i)$.
The observation coefficient stays fixed during differentiation, and
the implementation detaches any state-derived coefficient.
For a batch with problem index $b$, the code takes the Euclidean norm of the masked physical residual for each problem, then differentiates the sum $\sum_b\zeta_i\ell_{{\rm obs},b}(q_{i,b}^{\rm eval})$. Each summand uses its own mask and measurements. At zero mismatch the implementation takes the zero subgradient.

For bounded flow, let $r_h(q)=[\obsproj\phi(q)-y]_h$ denote the masked speed residual in channel $h=0,1$, including the known cylinder cells in each channel. Both $R$ and APOD use $\ell_{\rm obs}(q)=\sqrt{\|r_0(q)\|_2^2+\|r_1(q)\|_2^2}$ in this study. The \href{https://github.com/generativepde/DiffusionPDE/blob/1e2bc8b9e312f3a936630a30d2f49aedabf0cea7/scripts/generate_ns_bounded.py#L137-L150}{upstream script} uses $\|r_0(q)\|_2+\|r_1(q)\|_2$ before weighting. Its \href{https://github.com/generativepde/DiffusionPDE/blob/1e2bc8b9e312f3a936630a30d2f49aedabf0cea7/configs/ns-bounded-forward.yaml#L21-L22}{forward} and \href{https://github.com/generativepde/DiffusionPDE/blob/1e2bc8b9e312f3a936630a30d2f49aedabf0cea7/configs/ns-bounded-inverse.yaml#L21-L22}{inverse} configurations each weight both channels by $0.5$ through $i=0.8N$ and by $0.05$ thereafter. Our $R$ uses these same weights on the joint norm.

\begin{algorithm}[!htbp]
\caption{Complete APOD sampling procedure}
\label{alg:apod}
\normalsize
\let\AND\relax
\begin{algorithmic}[1]
\REQUIRE Frozen $D_\theta$; $(\obsproj,\bar y,y)$, decoder $\phi$;
$\sigma_0\ge\cdots\ge\sigma_{N-1}>0=\sigma_N$;
$\zeta_i$; local correctors $\mathcal C_j$; output map $\mathcal T_{\rm task}$.
\STATE Sample $\xi\sim\mathcal N(0,I)$; $z_0\gets\sigma_0\xi$; $\freeproj\gets I-\obsproj$.
\FOR{$i=0,\ldots,N-1$}
    \STATE Make $z_i$ a fresh autodifferentiation leaf. Set $\Delta\sigma_i\gets\sigma_{i+1}-\sigma_i$ and $q_i\gets D_\theta(z_i,\sigma_i)$.
    \STATE $\qeval\gets q_i$.
    \IF{$\sigma_{i+1}>0$}
        \STATE $\zraw\gets z_i+\Delta\sigma_i(z_i-q_i)/\sigma_i$.
        \STATE $\qeval\gets D_\theta(\zraw,\sigma_{i+1})$.
    \ENDIF
    \STATE $c_i\gets\mathcal C_i(z_i,q_i)$.
    \STATE $k_i\gets(z_i-c_i)/\sigma_i$; $\zcond\gets z_i+\Delta\sigma_ik_i$.
    \STATE $H_i^{\rm corr}\gets \zcond$.
    \IF{$\sigma_{i+1}>0$}
        \STATE $q_i'\gets\stopgrad\!\bigl(D_\theta(\stopgrad(\zcond),\sigma_{i+1})\bigr)$.
        \STATE $c_i'\gets\mathcal C_{i+1}(\zcond,q_i')$.
        \STATE $H_i^{\rm corr}\gets z_i+\tfrac{\Delta\sigma_i}{2}[k_i+(\zcond-c_i')/\sigma_{i+1}]$.
    \ENDIF
    \STATE $\ell_i\gets\|\obsproj\phi(\qeval)-y\|_2$, \quad $g_i^{\rm obs}\gets\nabla_{z_i}(\zeta_i\ell_i)$.
    \STATE $z_{i+1}\gets\stopgrad(H_i^{\rm corr}-g_i^{\rm obs})$.
\ENDFOR
\STATE $\hat z\gets\freeproj z_N+\bar y$. \textbf{return} $\mathcal T_{\rm task}(\phi(\hat z))$.
\end{algorithmic}
\vspace{2pt}
\noindent The raw Euler state $\zraw$ carries the observation gradient. The conditioned Euler state $\zcond$ supplies the integrator's second evaluation. At zero next-step noise, the two branches use $q_i$ and $\zcond$, respectively.
\end{algorithm}

\subsection{Local correction routine and controls}
\label{app:local-corrector}
Algorithm~\ref{alg:local-corrector} defines the correction for one sample.
In a batch, zero-excess samples contribute zero to the differentiated
energy sum. Each call uses the state and denoised prediction from its
own positive-noise evaluation, first $(z_i,q_i)$ and then
$(\zcond,q_i')$ at index $i+1$. The detached return value supplies the integration slope. The raw denoiser graph supplies the observation gradient.

All final configurations use $c_{\rm A}=10^{-4}$, $\beta=1/2$, and $\epsilon_{\rm num}=10^{-12}$.
Algorithm~\ref{alg:local-corrector} and Theorem~\ref{thm:free-armijo}
use the same configured $\beta$. Darcy inverse uses $K=16$, and the
remaining Darcy/NS tasks use $K=8$. Physical correction is inactive
for the bounded task. Table~\ref{tab:final-configs} gives the static
backtracking limits.

\begin{algorithm}[!htbp]
\caption{Locally controlled APOD correction $\mathcal C_j(v,q)$}
\label{alg:local-corrector}
\normalsize
\let\AND\relax
\begin{algorithmic}[1]
\REQUIRE State $v$, prediction $q$, and $\sigma_j>0$;
$\obsproj$, $\freeproj=I-\obsproj$, $\bar y$; gate $s_j\in[0,1]$ and energy $E$;
offline $c_{\rm disc},c_{\rm unc}$; $\mu,\rho_{\rm pde}\ge0$;
$s_{\rm skip}\in[0,1)$, $c_{\rm A},\beta\in(0,1)$, $K\in\{0,1,\ldots\}$, $\epsilon_{\rm num}>0$.
\STATE $v\gets\stopgrad(v)$; $q\gets\stopgrad(q)$.
\STATE $p\gets q+s_j\obsproj(\bar y-q)$.
\STATE \textbf{if} $s_j<s_{\rm skip}$ \textbf{then return} $\stopgrad(p)$.
\STATE Enable differentiation with respect to $p$. Set $E_p\gets E(p)$ and $\tau_j\gets\mu[c_{\rm disc}+c_{\rm unc}(\sigma_j)]$.
\STATE $\Delta\gets[E_p-\tau_j]_+$.
\STATE \textbf{if} $\Delta=0$ \textbf{then return} $\stopgrad(p)$.
\STATE $g\gets\nabla_pE(p)$; $g^\perp\gets \freeproj g$; $G\gets\|g^\perp\|_2^2$.
\STATE \textbf{if} $G=0$ \textbf{then return} $\stopgrad(p)$.
\STATE $B\gets\rho_{\rm pde}\|\freeproj(v-q)\|_2$.
\STATE $b_{\rm energy}\gets \Delta/(G+\epsilon_{\rm num})$;
$b_{\rm cap}\gets B/(\sqrt G+\epsilon_{\rm num})$.
\STATE $\eta\gets s_j\min\{b_{\rm energy},b_{\rm cap}\}$; $\delta\gets-\eta g^\perp$.
\STATE \textbf{if} $\|\delta\|_2\le\epsilon_{\rm num}$ \textbf{then return} $\stopgrad(p)$.
\FOR{$k=0,\ldots,K$}
    \STATE $\alpha\gets\beta^k$; $t\gets \freeproj(p+\alpha\delta)+\obsproj p$.
    \IF{$E(t)\le E_p-c_{\rm A}\alpha\eta G$}
        \STATE Re-evaluate $E(t)$ without derivatives for the descent diagnostic, then \textbf{return} $\stopgrad(t)$.
    \ENDIF
\ENDFOR
\STATE \textbf{return} $\stopgrad(p)$.
\end{algorithmic}
\vspace{2pt}
\noindent For a batch that passes the schedule gate, only positive-excess samples enter the summed energy gradient. During backtracking, $p$, $g$, $\eta$ and $\tau_j$ stay fixed.
\end{algorithm}

\subsection{Released reference and final output}
\label{app:reference-update}
Let $H_i^{\rm raw}$ denote the uncorrected Heun proposal (Euler at the
terminal step) and $\ell_{\rm pde}^{\rm rel}$ the released scalar PDE loss. For a decoded candidate, stack its grid residual into a vector $r_{\rm grid}$. The unsquared loss is $\|r_{\rm grid}\|_2/128^2$ for Darcy and both flow tasks and $\|r_{\rm grid}\|_2/127^2$ for Poisson and Helmholtz. Appendix~\ref{app:numerical} specifies the entries and boundary treatment. Write $\zeta_{\rm rel}(i)$ for the released observation weight and $\zeta_{\rm pde}$ for the physical weight. The indicator $\mathbf1_{\{i>0.8N\}}$ turns on the latter after the switch.
The baseline $R$ uses the sensor loss of Appendix~\ref{app:sampler}. Its update is
\begin{equation}
\begin{aligned}
z_{i+1}^{\rm rel}=H_i^{\rm raw}
-\nabla_{z_i}\!\left[
\zeta_{\rm rel}(i)\ell_{\rm obs}(\qeval)
+\zeta_{\rm pde}\mathbf1_{\{i>0.8N\}}
\ell_{\rm pde}^{\rm rel}(\qeval)\right].
\end{aligned}
\label{eq:baseline}
\end{equation}
Both gradients follow the raw path in Appendix~\ref{app:sampler}
with respect to $z_i$. After $0.8N$ steps, the released observation
coefficient falls to one tenth of its initial value. The raw released
baseline reports sampled output. APOD applies its selected observation
coefficients on the raw path and the detached local corrector within
its integrator.

In both bounded-flow directions, the Anchored baseline uses the released PDE term with unit weight for $i>0.8N$. It evaluates the scalar speed $v_T$ in the second decoded channel of $\qeval$. Let $n_{\rm g}=128$ be the grid width and $D_x,D_y$ the centered unit-spacing differences. The surrogate forms $r_v=D_xv_T+D_yv_T$ in the interior, sets its boundary to zero, and returns $\ell_{\rm pde}^{\rm rel}=\|r_v\|_2/n_{\rm g}^2$. The sampler subtracts $\nabla_{z_i}\ell_{\rm pde}^{\rm rel}$ along with the sensor gradient from the conditioned proposal. Uncorrected APOD assigns this term weight zero. On a common incoming state with $N=2000$, the first eligible update, $i=1601$ (zero-based), produces $z_{1602}$. A third configuration used the Anchored baseline with only its surrogate weight set to zero. In three-way replays of 16 prespecified keys, every incoming state and every intermediate field through the integration proposal agreed at $i=1601$. The guidance gradient first differed there. The zero-weight configuration and Uncorrected APOD matched bit for bit throughout all 2,000 steps. Across the 16 keys the maximum absolute gradient difference ranged from $4.2\times10^{-6}$ to $1.05\times10^{-5}$. Subtracting the separately evaluated surrogate gradient left $7$--$21\%$ of that difference in max norm. Table~\ref{tab:supp-path-bounded}(c) reports the endpoint contrast over all 428 masks per direction.

After sampling, APOD overwrites the observed model-space entries with
$\hat z=\freeproj z_N+\bar y$, then decodes and reports
$\mathcal T_{\rm task}(\phi(\hat z))$.
Any numerical solve or inverse refinement follows the local sampling updates. Appendix~\ref{app:numerical} defines
each operation.

\section{Numerical residuals and output operations}
\label{app:numerical}
\label{sec:physics}
Let $\Omega$ denote the spatial domain and $\partial\Omega$ its boundary. The discrete equation residual defines the energy tested by local correction.
A task-dependent output operation maps the completed sampled pair to
the reported field. Their representations and normalizations are defined
below. A diagonal binary mask $\obsproj$ acts in model coordinates, and
$\freeproj=I-\obsproj$ selects free entries. For a numerical residual with $m$ components, the tested energy is $E=\|\mathcal F(z)\|_2^2/(2m)$, with any appended boundary values included in the component count.

The released raw-path branch uses the task operators in the \href{https://github.com/generativepde/DiffusionPDE/tree/1e2bc8b9e312f3a936630a30d2f49aedabf0cea7/scripts}{released generation scripts} \citep{Huang2024DiffusionPDE}. Let $D_x$ and $D_y$ denote centered unit-grid differences along the two spatial axes. In Darcy the code applies them twice to form $D_x(aD_xu)+D_y(aD_yu)+1$, with zero padding, retaining edge residuals. In $R_{\rm C}$ and $R_{\rm CT}$ only the Darcy residual vector is replaced by the generator-consistent interior and Dirichlet residuals below, both at unit scale. The unsquared norm, $128^2$ divisor and raw differentiation path are retained. For Poisson and Helmholtz the released residuals are $\Delta_h u-f$ and $\Delta_hu+u-f$, respectively, with the outer row and column on each edge cleared. For the terminal scalar $v_T$ (periodic vorticity or bounded-flow speed), the released code takes $D_xv_T+D_yv_T$ in the grid interior. \citet[Appendix~E]{yao2025fundps} also note that it does not enforce incompressibility of a velocity field. APOD uses a two-time rollout for periodic flow and sets the bounded-flow energy to zero.

\subsection{Darcy discrete field consistency}
\label{app:darcy-discrete}
Let $z^{(0)}$ and $z^{(1)}$ be the coefficient and pressure channels in model units. Reshaped as grid arrays, they decode to $a=(z^{(0)}+1.5)/0.2$ and
$u=(z^{(1)}+0.9)/115$. Darcy flow obeys $-\nabla\cdot(a\nabla u)=1$
with zero Dirichlet data. For $n_{\rm g}=128$ and $j=0,\ldots,n_{\rm g}-1$, the not-a-knot cubic spline matrix $M_a$ maps coefficients from cell centers $(j+1/2)/n_{\rm g}$ to nodes $j/(n_{\rm g}-1)$ along each axis, extrapolating at the endpoints. The same spline rule gives $M_u$, which maps nodal pressure $u_{\rm n}$ to cell values $u=M_u u_{\rm n}M_u^\top$. The nodal fields are therefore $a_{\rm n}=M_a a M_a^\top$ and $u_{\rm n}=M_u^{-1}uM_u^{-\top}$, with $M_u^{-\top}=(M_u^{-1})^\top$.
The arithmetic-face five-point operator $L_h^{\rm D}(a_{\rm n})$ discretizes
$\nabla\cdot(a\nabla u)$, including the grid-spacing factor.
Write $[\cdot]_{\rm int}$ for interior restriction, $\operatorname{vec}$ for vectorization, and $\mathbf1$ for the all-ones forcing vector. With interior and boundary scales $c_r,c_b$, respectively, the Darcy residual $\mathcal F_D$ and its energy $E_D$ are
\begin{equation}
\mathcal F_D(z)=
\begin{bmatrix}
\operatorname{vec}\!\left([L_h^{\rm D}(a_{\rm n})u_{\rm n}+\mathbf1]_{\rm int}\right)/c_r\\
u_{\rm n}|_{\partial\Omega}/c_b
\end{bmatrix},\qquad
E_D(z)=\frac{\|\mathcal F_D(z)\|_2^2}{2m}.
\label{eq:darcy}
\end{equation}
The node spacing is $h=1/(n_{\rm g}-1)$, with interior indices $1,\ldots,n_{\rm g}-2$. Counting each corner once gives $m=(n_{\rm g}-2)^2+4(n_{\rm g}-1)=n_{\rm g}^2$ residual components. We use $c_r=1$, unit boundary weight, and the median per-field root-mean-square calibration pressure for $c_b$. The energy $E_D$ tests the sampled pair. Forward reconstruction recomputes pressure by a Dirichlet solve from the inferred coefficient clipped to $[3,12]$. Inverse reconstruction scores the sampled coefficient directly.

\subsection{Periodic Navier--Stokes temporal consistency}
Multiplying the model output by $1.6\,\mathrm{s}^{-1}$ gives vorticity $\omega$. The differentiable pseudo-spectral rollout $\mathcal S_{\Delta t}$ advances $\omega_0$ to $T=1\,\mathrm{s}$. The periodic coordinates $(x_1,x_2)\in[0,1)^2$ are scaled by the domain side length, and time $t$ is in seconds. Dividing physical velocity by that length gives the coordinate velocity $\mathbf u$ in $\mathrm{s}^{-1}$. Dividing kinematic viscosity by the squared side length gives $\nu=10^{-3}\,\mathrm{s}^{-1}$. For nonzero Fourier modes, the stream function $\Psi$ solves $-\Delta\Psi=\omega$, with $\Delta$ the spatial Laplacian. Spectral differentiation gives the zero-mean velocity $\mathbf u=(\partial_{x_2}\Psi,-\partial_{x_1}\Psi)$. The vorticity equation is
\[
\partial_t\omega+\mathbf u\cdot\nabla\omega
=\nu\Delta\omega+(0.1\,\mathrm{s}^{-2})\bigl\{\sin[2\pi(x_1+x_2)]+\cos[2\pi(x_1+x_2)]\bigr\}.
\]
The forcing peaks at $0.1\sqrt{2}\,\mathrm{s}^{-2}$. For $m$ terminal values the dimensionless energy $E_{\rm NS}$ (Section~\ref{sec:cost}) is
\begin{equation}
E_{\rm NS}(z)=E_{\rm phys}(\phi(z))
=\frac{\|\mathcal S_{\Delta t}(\omega_0)-\omega_T\|_2^2}{2m c_\omega^2},\qquad
(\omega_0,\omega_T)=\phi(z),\qquad c_\omega\approx0.264\,\mathrm{s}^{-1}.
\label{eq:ns}
\end{equation}
The scale $c_\omega$ is the unrounded median of the calibration fields' root-mean-square terminal vorticities. The rollout uses explicit advection with two-thirds de-aliasing and Crank--Nicolson diffusion. The time step is $0.01$\,s for forward correction, $0.0025$\,s for inverse correction and $0.005$\,s for calibration.
The rollout sets the zero Fourier entry of the Laplacian magnitude to one for stream-function inversion and reuses it for diffusion. With zero-mean forcing, each step therefore multiplies mean vorticity by $(1-\nu\Delta t/2)/(1+\nu\Delta t/2)$. Over one second the resulting multiplier is $0.9990005$ at both tested step sizes, $0.001$ and $0.005$\,s, whereas the continuum equation preserves the mean. The maximum absolute reference initial mean was $1.35\times10^{-9}\,\mathrm{s}^{-1}$. Among 200 full-APOD inverse samples, removing the error mean changed relative $L^2$ error by at most $0.0081$ before refinement and $1.1\times10^{-6}$ after refinement (both in unscaled error units). This diagnostic removes the full mean component; solver damping affects only about one thousandth of that component.

Forward output uses a rollout step of $0.001$\,s. For inverse refinement, $P_T$ extracts the terminal sensor entries and $y_T$ holds their readings. For initial vorticity $w$, the sensor-fit objective $J_{\rm ref}$ is
\[
 J_{\rm ref}(w)=
 \frac{\|P_T\mathcal S_{\Delta t}(w)-y_T\|_2^2}
      {\max\{\|y_T\|_2^2,10^{-12}\,\mathrm{s}^{-2}\}}.
\]
After terminal overwrite, $1{,}000$ Adam steps (learning rate $0.003$, $\Delta t=0.0025$\,s) optimize the sum of these objectives over the batch. Only the initial field is updated. Tables~\ref{tab:supp-mean} and~\ref{tab:supp-paired} report both stages for each arm. Appendix~\ref{app:solver-controls} compares these starts with initialization from terminal readings.

\subsection{Speed-only bounded Navier--Stokes configuration}
The joint state contains speed magnitudes at dataset frames $4$ and
$8$, decoded by multiplication by $10$. This configuration sets
$E\equiv0$ and retains observation conditioning, raw observation
guidance, and terminal overwrite. Cylinder entries are measured in both
channels and enter the full-grid target score. The raw released baseline
preserves sampled cylinder values, and APOD overwrites them with known
observations. The identity output operation retains unconstrained
predictions, including negative values. The reported fluid-only score restricts both the error and reference norm to cells outside the cylinder.

\subsection{Static Poisson and Helmholtz source--solution pairs}
\label{app:static-operators}
The static tasks reconstruct source--solution pairs $(f,u)$, decoded
from the model channels by $(2.15,1/36.5)$ for Poisson and
$(2.15,0.028)$ for Helmholtz. Forward reconstruction observes 500
values of $f$ and reports $u$. Inverse reconstruction observes 500
values of $u$ and reports $f$. Each spatial direction has $n_{\rm g}=128$ nodes. The interior five-point
Laplacian $\Delta_h$ uses $h=1/(n_{\rm g}-1)=1/127$. The generator solves $(\Delta_h+\kappa I)u=f$ on the
interior with zero Dirichlet data, using $\kappa=0$ for Poisson or $1$
for Helmholtz. Let $c_f,c_u$ be the respective source and solution scales. The normalized residual concatenates
$\operatorname{vec}([ (\Delta_h+\kappa I)u-f ]_{\rm int})/c_f$ and
$u|_{\partial\Omega}/c_u$, counting each boundary cell once.
These scales are the calibration medians of per-field
root-mean-square source and solution values, with boundary weight one.
Each forward map solves the interior system in double precision with zero
boundary data, using its sampler's inferred interior source.
Static inverse scores the sampled source after APOD's observation overwrite. For sampled source $\hat f$ and sampled response $\hat u$, let $u_{\rm sol}$ be the common solver's response to $\hat f$. When $\hat u$ obeys the prescribed boundary data, $(\Delta_h+\kappa I)(\hat u-u_{\rm sol})=(\Delta_h+\kappa I)\hat u-\hat f$. The spatial change in the response therefore solves an equation driven by the sampled pair's residual (Figure~\ref{fig:matched-reconstructions}b).

\subsection{Noise schedule and evaluation settings}
\label{app:impl}
The samplers follow the noise schedule of \citet{karras2022edm}, with $N=2000$, largest and smallest positive levels $\sigma_{\max}=80$ and $\sigma_{\min}=0.002$, and exponent $\rho_{\rm noise}=7$.
Before support restriction and rounding, its positive levels are
\begin{equation}
\sigma_i=\left[
\sigma_{\max}^{1/\rho_{\rm noise}}+
\frac{i}{N-1}\left(\sigma_{\min}^{1/\rho_{\rm noise}}
-\sigma_{\max}^{1/\rho_{\rm noise}}\right)
\right]^{\rho_{\rm noise}},\quad 0\le i<N,\qquad \sigma_N=0.
\label{eq:noise-schedule-method}
\end{equation}
Schedule endpoints are restricted to the checkpoint's supported range.
Its \texttt{round\_sigma} operation then rounds the resulting noise levels.
Schedule fractions index this sequence. Selected controls remain fixed
throughout final evaluation. Table~\ref{tab:final-configs} gives APOD
controls, and Table~\ref{tab:released-guidance} gives released coefficients.
In the fixed APOD configurations the observation switch uses the same fraction $f_{\rm gate}$ that selects $\sigma_{\rm gate}$. The observation weight is $\zeta_0$ for $i\le f_{\rm gate}N$ and
$\lambda\zeta_0$ thereafter. The tuple $(\zeta_0,f_{\rm gate},\lambda)$
is $(6.4,0.8,0.01)$ for Poisson forward, $(160,0.95,0.01)$ for
Poisson inverse, $(0.8,0.5,0.3)$ for Helmholtz forward, and
$(120,0.9,0.03)$ for Helmholtz inverse. Let $\zeta_{\rm obs}$ be the initial observation coefficient for the released sampler. The last column of Table~\ref{tab:final-configs} gives the initial multiplier $\zeta_0/\zeta_{\rm obs}$ and the post-switch multiplier $\lambda$.

\begin{table}[!htbp]
\caption{\textbf{Released guidance coefficients.} Forward and inverse observation coefficients are listed separately. At $i>0.8N$, each observation coefficient becomes $0.1$ times its listed value and the released PDE branch is activated.}
\label{tab:released-guidance}
\centering\apodcomparisonsetup
\begin{tabular}{@{}lccc@{}}
\toprule
\apodtablehead{Setting} & \apodtablehead{$\zeta_{\rm obs}$ forward} & \apodtablehead{$\zeta_{\rm obs}$ inverse} & \apodtablehead{$\zeta_{\rm pde}$}\\
\midrule
Darcy & 5 & 5000 & 100\\
Periodic NS & 1 & 1 & 1\\
Bounded NS & 0.5 & 0.5 & 1\\
Poisson & 0.8 & 40 & 1\\
Helmholtz & 0.8 & 60 & 1\\
\bottomrule
\end{tabular}
\end{table}

\subsection{Common numerical output maps}
\label{app:postprocessing}
Primary forward comparisons for Darcy, periodic NS, Poisson, and Helmholtz apply the same numerical map to each sampler's inferred input. The released input is sampled directly, and APOD's input undergoes terminal observation overwrite. The common-solver contrast therefore measures sampling and observation treatment together. Comparing complete APOD with raw $R$ also includes the effect of solving the APOD response. Pre-map and post-map scores are successive stages of the same run.

In the multi-latent static forward evaluation, released/APOD means before solving are $7.97\%$/$14.70\%$ for Poisson and $16.76\%$/$21.04\%$ for Helmholtz. The common solver gives $2.49\%$/$2.32\%$ and $2.32\%$/$2.27\%$, respectively. Both stages use the same fixed configurations and runs.

\begingroup
\makeatletter
\setlength{\@fptop}{0pt}
\setlength{\@fpsep}{18pt plus 2pt minus 2pt}
\setlength{\@fpbot}{0pt plus 1fil}
\makeatother
\section{Evaluation protocol}
\label{app:protocol}\label{app:experimental-details}
The \href{https://github.com/generativepde/DiffusionPDE/blob/1e2bc8b9e312f3a936630a30d2f49aedabf0cea7/README.md}{DiffusionPDE release instructions} link the test fields and pretrained models. The task names are \texttt{darcy}, \texttt{poisson}, \texttt{helmholtz}, \texttt{ns-nonbounded} (periodic flow) and \texttt{ns-bounded} (cylinder flow). Both directions use the checkpoint named \texttt{pretrained-}\emph{task}\texttt{.pkl}. The test data use the same task name with extension \texttt{.mat}, except for the cylinder scenes in the \texttt{ns-bounded} directory. Each problem, mask and latent draw identifies a paired comparison.

\subsection{Evaluation populations}
\paragraph{Single-latent evaluation.} The eight non-bounded task directions use problems 0--999 from their released test files. Bounded flow uses masks 0--427, assigning index $j$ to scene $1+(\lfloor j/10\rfloor\bmod 2)$. Its mask seed exceeds the generator limit $2^{32}-1$ at $j\ge430$, so the last complete batch of four ends at 427. Latent label 0 seeds each problem by its index, with both samplers sharing the latent and mask. The 17,712 method--problem records count each arm once. For the four common-solver forward tasks, each released prediction is scored before and after solving. The full test-file population includes cases from calibration, development, and the earlier multi-latent evaluation. Table~\ref{tab:x1k-subsets} reports predefined subsets excluding previously used or calibration indices.
Each paired resample draws problem indices, which keeps the pre-solve and post-solve values linked to the same prediction.

\paragraph{Multi-latent evaluation.} Crossing final indices 200--219 with latent labels 0--9 gives 200 records per task and arm. Ten released and ten complete APOD arms contribute 4,000 method--key records, and four forward solver controls bring the total to 4,800. Poisson/Helmholtz contributes 2,000 records from four raw task arms, four APOD task arms, and two forward solver controls.

Darcy and periodic NS sample 500 locations without replacement. Bounded NS uses Bernoulli $0.01$ masks. Let $h_{\rm obs}\in\{0,1\}$ index the observed channel (forward or inverse), $j$ index the problem, and $b$ denote the mask-seed argument, set to zero in the final runs. The mask seed is $b+10{,}000{,}019(1-h_{\rm obs})+j$ for Darcy and periodic flow and $b+(1-h_{\rm obs})+10{,}000{,}019\,j$ for bounded flow. Samples occupy channel $h_{\rm obs}$, with cylinder cells observed in both bounded channels. Latent label $\ell$ uses seed $1{,}000{,}003\ell+j$. Static loaders use the non-bounded formula, reproducing all 80 final static task--problem masks with 500 matched sensors and paired latent labels.

Bounded indices 200--209 and 210--219 use source scenes 1 and 2, respectively. In the target channel, the observation mask contains the cylinder cells. In the conditioning channel, it also contains Bernoulli-sampled fluid cells. Full-grid scoring includes both regions. Fluid-only scoring restricts numerator and denominator to the cells outside the cylinder. Latent labels vary initial noise at a fixed scene and mask. Resampling these mask indices measures variability within the two scenes.

For the released--APOD comparison, the predefined unused subset excludes 0--4, 200--219, 300--307, 320--335, and 340--419 for every task. Darcy and periodic flow also exclude 5--84, and bounded flow excludes 100--179. These exclusions leave 791 Darcy or periodic-flow problems, 871 Poisson or Helmholtz problems, and 219 bounded-flow masks per direction in the single-latent evaluation.

\subsection{Comparison populations}
\label{app:selection-protocol}\label{app:final-protocol}
Table~\ref{tab:evidence-scope} distinguishes the fixed evaluation populations. The settings used for the full-study runs were fixed before those runs. The common-problem comparison is disjoint from the non-bounded calibration and development cases.

\begin{table}[!htbp]
\caption{\textbf{Evaluation populations.} Counts are per direction and method. The single-latent test population includes some previously used cases. Table~\ref{tab:x1k-subsets} reports the predefined disjoint subsets.}
\label{tab:evidence-scope}
\centering\apodcomparisonsetup
\begin{tabularx}{\linewidth}{@{}lXX@{}}
\toprule
\apodtablehead{Population}&\apodtablehead{Indices and latent labels}&\apodtablehead{Use}\\
\midrule
Calibration&0--4&Five reference fields per direction\\
Multi-latent&200--219, labels 0--9&200 paired draws on 20 problems\\
Released test files&0--999, label 0&1,000 non-bounded problems\\
Bounded wakes&0--427, label 0&218 and 210 masks in the two scenes\\
Nested subset&200--219, labels 0--2&60 paired draws\\
Common problems&500--699, label 0&200 non-bounded problems for stage and component comparisons\\
\bottomrule
\end{tabularx}
\end{table}

\subsection{Configurations and execution}
\label{app:execution-identity}
Table~\ref{tab:final-configs} gives the ten fixed task configurations. Appendix~\ref{app:impl} defines the observation-weight schedule.

\begin{table}[!htb]
\caption{\textbf{Fixed sampler controls for ten task directions.} F/I denote forward/inverse reconstruction. The gate tuples list $(f_{\rm gate},f_{\rm ref},\gamma_{\rm g})$ and $(\ell_{\rm g},\epsilon_{\rm g})$; $K$ allows at most $K+1$ trials. The lower panel identifies the output used for scoring.}
\label{tab:final-configs}
\centering\apodcomparisonsetup
\begingroup
\apodcomparisonsetup
\begin{tabularx}{\linewidth}{@{}lXccc@{}}
\toprule
\apodtablehead{Task} & \apodtablehead{Activation; gate schedule} & \apodtablehead{$(\rho_{\rm pde},\mu)$} & \apodtablehead{$K$} & \apodtablehead{$(\zeta_0/\zeta_{\rm obs},\,\lambda)$}\\
\midrule
Darcy F & arctan; $(0.50,0.80,0.25)$; $(0.25,10^{-5})$ & $(2,1)$ & 8 & $(8, 0.01)$\\
Darcy I & smoothstep; $(0.50,0.80,0.50)$; $(1,0.01)$ & $(0.5,0.001)$ & 16 & $(4, 0.1)$\\
Periodic NS F & logistic; $(0.90,0.95,2)$; $(0.5,10^{-4})$ & $(0.05,1)$ & 8 & $(1, 0.03)$\\
Periodic NS I & arctan; $(0.90,0.95,0.50)$; $(1,10^{-4})$ & $(2,0.01)$ & 8 & $(0.5, 3)$\\
Bounded NS F & smootherstep; $(0.70,0.90,0.25)$; $(2,10^{-5})$ & inactive & 8 & $(1, 0.01)$\\
Bounded NS I & smoothstep; $(0.70,0.80,0.50)$; $(1,0.001)$ & inactive & 8 & $(1, 0.01)$\\
Poisson F & logistic; $(0.80,0.90,0.50)$; $(2,10^{-4})$ & $(0.25,1)$ & 8 & $(8, 0.01)$\\
Poisson I & smootherstep; $(0.95,1,0.50)$; $(0.5,0.01)$ & $(0.02,0.01)$ & 16 & $(4, 0.01)$\\
Helmholtz F & arctan; $(0.50,0.95,0.25)$; $(0.5,0.01)$ & $(8,0.001)$ & 4 & $(1, 0.3)$\\
Helmholtz I & arctan; $(0.90,0.80,2)$; $(0.5,10^{-5})$ & $(0.25,0.01)$ & 8 & $(2, 0.03)$\\
\bottomrule
\end{tabularx}
\par\smallskip
\begin{tabularx}{\linewidth}{@{}lX@{}}
\toprule
\apodtablehead{Task} & \apodtablehead{Additional reported settings and final numerical treatment}\\
\midrule
Darcy F & Dirichlet solve from the sampled coefficient, clipped to $[3,12]$.\\
Darcy I & No numerical operation after the terminal observation overwrite.\\
Periodic NS F & Corrector $\Delta t=0.01$ s; residual-evaluation skip threshold $0.001$; final one-second rollout with $\Delta t=0.001$ s.\\
Periodic NS I & Corrector/refinement $\Delta t=0.0025$ s; skip threshold $0.01$; 1,000 Adam refinement steps, learning rate $0.003$, using the terminal sensor-fit objective.\\
Bounded NS F/I & $E\equiv0$. The output is the decoded speed field after terminal overwrite.\\
Poisson and Helmholtz F/I & Solve the generator's discrete system from the inferred source in the forward direction. In the inverse direction return the sampled source.\\
\bottomrule
\end{tabularx}
\par\smallskip
\begin{minipage}{\linewidth}\apodtablenote
Gate tuples give $(f_{\rm gate},f_{\rm ref},\gamma_{\rm g})$ followed by
$(\ell_{\rm g},\epsilon_{\rm g})$. The last column pairs the initial multiplier with the post-switch multiplier.
$K$ is the maximum number of halvings, giving at most $K+1$ trials.
Both directions of Darcy, Poisson, and Helmholtz use $s_{\rm skip}=0$.
The periodic-flow thresholds are listed above. Bounded flow has $E\equiv0$.
Appendices~\ref{app:correction-equations} and~\ref{app:local-corrector} specify the gate activations and fixed line-search constants. All output treatments include terminal observation overwrite.
\end{minipage}
\endgroup

\end{table}

Deterministic settings issue warnings for nondeterministic operations. Bootstrap intervals quantify variation across the paired problems or masks on the recorded devices.

\subsection{Component ablations and controls}
\label{app:ablation-protocol}
The ablation and two controls in Section~\ref{sec:ablation} use problems 500--699 of the applicable test files, latent label 0, and the single-latent evaluation's masks. These indices were unused before the single-latent evaluation. Each variant modifies the task's fixed configuration. Uncorrected APOD sets $\rho_{\rm pde}=0$, retaining observation treatment without physical correction. $A_1$ sets $\mu=0$ and $\rho_{\rm pde}=10^{12}$, effectively removing the displacement cap, and accepts the first trial without a sufficient-decrease test. $A_2$ restores the calibrated threshold, $A_3$ restores the displacement budget, and $A_4$ uses the fixed single-latent rule. Periodic inverse scores all five variants before refinement.
The four active variants share the post-anchor placement and free-coordinate projection. Their differences concern the threshold, displacement cap and acceptance test. Table~\ref{tab:ablation} reports the arm means. Its paired interval compares the complete correction with Uncorrected APOD.

The refinement control starts from the released sampler output and uses the same subsequent optimization as APOD. The observation-only control sets the released PDE weight to zero and retains other settings, using the common solver for forward runs. Table~\ref{tab:extra-controls} gives the original subset comparisons. Appendix~\ref{app:solver-controls} pairs the two refined samplers on all 1,000 periodic inverse problems.

\subsection{Statistical analysis}
Original full-method tables show arm errors to two decimal places and paired ratios and intervals to three. Test-set and subset analyses use 10,000 paired bootstrap resamples of indices with replacement, retaining each index's recorded latent and both arms. Ablation and additional controls resample their 200 indices analogously. Each of the multi-latent analysis's 10,000 resamples draws 20 indices with replacement, retaining all ten latent labels and both arms. Original bounded-flow analyses pool mask indices across two fixed scenes. Their intervals reflect the stated mask and latent protocol with source scenes fixed. The common-problem schedule study resamples its 428 bounded-flow masks within each fixed scene, as specified in Appendix~\ref{app:supplementary-matches}.
We form a pointwise $95\%$ percentile bootstrap confidence interval (CI) by sorting the 10,000 replicates of the stated statistic. In Tables~\ref{tab:paired-controls}--\ref{tab:matched-final}, its limits are ranks 251 and 9,750, counting from one. The common-problem schedule, placement, and solver controls use ranks 250 and 9,750. Both conventions use the sorted values directly. The mean paired ratio (MPR) averages the intervention-to-control error ratio across paired records. The schedule comparisons were designed after the original evaluation.

Full-method ratios divide APOD error by the stated control error. The correction ablation in Table~\ref{tab:ablation} divides Uncorrected APOD error by full APOD error, so a ratio above one favors correction.

\subsection{Verification of paired estimates}
\label{app:artifact-inventory}
Each score is indexed by task, sampler, output stage and problem or scene--mask pair. For a direct difference, take the intersection of finite keys at the indicated stage, subtract the two errors within each key and average. For the schedule share, use keys finite along the whole component sequence and divide the mean schedule difference by the mean full difference. For the schedule contrasts we sort the common keys by their Python string representation. With seed 20261003, \texttt{random.Random.randrange} draws indices with replacement, preserving each fixed scene's mask count for bounded flow. Each of 10,000 resamples uses the same indices in both means. Ranks 250 and 9,750 of the sorted shares give the interval. Table~\ref{tab:supp-paired} gives unscaled relative errors. Multiplying a direct difference by 100 expresses it in percentage points.

\subsection{Field examples and sampling trajectories}
\label{app:field-evidence}
Before inspecting errors, we ordered the eligible case keys by a 256-bit Secure Hash Algorithm (SHA-256) digest of the task and key and took the first keys with the required fields. The hash input joins the UTF-8 prefix \texttt{APOD-figure-v1}, task name and case key with vertical bars and no spaces. Darcy inversion uses \texttt{darcy-inverse} and an integer key. Bounded inversion uses \texttt{nsb-inverse} and a scene--mask pair such as \texttt{[1,363]}. All examples use latent label zero. The five inverse examples in Figure~\ref{fig:task-fields} are Darcy 569, Poisson 664, Helmholtz 553, periodic flow 520 and bounded flow (scene 1, mask 363). Figure~\ref{fig:cylinder-fields} adds (scene 2, mask 311). The two forward examples in Figure~\ref{fig:matched-reconstructions} are Poisson 575 and Helmholtz 670. The periodic trajectories are 520, 631 and 663. The second Poisson and Helmholtz inverse examples are 587 and 600. Figure~\ref{fig:overview}(a) and Figure~\ref{fig:field-detail} use the first periodic case.

Figure~\ref{fig:task-fields} uses the following display limits in decoded data units. Each continuous scale covers the complete reference channel before masking. Signed scales are symmetric about zero. Darcy permeability has two discrete classes.
\begin{center}
\begin{tabular}{@{}lll@{}}
\toprule
Inverse problem & Observed field and range & Target field and range\\
\midrule
Darcy & Pressure $[0.00000859,\,0.01208]$ & Permeability $\{3,12\}$\\
Poisson & Solution $\pm0.005909$ & Source $\pm0.7558$\\
Helmholtz & Solution $\pm0.01030$ & Source $\pm0.5767$\\
Periodic flow & Terminal vorticity $\pm0.9460\,\mathrm{s}^{-1}$ & Initial vorticity $\pm1.1270\,\mathrm{s}^{-1}$\\
Bounded flow & Later speed $[0,4.1348]$ & Earlier speed $[0,2.4113]$\\
\bottomrule
\end{tabular}
\end{center}

On signed maps, gray spans the bin containing zero. Darker bins lie below it and lighter bins above it. The illustrated fields are stored predictions or same-configuration replays checked against the original output. The comparisons in the tables use all eligible paired cases.

\begin{figure}[!t]
\centering
\resizebox{.94\linewidth}{!}{%
\begin{tikzpicture}[x=1bp,y=1bp,inner sep=0pt,outer sep=0pt,
  every node/.style={apod label}]
  \node[anchor=south west] at (0,0) {\includegraphics{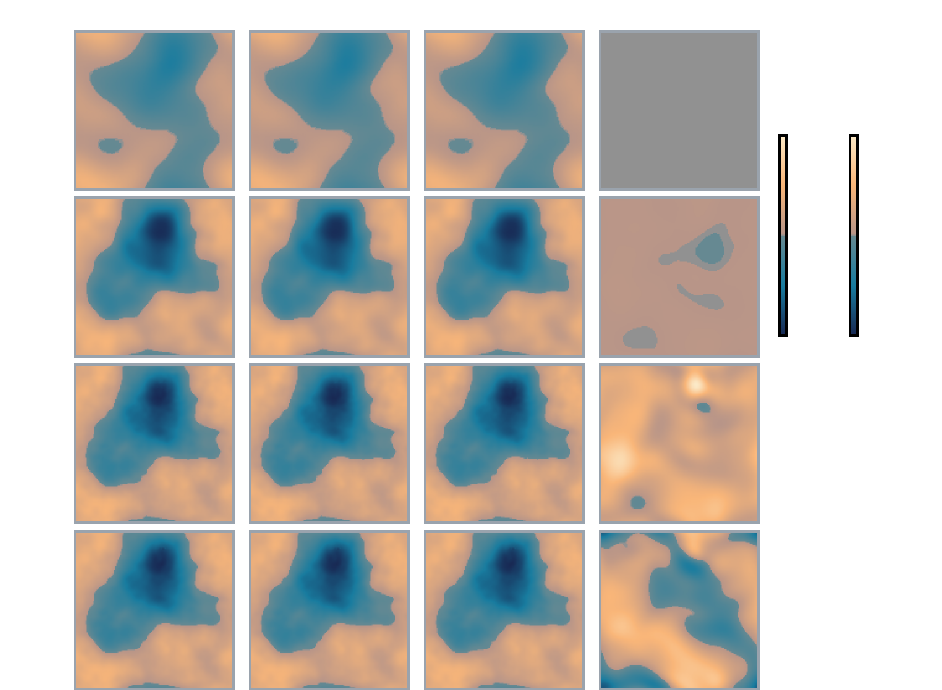}};
  \node[apod group] at (158,342) {Decoded initial vorticity ($\mathrm{s}^{-1}$)};
  \node[apod group,text=apodPhysics] at (326,342) {Vorticity change};
  \draw[apod rule] (36,334)--(280,334) (288,334)--(364,334);
  \foreach \xx/\stage in {74/{Raw $\phi(q_i)$},158/{Anchored $\phi(p_i)$},242/{Corrected $\phi(c_i)$},326/{$\phi(c_i)-\phi(p_i)$}}
    \node at (\xx,325) {\stage};
  \foreach \yy/\step in {278/1000,198/1600,118/1900,38/1990}
    \node[anchor=east] at (32,\yy) {$i=\step$};
  \node[fill=white,inner sep=2bp,rounded corners=1bp] at (326,278) {No update};
  \node at (378,276) {$\omega_0$};
  \node at (426,276) {Change};
  \foreach \xx/\maxval in {379/1.13,414/0.0033} {
    \node[anchor=west] at (\xx,263) {$+\maxval$};
    \node[anchor=west] at (\xx,217) {$0$};
    \node[anchor=west] at (\xx,172) {$-\maxval$};
  }
\end{tikzpicture}}
\par\smallskip
{\footnotesize
\begin{tabular*}{.96\linewidth}{@{\extracolsep{\fill}}rccccccccc@{}}
\toprule
$i$ & $s_i$ & $E(p_i)$ & $E(c_i)$ & $\tau_i$ & $\|c_i-p_i\|_2$ & $s_iB_i$ &
  \multicolumn{2}{c}{Tests before a trial} & \\
\cmidrule(lr){8-9}
 & & & & & & & $s_i\geq 0.01$ & $E(p_i)>\tau_i$ & Moved\\
\midrule
1000 & 0.00312 & 0.000130 & 0.000130  & $2.55\times10^{-5}$ & 0       & 2.83  & no  & yes & no\\
1600 & 0.0475  & 0.000271 & 0.000258  & $9.22\times10^{-7}$ & 0.00853 & 1.44  & yes & yes & yes\\
1900 & 0.747   & 0.000289 & 0.000116  & $1.09\times10^{-7}$ & 0.146   & 1.35  & yes & yes & yes\\
1990 & 0.853   & 0.000173 & 0.0000683 & $3.03\times10^{-8}$ & 0.132   & 0.132 & yes & yes & yes\\
\bottomrule
\end{tabular*}\par}
\caption{\textbf{One periodic inverse trajectory before refinement.} All maps show the initial-vorticity channel in $\mathrm{s}^{-1}$. The right column shows this component of $\phi(c_i)-\phi(p_i)$ on one scale across steps. Only terminal vorticity is observed, so anchoring leaves initial vorticity intact. The norm and cap in the table use both channels in model coordinates. At $i=1000$ the diagnostic energy exceeds $\tau_i$, but $s_i<0.01$ skips the search and $c_i=p_i$. The other three rows record a nonzero displacement.}
\label{fig:field-detail}
\end{figure}

\section{Full-method evaluation}
\label{app:results-statistics}
Full \APOD uses fixed configurations on problems $0$--$999$ with one initial latent per problem for every task except bounded Navier--Stokes. The bounded-flow evaluation uses $428$ observation masks on two fixed source scenes.

\subsection{Observed channels and scoring}
Table~\ref{tab:tasks} lists the observed and target channels, sensor budgets, and task-specific metrics. For continuous targets, record $j$ has the following relative error in physical units
\begin{equation}
e_j=\frac{\norm{\targetproj(\hat x_j-x_j^\star)}_2}
{\max\{\norm{\targetproj x_j^\star}_2,10^{-12}\}}.
\label{eq:error}
\end{equation}
The norm runs over the selected cells. We report $100e_j$ in percent and write $\bar e_V$ for the mean of method $V$'s errors $e_{V,j}$ on the paired records. Darcy inverse counts misclassified cells equally. Predictions above $7.5$ receive class $12$, the rest class $3$.

Full-grid bounded-flow errors include the cylinder even though its target values are observed. APOD overwrites these cells at termination. Any mismatch in the released raw output contributes to its full-grid error. For region $D$, either the fluid $F$ or the cylinder $C$, write $S_D$ for its squared error sum and $T_D$ for its squared reference sum. Then the squared fluid error is $S_F/T_F$, while the squared full-grid error is $(S_F+S_C)/(T_F+T_C)$. Exact cylinder recovery gives $S_C=0$. The denominators still differ when $T_C>0$, as in both observed wakes at both times.

\begin{table}[!htbp]
\caption{\textbf{Observation and scoring settings.} Bounded-flow measurements also constrain cylinder cells in both channels, and scores include every grid cell. Frame numbers refer to dataset indices.}
\label{tab:tasks}
\centering\apodcomparisonsetup
\begin{tabularx}{\linewidth}{@{}lXXXX@{}}
\toprule
\apodtablehead{Task} & \apodtablehead{Observed channel} & \apodtablehead{Target channel} & \apodtablehead{Random sensors} & \apodtablehead{Metric}\\
\midrule
Darcy forward & coefficient $a$ & solution $u$ & 500 points & relative $L^2$\\
Darcy inverse & solution $u$ & coefficient $a$ & 500 points & cell error rate\\
Periodic NS forward & $\omega_0$ & $\omega_T$ ($T=1\,\mathrm{s}$) & 500 points & relative $L^2$\\
Periodic NS inverse & $\omega_T$ ($T=1\,\mathrm{s}$) & $\omega_0$ & 500 points & relative $L^2$\\
Bounded NS forward & speed, frame 4 & speed, frame 8 & Bernoulli $1\%$ & relative $L^2$\\
Bounded NS inverse & speed, frame 8 & speed, frame 4 & Bernoulli $1\%$ & relative $L^2$\\
Poisson forward & source $f$ & solution $u$ & 500 points & relative $L^2$\\
Poisson inverse & solution $u$ & source $f$ & 500 points & relative $L^2$\\
Helmholtz forward & source $f$ & solution $u$ & 500 points & relative $L^2$\\
Helmholtz inverse & solution $u$ & source $f$ & 500 points & relative $L^2$\\
\bottomrule
\end{tabularx}
\par\vspace{4pt}
\begin{minipage}{\linewidth}
\apodtablenote\raggedright
\textbf{Grid and spatial domain.}
All five settings use $128\times128$ grids on the dimensionless unit square described by \citet[Section~4.2]{Huang2024DiffusionPDE}.
Poisson and Helmholtz include the boundary nodes ($h=1/127$).
Darcy stores cell-centered coefficients and solutions and maps to and from boundary-inclusive solve nodes (Appendix~\ref{app:darcy-discrete}).
Periodic vorticity uses $[0,1)^2$ with spacing $1/128$ in each direction.
In the two bounded-flow scenes, geometry, masks, and scoring use cell indices $0,\ldots,127$ in each direction. The bounded-flow dataset indexes distances in grid cells.
\end{minipage}
\end{table}

\subsection{Paired ratios on the released test files}
At the common-solver forward endpoint, paired-ratio intervals lie below one for Darcy and periodic flow and include one for Poisson and Helmholtz. This primary comparison applies the same numerical map to each arm's inferred input. Table~\ref{tab:paired-controls} reports ratios, intervals, and wins for the populations in Appendix~\ref{app:protocol}.
\begin{table}[!htbp]
\centering
\caption{\textbf{Paired target-error ratios on the released test files.} Mean paired APOD/control ratios (MPR) have $95\%$ index-bootstrap intervals and strict APOD win counts. Ratios below one favor APOD. The common-solver block matches forward output operators; the released-raw block includes the separately identified APOD refinement endpoint.}
\label{tab:paired-controls}
\apodcomparisonsetup
\vspace{4pt}
\begin{tabular*}{\linewidth}{@{\extracolsep{\fill}}llcc@{}}
\toprule
\apodtablehead{Task} & \apodtablehead{Control} & \apodtablehead{MPR [95\% CI]} & \apodtablehead{Wins}\\
\midrule
\multicolumn{4}{@{}l}{\emph{Forward, common solver}}\\
Darcy & released + solver & 0.955 $[0.944, 0.966]$ & 607/1000\\
Periodic NS & released + solver & 0.975 $[0.973, 0.976]$ & 874/1000\\
Poisson & released + solver & 1.014 $[0.996, 1.032]$ & 548/1000\\
Helmholtz & released + solver & 1.002 $[0.989, 1.016]$ & 578/1000\\
\addlinespace[3pt]
\multicolumn{4}{@{}l}{\emph{Released raw output as control}}\\
Darcy inverse & released & 0.704 $[0.693, 0.716]$ & 959/1000\\
Poisson inverse & released & 0.772 $[0.768, 0.776]$ & 1000/1000\\
Helmholtz inverse & released & 0.919 $[0.917, 0.921]$ & 998/1000\\
Periodic NS inverse, refined$^{a}$ & released & 0.660 $[0.657, 0.662]$ & 998/1000\\
\quad before refinement & released & 0.943 $[0.938, 0.950]$ & 936/1000\\
Bounded NS forward$^{b}$ & released & 0.659 $[0.640, 0.680]$ & 399/428\\
Bounded NS inverse$^{b}$ & released & 0.688 $[0.666, 0.710]$ & 388/428\\
\bottomrule
\end{tabular*}
\vspace{3pt}
\parbox{\linewidth}{\apodtablenote
$^{a}$APOD includes 1,000-step refinement. The next row scores sampled initial vorticity before refinement, and Table~\ref{tab:extra-controls} compares with the released sampler given the same refinement.
$^{b}$Observation conditioning uses $E\equiv0$ with 428 masks on the two released scenes. Intervals are conditional on these scenes.
Using released raw output as the reference, complete forward treatments give MPRs of 0.534 (Darcy), 0.711 (periodic NS), 0.395 (Poisson), and 0.232 (Helmholtz).}
\end{table}

\subsection{Component ablations and controls}
The component comparisons in Section~\ref{sec:ablation} follow the design in Appendix~\ref{app:ablation-protocol}. Tables~\ref{tab:ablation} and~\ref{tab:extra-controls} report the results. Intervals use 10,000 bootstrap resamples of the 200 problems.
\begin{table}[!htb]
\caption{\textbf{Component ablation (errors in \%, 200 problems per task).} Uncorrected APOD uses the common observation treatment with correction off. $A_1$ removes the threshold, effective displacement cap, and acceptance test; $A_2$ restores the threshold, $A_3$ the cap, and $A_4$ the complete rule. Other configured settings are shared. Forward arms use the common solver. The final column averages the per-problem error ratio of Uncorrected APOD to full APOD. Values above one favor correction. Appendix Table~\ref{tab:supp-paired} gives direct differences from the unrounded records.}
\label{tab:ablation}
\centering\apodcomparisonsetup
\setlength{\tabcolsep}{4pt}
\vspace{4pt}
\begin{tabular*}{\linewidth}{@{\extracolsep{\fill}}lrrrrrrc@{}}
\toprule
\apodtablehead{Task} & \apodtablehead{$R$} & \apodtablehead{\shortstack{Uncorrected\\APOD}} & \apodtablehead{$A_1$} & \apodtablehead{$A_2$}
& \apodtablehead{$A_3$} & \apodtablehead{$A_4$} & \apodtablehead{Paired ratio [95\% CI]}\\
\midrule
Darcy forward & 2.81 & 2.59 & 2.59 & 2.59 & 2.59 & 2.59 & 1.000 $[0.998, 1.001]$\\
Darcy inverse & 7.95 & 5.19 & 5.18 & 5.19 & 5.19 & 5.20 & 0.997 $[0.992, 1.001]$\\
Periodic NS forward & 3.32 & 3.24 & 3.31 & 3.31 & 3.23 & 3.23 & 1.003 $[1.001, 1.004]$\\
Periodic NS inverse$^{a}$ & 9.98 & 9.63 & 9.27 & 9.28 & 9.30 & 9.30 & 1.036 $[1.033, 1.040]$\\
Poisson forward & 2.23 & 2.21 & 2.21 & 2.21 & 2.20 & 2.20 & 1.010 $[0.999, 1.025]$\\
Poisson inverse & 17.97 & 13.87 & 13.87 & 13.86 & 13.88 & 13.88 & 1.000 $[0.998, 1.002]$\\
Helmholtz forward & 2.28 & 2.31 & 2.31 & 2.31 & 2.31 & 2.31 & 1.000 $[0.994, 1.005]$\\
Helmholtz inverse & 18.17 & 16.70 & 16.69 & 16.69 & 16.69 & 16.69 & 1.000 $[1.000, 1.000]$\,\textsuperscript{b}\\
\bottomrule
\end{tabular*}
\vspace{3pt}
\parbox{\linewidth}{\apodtablenote
The control uses the released sampler on the same problems, followed by the solver for forward tasks.
$^{a}$All five APOD arms are scored before final refinement. With refinement, the complete rule reaches 6.53\%.
\textsuperscript{b}The unrounded records give a mean ratio of $1.000055$ with interval $[1.000015,1.000095]$ for Helmholtz inverse. The direct error difference in Table~\ref{tab:supp-paired}(b) is $-0.0008$ percentage points.}
\end{table}

\begin{table}[!htb]
\caption{\textbf{Additional controls (errors in \%, 200 problems per task).} Released + refinement applies APOD's final refinement to the released sampler. Obs.-only removes only the released PDE term, retaining the same prior. MPR compares APOD with the named comparator. In the first row, the released column is the raw, pre-refinement reference; the comparator and APOD columns are refined.}
\label{tab:extra-controls}
\centering\apodcomparisonsetup
\setlength{\tabcolsep}{3pt}
\vspace{4pt}
\begin{tabular*}{\linewidth}{@{\extracolsep{\fill}}llccccc@{}}
\toprule
\apodtablehead{Task} & \apodtablehead{Comparator} & \apodtablehead{Released} & \apodtablehead{Comp. error}
& \apodtablehead{APOD} & \apodtablehead{MPR [95\% CI]} & \apodtablehead{Wins}\\
\midrule
Periodic NS inverse & released + refine. & 9.98 & 6.95 & 6.53 & 0.941 $[0.936, 0.946]$ & 187/200\\
Poisson inverse & obs.-only & 17.97 & 18.01 & 13.88 & 0.774 $[0.766, 0.783]$ & 200/200\\
Helmholtz inverse & obs.-only & 18.17 & 18.18 & 16.69 & 0.919 $[0.915, 0.923]$ & 200/200\\
Poisson forward & obs.-only + solver & 2.23 & 2.34 & 2.20 & 0.979 $[0.944, 1.015]$ & 125/200\\
Helmholtz forward & obs.-only + solver & 2.28 & 2.37 & 2.31 & 0.984 $[0.954, 1.017]$ & 124/200\\
\bottomrule
\end{tabular*}
\vspace{3pt}
\parbox{\linewidth}{\apodtablenote
All forward arms are scored after the solver. Released includes its PDE term and, for forward tasks, the solver. Before refinement, the released + refinement arm exactly reproduces the released records (200/200).}
\end{table}

\subsection{Single-latent subset comparisons}
The two predefined subsets in Table~\ref{tab:x1k-subsets} retain the single-latent evaluation's paired masks and latent convention. The untouched subset excludes all indices used at earlier stages. The no-calibration subset excludes indices 0--4.
\begin{table}[!htbp]
\caption{\textbf{Paired error ratios in predefined single-latent subsets.} APOD/control MPRs have $95\%$ index-bootstrap intervals. ``All'' contains problems 0--999 or bounded masks 0--427; ``Unused'' excludes earlier calibration, development, selection, and multi-latent indices; ``No cal.'' excludes only 0--4. Common-solver forward comparisons match the output map. Other forward rows compare complete APOD with released raw output; periodic inverse includes APOD refinement against raw $R$.}
\label{tab:x1k-subsets}
\centering\apodcomparisonsetup
\vspace{4pt}
\setlength{\tabcolsep}{3pt}
\begin{tabular*}{\linewidth}{@{\extracolsep{\fill}}llccc@{}}
\toprule
\apodtablehead{Task} & \apodtablehead{Control} & \apodtablehead{All} & \apodtablehead{Unused} & \apodtablehead{No cal.}\\
\midrule
\multicolumn{5}{@{}l}{\emph{Forward: common solver in both arms}}\\
Darcy F & rel.\ + solver & 0.955 $[0.944, 0.966]$ & 0.956 $[0.943, 0.968]$ & 0.955 $[0.944, 0.966]$\\
Periodic NS F & rel.\ + solver & 0.975 $[0.973, 0.976]$ & 0.974 $[0.973, 0.976]$ & 0.975 $[0.973, 0.976]$\\
Poisson F & rel.\ + solver & 1.014 $[0.996, 1.032]$ & 1.016 $[0.997, 1.035]$ & 1.014 $[0.996, 1.032]$\\
Helmholtz F & rel.\ + solver & 1.002 $[0.989, 1.016]$ & 1.004 $[0.989, 1.019]$ & 1.003 $[0.990, 1.017]$\\
\addlinespace[2pt]
\multicolumn{5}{@{}l}{\emph{Forward: complete APOD versus released raw}}\\
Darcy F & released & 0.534 $[0.517, 0.552]$ & 0.538 $[0.518, 0.559]$ & 0.535 $[0.517, 0.553]$\\
Periodic NS F & released & 0.711 $[0.705, 0.718]$ & 0.715 $[0.707, 0.723]$ & 0.711 $[0.704, 0.718]$\\
Bounded NS F & released & 0.659 $[0.640, 0.680]$ & 0.664 $[0.635, 0.694]$ & 0.659 $[0.640, 0.681]$\\
Poisson F & released & 0.395 $[0.376, 0.413]$ & 0.397 $[0.378, 0.418]$ & 0.394 $[0.375, 0.414]$\\
Helmholtz F & released & 0.232 $[0.220, 0.245]$ & 0.234 $[0.221, 0.247]$ & 0.232 $[0.220, 0.245]$\\
\addlinespace[2pt]
\multicolumn{5}{@{}l}{\emph{Inverse: complete APOD versus released raw}}\\
Darcy I & released & 0.704 $[0.693, 0.716]$ & 0.707 $[0.695, 0.720]$ & 0.705 $[0.693, 0.716]$\\
Periodic NS I & released & 0.660 $[0.657, 0.662]$ & 0.659 $[0.657, 0.662]$ & 0.660 $[0.657, 0.662]$\\
Bounded NS I & released & 0.688 $[0.666, 0.710]$ & 0.679 $[0.649, 0.709]$ & 0.686 $[0.664, 0.708]$\\
Poisson I & released & 0.772 $[0.768, 0.776]$ & 0.772 $[0.768, 0.776]$ & 0.772 $[0.767, 0.776]$\\
Helmholtz I & released & 0.919 $[0.917, 0.921]$ & 0.919 $[0.917, 0.921]$ & 0.919 $[0.917, 0.921]$\\
\bottomrule
\end{tabular*}
\par\smallskip
\begin{minipage}{\linewidth}\apodtablenote
Subset sizes in ``All'' / ``Unused'' / ``No cal.'' order are 1,000 / 791 / 995 for Darcy and periodic NS, 1,000 / 871 / 995 for Poisson and Helmholtz, and 428 / 219 / 423 for bounded NS.
\end{minipage}
\end{table}

\subsection{Multi-latent evaluation}
Write $e_{V,j}$ and $e_{U,j}>0$ for the target errors of APOD and its comparator on the same record $j$. For $n$ paired records, define the mean paired ratio (MPR), ratio of means (RoM) and number of strict wins $W$ by the following expressions, where $\mathbf1\{\cdot\}$ is the indicator of a true comparison.
\begin{equation}
\mathrm{MPR}=\frac1n\sum_{j=1}^{n}\frac{e_{V,j}}{e_{U,j}},\qquad
\mathrm{RoM}=\frac{\sum_{j=1}^{n}e_{V,j}}{\sum_{j=1}^{n}e_{U,j}},\qquad
W=\sum_{j=1}^{n}\mathbf1\{e_{V,j}<e_{U,j}\}.
\label{eq:paired-metrics}
\end{equation}
\begin{samepage}
The MPR in Table~\ref{tab:final-statistics} gives equal weight to each record's ratio. RoM weights each ratio by its control error, and a win requires strictly lower APOD error. Intervals resample indices with their ten latent labels (Appendix~\ref{app:protocol}). Each bounded-flow index identifies one mask in a fixed scene.\par
\end{samepage}
\begin{table}[!htbp]
\caption{\textbf{Multi-latent full-method evaluation.} Each non-bounded task uses 20 problems and ten latent labels; bounded flow uses 20 masks on two fixed scenes and ten labels. Thus $n=200$ records form 20 index clusters per arm. Mean errors and their displayed intervals are percentages. MPR compares complete APOD with released raw output, including APOD's forward map and periodic-inverse refinement where applicable. Intervals resample indices with all ten labels retained.}
\label{tab:final-statistics}
\centering\apodcomparisonsetup
\begin{tabular*}{\linewidth}{@{\extracolsep{\fill}}lcccc@{}}
\toprule
\apodtablehead{Task} & \apodtablehead{Released} & \apodtablehead{APOD [95\% CI]} & \apodtablehead{MPR [95\% CI]} & \apodtablehead{Wins}\\
\midrule
Darcy F & 7.26 & \apodowncell 2.73 $[2.15, 3.50]$ & 0.499 $[0.444, 0.554]$ & 192/200\\
Darcy I & 9.07 & \apodowncell 6.38 $[5.20, 7.69]$ & 0.737 $[0.703, 0.771]$ & 189/200\\
\addlinespace[3pt]
Periodic NS F & 4.19 & \apodowncell 3.03 $[2.83, 3.23]$ & 0.728 $[0.700, 0.755]$ & 200/200\\
Periodic NS I & 9.43 & \apodowncell 6.18 $[5.75, 6.60]$ & 0.655 $[0.646, 0.665]$ & 199/200\\
\addlinespace[3pt]
Bounded NS F & 2.64 & \apodowncell 1.75 $[1.59, 1.93]$ & 0.672 $[0.634, 0.710]$ & 188/200\\
Bounded NS I & 2.53 & \apodowncell 1.56 $[1.49, 1.63]$ & 0.684 $[0.602, 0.765]$ & 181/200\\
\addlinespace[3pt]
Poisson F & 7.97 & \apodowncell 2.32 $[1.95, 2.79]$ & 0.393 $[0.342, 0.448]$ & 192/200\\
Poisson I & 20.33 & \apodowncell 15.74 $[13.95, 17.65]$ & 0.778 $[0.757, 0.798]$ & 200/200\\
\addlinespace[3pt]
Helmholtz F & 16.76 & \apodowncell 2.27 $[1.96, 2.61]$ & 0.207 $[0.176, 0.243]$ & 200/200\\
Helmholtz I & 19.06 & \apodowncell 17.45 $[16.11, 18.76]$ & 0.916 $[0.907, 0.924]$ & 200/200\\
\bottomrule\end{tabular*}

\end{table}

\subsection{Common-solver forward comparisons}
At the common-solver endpoint, only the periodic-flow MPR interval lies wholly below one in the 200-key evaluation. Darcy's interval also lies below one in the larger test-file population. Both static intervals include one in each population. This primary comparison applies the same numerical operator to each method's inferred input. The raw-reference contrast compares complete APOD with the released prediction before solving and includes postprocessing differences. Table~\ref{tab:matched-final} summarizes the multi-latent error ratios at the reported output stages.
\begin{table}[!htbp]
\caption{\textbf{Common-solver forward comparisons in the multi-latent study.} Mean errors are percentages. Each numerical operator is applied to the corresponding sampler's inferred input. MPR uses complete APOD as numerator and the stated released reference as denominator. Its $95\%$ intervals resample the 20 problem indices while retaining all ten latent labels. Wins are out of 200 paired records.}
\label{tab:matched-final}
\centering\apodcomparisonsetup
\begin{tabular*}{\linewidth}{@{\extracolsep{\fill}}lcccc@{}}
\toprule
\apodtablehead{Forward task} & \apodtablehead{Released + map} & \apodtablehead{APOD + map} & \apodtablehead{MPR [95\% CI]} & \apodtablehead{Wins}\\
\midrule
Darcy & 2.97 & \apodowncell 2.73 & 0.963 $[0.912, 1.032]$ & 125/200\\
Periodic NS & 3.11 & \apodowncell 3.03 & 0.976 $[0.970, 0.982]$ & 172/200\\
Poisson & 2.49 & \apodowncell 2.32 & 0.973 $[0.918, 1.030]$ & 119/200\\
Helmholtz & 2.32 & \apodowncell 2.27 & 0.999 $[0.956, 1.042]$ & 122/200\\
\bottomrule\end{tabular*}

\end{table}

\FloatBarrier
\subsection{Inference costs}
We count denoiser function evaluations (NFE) per run and report elapsed time per problem on each graphics processing unit (GPU).
\label{app:cost}
Table~\ref{tab:cost} reports inference cost per evaluated record.
\begin{table}[H]
\caption{\textbf{Recorded per-problem inference cost.} Each time entry is the median four-problem batch wall time divided by four, in seconds. Several batches share an RTX PRO 6000 GPU. This measure includes contention and assigns no discount for concurrent workers. The number of function evaluations (NFE) counts batched denoiser calls in one four-problem run. The trial column counts per-problem proposals, including backtracking, averaged over records. Both samplers use 2,000 integration steps and a terminal Euler step, with one raw-guidance reverse-mode call per step. Static-task H200 timing ratios are 1.41--1.48.}
\label{tab:cost}
\centering\apodcomparisonsetup
\vspace{4pt}
\begin{tabular*}{\linewidth}{@{\extracolsep{\fill}}lccccc@{}}
\toprule
\apodtablehead{Task} & \apodtablehead{\shortstack{Released\\wall s}} & \apodtablehead{\shortstack{APOD\\wall s}} & \apodtablehead{Ratio} & \apodtablehead{NFE (rel./APOD)} & \apodtablehead{Trial proposals}\\
\midrule
Darcy F & 154 & 196 & 1.27 & 3,999 / 5,998 & 2,943\\
Darcy I & 154 & 198 & 1.29 & 3,999 / 5,998 & 6,005\\
Periodic NS F & 153 & 222 & 1.45 & 3,999 / 5,998 & 688\\
Periodic NS I & 153 & 539 & 3.52 & 3,999 / 5,998 & 1,362\\
Bounded NS F & 153 & 193 & 1.26 & 3,999 / 5,998 & 0\\
Bounded NS I & 153 & 194 & 1.27 & 3,999 / 5,998 & 0\\
Poisson F & 226 & 287 & 1.27 & 3,999 / 5,998 & 2,169\\
Poisson I & 226 & 294 & 1.30 & 3,999 / 5,998 & 3,999\\
Helmholtz F & 226 & 296 & 1.31 & 3,999 / 5,998 & 3,999\\
Helmholtz I & 225 & 294 & 1.30 & 3,999 / 5,998 & 3,999\\
\bottomrule
\end{tabular*}
\par\smallskip
\begin{minipage}{\linewidth}\apodtablenote
Times compare released raw output with complete APOD within each task and device type. GPU packing density varies across workloads. Released uses $2N-1$ denoiser evaluations. APOD reuses each step's first raw evaluation and adds one corrected look-ahead when the next noise is positive, giving $3N-2$. Its $2N-1$ corrector invocations include calls that bypass the residual at the configured skip threshold. A batch passing the schedule gate evaluates the reference energies and differentiates their sum masked to positive-excess samples. Each batch line-search trial adds one energy evaluation. Bounded-flow energy is identically zero, with no line-search trials. Periodic NS inverse adds 1,000 refinement steps, each differentiated through a one-second rollout.
\end{minipage}
\end{table}

\subsection{Interpolation followed by a forward solve}
For the interpolation controls in Table~\ref{tab:literature-and-locked}(d), problems $200$--$219$ give 20 deterministic outputs per interpolant and 200 outputs per diffusion arm (ten draws per problem). Linear Delaunay, nearest-neighbor, and cubic Clough--Tocher interpolation use 500 noiseless input observations. Outside the convex hull, nonperiodic tasks use the nearest observed value. Periodic vorticity uses a $3\times3$ tiling. Each inferred input enters the same task-specific operator. Mean target error on development problems $340$--$419$ selects the interpolant for each task. Table~\ref{tab:solver-controls} applies these choices to 1,000 cases per task and pairs one output per method and problem.

\section{Published results under source protocols}
\label{app:literature-baselines}
Tables~\ref{tab:published-baselines} and~\ref{tab:diffusionpde-optimized-literature} give the published sparse-input and post-optimization comparisons, respectively, using the original metrics and sensor protocols. The first also appears in Table~\ref{tab:literature-and-locked}.
\begin{table}[!htbp]
\caption{\textbf{Published sparse-input errors (\%).} Values for all five methods come from \citet[Table~1]{Huang2024DiffusionPDE}.}
\label{tab:published-baselines}
\centering\apodcomparisonsetup
\setlength{\tabcolsep}{3pt}
\begin{tabular*}{\linewidth}{@{\extracolsep{\fill}}l*{10}{c}@{}}
\toprule
& \multicolumn{2}{c}{\apodtablehead{Darcy}} & \multicolumn{2}{c}{\apodtablehead{Periodic NS}} & \multicolumn{2}{c}{\apodtablehead{Bounded NS}} & \multicolumn{2}{c}{\apodtablehead{Poisson}} & \multicolumn{2}{c@{}}{\apodtablehead{Helmholtz}}\\
\cmidrule(lr){2-3}\cmidrule(lr){4-5}\cmidrule(lr){6-7}\cmidrule(lr){8-9}\cmidrule(l){10-11}
\apodtablehead{Method} & \apodtablehead{Fwd.} & \apodtablehead{Inv.} & \apodtablehead{Fwd.} & \apodtablehead{Inv.} & \apodtablehead{Fwd.} & \apodtablehead{Inv.} & \apodtablehead{Fwd.} & \apodtablehead{Inv.} & \apodtablehead{Fwd.} & \apodtablehead{Inv.}\\
\midrule
FNO          & 28.2 & 49.3 & 101.4 & 96.0 & 82.8 & 69.6 & 100.9 & 232.7 & 98.2 & 218.2\\
PINO         & 35.2 & 49.2 & 101.4 & 96.0 & 81.1 & 69.5 & 107.1 & 231.9 & 106.5 & 216.9\\
DeepONet     & 38.3 & 41.1 & 103.2 & 97.2 & 97.7 & 91.9 & 155.5 & 105.8 & 123.1 & 132.8\\
PINNs        & 48.8 & 59.7 & 142.7 & 146.8 & 100.1 & 105.5 & 128.1 & 130.0 & 142.3 & 160.0\\
DiffusionPDE & 2.5 & 3.2 & 6.9 & 10.4 & 3.9 & 2.7 & 4.5 & 20.0 & 8.8 & 22.6\\
\bottomrule
\end{tabular*}\end{table}

\begin{table}[!htbp]
\centering
\caption{\textbf{Published errors after additional optimization (\%).} Darcy and both Navier--Stokes settings follow the additional-optimization protocol of \citet[Table~5]{Huang2024DiffusionPDE}.}
\label{tab:diffusionpde-optimized-literature}
\apodcomparisonsetup
\begin{tabular}{l*{6}{c}}
\toprule
& \multicolumn{2}{c}{\apodtablehead{Darcy}} & \multicolumn{2}{c}{\apodtablehead{Periodic NS}} & \multicolumn{2}{c}{\apodtablehead{Bounded NS}}\\
\cmidrule(lr){2-3}\cmidrule(lr){4-5}\cmidrule(lr){6-7}
\apodtablehead{Method} & \apodtablehead{Forward} & \apodtablehead{Inverse} & \apodtablehead{Forward} & \apodtablehead{Inverse} & \apodtablehead{Forward} & \apodtablehead{Inverse}\\
\midrule
FNO          & 27.8 & 49.3 & 91.6 & 89.3 & 81.2 & 48.7\\
PINO         & 32.6 & 49.2 & 93.3 & 87.8 & 80.8 & 47.3\\
DeepONet     & 31.3 & 41.1 & 96.5 & 71.9 & 89.1 & 88.6\\
PINNs        & 6.9  & 59.7 & 106.1 & 108.6 & 84.4 & 82.1\\
\bottomrule
\end{tabular}
\end{table}

\FloatBarrier
\section{Supplementary comparisons}
\label{app:supplementary-matches}

\subsection{Output-stage means and direct contrasts}

The schedule and component comparisons use problems $500$--$699$ at latent label zero in four PDE families and $428$ masks in two fixed bounded-flow scenes. We pair finite scores by problem, mask, latent, and output stage. Each bootstrap interval uses $10{,}000$ resamples of problems or, for bounded flow, masks within each scene. Sequential contrasts use the records finite along the entire specified path.

Tables~\ref{tab:supp-mean}--\ref{tab:supp-other} give unscaled errors and paired differences. Figure~\ref{fig:observation-effects} shows relative changes against $R$ and direct differences in percentage points. Direct differences use the common finite records for each pair. For the schedule share, the numerator and denominator use the same records finite throughout the component sequence and the same bootstrap indices. We display the share when the interval for the full change excludes zero. Appendix~\ref{app:artifact-inventory} defines the pairing and resampling calculations. Darcy inverse uses cell misclassification, with coefficient relative $L^2$ error reported separately.

\begin{table}[H]
\centering
\caption{Mean target errors by output stage on common problems and masks. Errors use the unscaled task metrics. Multiplying by 100 gives percentages. Full and Uncorrected APOD coincide for bounded flow.}
\label{tab:supp-mean}
\apodcomparisonsetup
\small
\setlength{\tabcolsep}{5pt}
\renewcommand{\arraystretch}{1.06}
\begin{tabular*}{\linewidth}{@{\extracolsep{\fill}}llc*{4}{c}@{}}
\toprule
\apodtablehead{Task} & \apodtablehead{Endpoint} & \apodtablehead{$n$} & \apodtablehead{$R$} & \apodtablehead{$R+Z$} & \apodtablehead{\shortstack{Uncorrected\\APOD}} & \apodtablehead{$A_4$}\\
\midrule
Darcy fwd & Solver & 200 & 0.02810 & 0.02588 & 0.02587 & 0.02588\\
Darcy fwd & Raw & 200 & 0.06623 & 0.04977 & 0.04991 & 0.04997\\
Darcy inv & Cell error & 200 & 0.07951 & 0.05207 & 0.05190 & 0.05201\\
Darcy inv & Coeff. $L_2$ & 200 & 0.3379 & 0.2280 & 0.2278 & 0.2282\\
\addlinespace[3pt]
Poisson fwd & Solver & 200 & 0.02229 & 0.02124 & 0.02214 & 0.02201\\
Poisson fwd & Raw & 200 & 0.07238 & 0.1376 & 0.1453 & 0.1443\\
Poisson inv & Sample & 200 & 0.1797 & 0.1386 & 0.1387 & 0.1388\\
\addlinespace[3pt]
Helmholtz fwd & Solver & 200 & 0.02280 & 0.02263 & 0.02315 & 0.02315\\
Helmholtz fwd & Raw & 200 & 0.1281 & 0.1603 & 0.1608 & 0.1607\\
Helmholtz inv & Sample & 200 & 0.1817 & 0.1666 & 0.1670 & 0.1669\\
\addlinespace[3pt]
Periodic fwd & Solver & 200 & 0.03323 & 0.03240 & 0.03241 & 0.03232\\
Periodic fwd & Raw & 200 & 0.04536 & 0.04343 & 0.04343 & 0.04160\\
Periodic inv & Sample & 200 & 0.09979 & 0.09628 & 0.09629 & 0.09301\\
Periodic inv & Refined & 200 & 0.06955\rlap{\textsuperscript{a}} & 0.06749 & 0.06746 & 0.06534\\
\addlinespace[3pt]
Bnd. NS fwd & Grid & 428 & 0.02718 & 0.01850 & $=A_4$ & 0.01820\\
Bnd. NS fwd & Fluid & 428 & 0.02470 & 0.01846 & $=A_4$ & 0.01820\\
Bnd. NS inv & Grid & 428 & 0.02609 & 0.01675 & $=A_4$ & 0.01639\\
Bnd. NS inv & Fluid & 428 & 0.02293 & 0.01670 & $=A_4$ & 0.01639\\
\bottomrule
\end{tabular*}
\par\vspace{3pt}
\begin{minipage}{\linewidth}
\apodtablenote\raggedright
\textsuperscript{a}Each sampler supplies its own initial vorticity to the same 1,000-step refinement. Appendix~\ref{app:rollout-controls} describes the paired periodic-flow runs.
\end{minipage}
\end{table}

\begin{table}[!htbp]
\centering
\caption{Signed paired differences in unscaled task-error units with $95\%$ bootstrap intervals. Multiplying by 100 gives percentage points. The $Z$ share is the signed ratio of the two mean changes. For raw Poisson and Helmholtz forward outputs, both changes increase error. Shares are displayed when the interval for $A_4-R$ excludes zero. All four periodic inverse samplers receive the same refinement.}
\label{tab:supp-paired}
\apodcomparisonsetup
\small
\setlength{\tabcolsep}{3pt}
\renewcommand{\arraystretch}{1.06}
\begin{tabularx}{\linewidth}{@{}l*{2}{>{\centering\arraybackslash}X}c@{}}
\toprule
\multicolumn{4}{@{}l}{\textbf{(a) Relative to the released sampler}} \\
\apodtablehead{Task / stage} & \apodtablehead{$R+Z-R$} & \apodtablehead{$A_4-R$} & \apodtablehead{$Z$ share} \\
\midrule
Darcy fwd / Solver & \mbox{-0.00222 \mbox{[-0.00374, -0.00093]}} & \mbox{-0.00222 \mbox{[-0.00372, -0.00093]}} & \mbox{100 \% \mbox{[98, 102]}} \\
Darcy fwd / Raw & \mbox{-0.0165 \mbox{[-0.0226, -0.0106]}} & \mbox{-0.0163 \mbox{[-0.0224, -0.0104]}} & \mbox{101 \% \mbox{[100, 102]}} \\
Darcy inv / Cell error & \mbox{-0.0274 \mbox{[-0.0320, -0.0234]}} & \mbox{-0.0275 \mbox{[-0.0320, -0.0234]}} & \mbox{100 \% \mbox{[99, 100]}} \\
Darcy inv / Coeff. $L_2$ & \mbox{-0.110 \mbox{[-0.117, -0.103]}} & \mbox{-0.110 \mbox{[-0.117, -0.103]}} & \mbox{100 \% \mbox{[100, 101]}} \\
\addlinespace[3pt]
Poisson fwd / Solver & \mbox{-0.00104 \mbox{[-0.00177, -0.00030]}} & \mbox{-0.000280 \mbox{[-0.001170, 0.000668]}} & \emph{Withheld} \\
Poisson fwd / Raw & \mbox{+0.0652 \mbox{[0.0531, 0.0775]}} & \mbox{+0.0719 \mbox{[0.0594, 0.0844]}} & \mbox{91 \% \mbox{[89, 93]}} \\
Poisson inv / Sample & \mbox{-0.0411 \mbox{[-0.0436, -0.0387]}} & \mbox{-0.0409 \mbox{[-0.0434, -0.0385]}} & \mbox{100 \% \mbox{[100, 101]}} \\
\addlinespace[3pt]
Helmholtz fwd / Solver & \mbox{-0.000162 \mbox{[-0.000858, 0.000701]}} & \mbox{+0.000349 \mbox{[-0.000480, 0.001315]}} & \emph{Withheld} \\
Helmholtz fwd / Raw & \mbox{+0.0322 \mbox{[0.0271, 0.0377]}} & \mbox{+0.0325 \mbox{[0.0274, 0.0380]}} & \mbox{99 \% \mbox{[98, 100]}} \\
Helmholtz inv / Sample & \mbox{-0.0151 \mbox{[-0.0161, -0.0141]}} & \mbox{-0.0148 \mbox{[-0.0158, -0.0138]}} & \mbox{102 \% \mbox{[102, 103]}} \\
\addlinespace[3pt]
Periodic fwd / Solver & \mbox{-0.000830 \mbox{[-0.000942, -0.000722]}} & \mbox{-0.000916 \mbox{[-0.001033, -0.000800]}} & \mbox{91 \% \mbox{[86, 95]}} \\
Periodic fwd / Raw & \mbox{-0.00193 \mbox{[-0.00238, -0.00154]}} & \mbox{-0.00376 \mbox{[-0.00423, -0.00335]}} & \mbox{51 \% \mbox{[46, 56]}} \\
Periodic inv / Sample & \mbox{-0.00352 \mbox{[-0.00413, -0.00284]}} & \mbox{-0.00678 \mbox{[-0.00732, -0.00619]}} & \mbox{52 \% \mbox{[45, 58]}} \\
Periodic inv / Refined & \mbox{-0.00206 \mbox{[-0.00248, -0.00163]}} & \mbox{-0.00421 \mbox{[-0.00458, -0.00382]}} & \mbox{49 \% \mbox{[41, 56]}} \\
\addlinespace[3pt]
Bnd. NS fwd / Grid & \mbox{-0.00868 \mbox{[-0.00947, -0.00789]}} & \mbox{-0.00899 \mbox{[-0.00975, -0.00822]}} & \mbox{97 \% \mbox{[94, 99]}} \\
Bnd. NS fwd / Fluid & \mbox{-0.00624 \mbox{[-0.00704, -0.00544]}} & \mbox{-0.00650 \mbox{[-0.00728, -0.00572]}} & \mbox{96 \% \mbox{[93, 99]}} \\
Bnd. NS inv / Grid & \mbox{-0.00934 \mbox{[-0.00990, -0.00878]}} & \mbox{-0.00970 \mbox{[-0.01024, -0.00917]}} & \mbox{96 \% \mbox{[95, 97]}} \\
Bnd. NS inv / Fluid & \mbox{-0.00624 \mbox{[-0.00680, -0.00569]}} & \mbox{-0.00654 \mbox{[-0.00709, -0.00601]}} & \mbox{95 \% \mbox{[94, 97]}} \\
\bottomrule
\end{tabularx}
\par\medskip
\begin{tabularx}{\linewidth}{@{}l*{2}{>{\centering\arraybackslash}X}@{}}
\toprule
\multicolumn{3}{@{}l}{\textbf{(b) Full APOD versus component controls}} \\
\apodtablehead{Task / stage} & \apodtablehead{$A_4-(R+Z)$} & \apodtablehead{Full minus Uncorrected APOD} \\
\midrule
Darcy fwd / Solver & \mbox{+0.000001 \mbox{[-0.000034, 0.000036]}} & \mbox{+0.000010 \mbox{[-0.000037, 0.000059]}} \\
Darcy fwd / Raw & \mbox{+0.000193 \mbox{[0.000063, 0.000352]}} & \mbox{+0.000059 \mbox{[-0.000112, 0.000246]}} \\
Darcy inv / Cell error & \mbox{-0.000054 \mbox{[-0.000246, 0.000132]}} & \mbox{+0.000119 \mbox{[-0.000026, 0.000273]}} \\
Darcy inv / Coeff. $L_2$ & \mbox{+0.000202 \mbox{[-0.000358, 0.000752]}} & \mbox{+0.000423 \mbox{[-0.000088, 0.000940]}} \\
\addlinespace[3pt]
Poisson fwd / Solver & \mbox{+0.000764 \mbox{[0.000364, 0.001166]}} & \mbox{-0.000129 \mbox{[-0.000315, 0.000033]}} \\
Poisson fwd / Raw & \mbox{+0.00667 \mbox{[0.00538, 0.00786]}} & \mbox{-0.00104 \mbox{[-0.00331, 0.00046]}} \\
Poisson inv / Sample & \mbox{+0.000186 \mbox{[-0.000123, 0.000507]}} & \mbox{+0.000105 \mbox{[-0.000172, 0.000378]}} \\
\addlinespace[3pt]
Helmholtz fwd / Solver & \mbox{+0.000511 \mbox{[-0.000066, 0.001107]}} & \mbox{-0.000002 \mbox{[-0.000140, 0.000126]}} \\
Helmholtz fwd / Raw & \mbox{+0.000328 \mbox{[0.000087, 0.000576]}} & \mbox{-0.000108 \mbox{[-0.000179, -0.000043]}} \\
Helmholtz inv / Sample & \mbox{+0.000328 \mbox{[0.000256, 0.000403]}} & \mbox{-0.000008 \mbox{[-0.000015, -0.000002]}} \\
\addlinespace[3pt]
Periodic fwd / Solver & \mbox{-0.000086 \mbox{[-0.000126, -0.000046]}} & \mbox{-0.000090 \mbox{[-0.000130, -0.000051]}} \\
Periodic fwd / Raw & \mbox{-0.00183 \mbox{[-0.00189, -0.00176]}} & \mbox{-0.00182 \mbox{[-0.00189, -0.00176]}} \\
Periodic inv / Sample & \mbox{-0.00326 \mbox{[-0.00361, -0.00292]}} & \mbox{-0.00328 \mbox{[-0.00363, -0.00293]}} \\
Periodic inv / Refined & \mbox{-0.00215 \mbox{[-0.00243, -0.00185]}} & \mbox{-0.00213 \mbox{[-0.00240, -0.00184]}} \\
\addlinespace[3pt]
Bnd. NS fwd / Grid & \mbox{-0.000306 \mbox{[-0.000523, -0.000132]}} & \emph{Inactive} \\
Bnd. NS fwd / Fluid & \mbox{-0.000262 \mbox{[-0.000478, -0.000088]}} & \emph{Inactive} \\
Bnd. NS inv / Grid & \mbox{-0.000358 \mbox{[-0.000467, -0.000259]}} & \emph{Inactive} \\
Bnd. NS inv / Fluid & \mbox{-0.000303 \mbox{[-0.000412, -0.000206]}} & \emph{Inactive} \\
\bottomrule
\end{tabularx}
\end{table}

Before periodic inverse refinement, $(R+Z)-R=-0.3515$ and $A_4-R=-0.6777$ percentage points, giving a schedule share of $52\%$. The direct differences $A_4-(R+Z)=-0.3262$ and full APOD minus Uncorrected APOD ($-0.3281$) have similar magnitudes. The latter holds observation treatment fixed. The former also changes anchoring, overwrite and released PDE guidance.

\begin{figure}[!htbp]
\centering
\includegraphics[width=.96\linewidth]{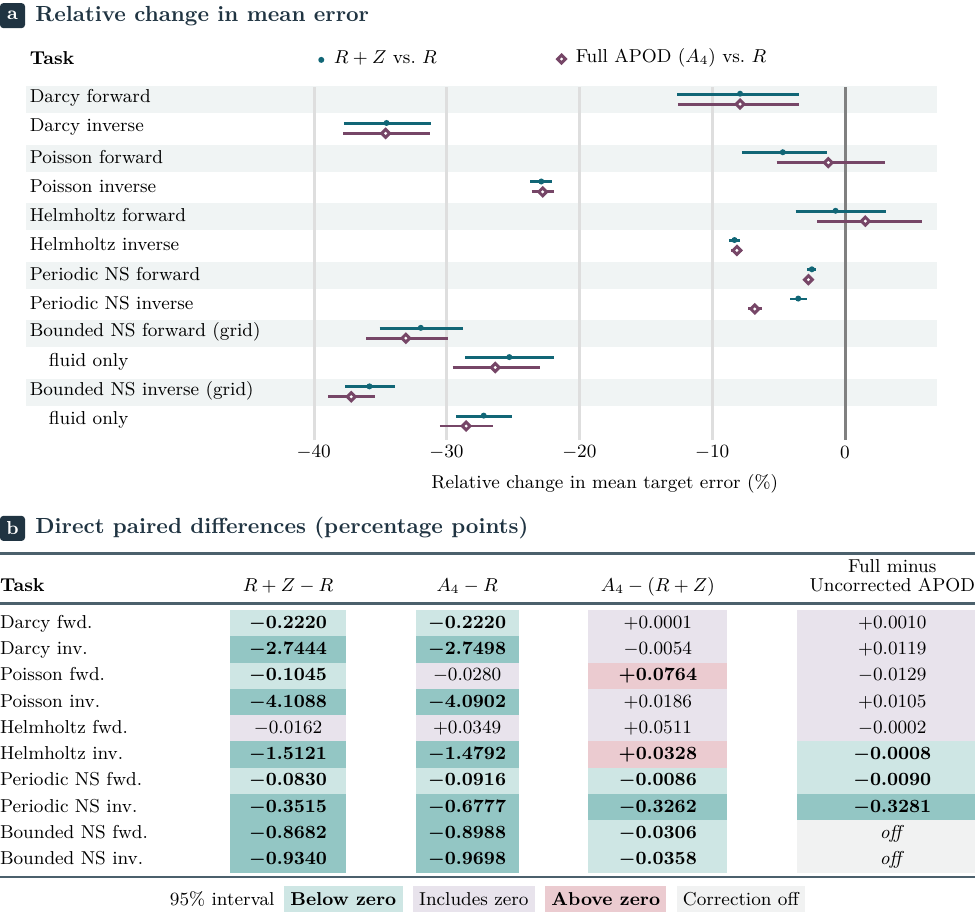}
\caption{\textbf{Observation scheduling and full-method effects.} Panel~(a) reports $100(\bar e_V-\bar e_R)/\bar e_R$ for each method $V$ relative to $R$, with paired $95\%$ bootstrap intervals. Panel~(b) gives direct paired mean error differences in the indicated subtraction order. Values are converted to percentage points before rounding to four decimal places. Negative values favor the first method. Teal and rose mark intervals entirely below and above zero, respectively. Lavender marks intervals containing zero, and gray identifies the inactive bounded-flow correction (full and Uncorrected APOD coincide). Darker teal or rose indicates a point-estimate magnitude of at least $0.3$ percentage points. Scoring stages follow Table~\ref{tab:common-samplers}. Panel~(a) includes both full-grid and fluid-only bounded-flow scores. Bold numbers mark paired differences whose $95\%$ intervals exclude zero.}
\label{fig:observation-effects}
\end{figure}

\FloatBarrier

\subsection{Component contrasts and decomposition}

Table~\ref{tab:supp-path} adds the operations in sequence from $R$ to $A_4$. Panels (a) and (b) of Table~\ref{tab:supp-factor} give the schedule change for each of the four anchoring and overwrite combinations.

\begin{table}[!htbp]
\centering
\caption{Sequential decomposition in unscaled error units. The path runs from $R$ through the schedule transplant, Anchored baseline and Uncorrected APOD to full APOD. Entries are signed differences with $95\%$ intervals. Shares depend on this order and are rounded to integer percentages. A negative share can round to $-0\%$.}
\label{tab:supp-path}
\apodcomparisonsetup
\small
\setlength{\tabcolsep}{3pt}
\renewcommand{\arraystretch}{1.13}
\newcommand{\apodpair}[2]{%
  {\renewcommand{\arraystretch}{1}%
   \begin{tabular}[t]{@{}c@{}}\strut#1\\\strut#2\end{tabular}}}
\begin{tabularx}{\linewidth}{@{}l*{2}{>{\centering\arraybackslash}X}@{}}
\toprule
\multicolumn{3}{@{}l}{\textbf{(a) Observation operations}} \\
\apodtablehead{Task / stage} & \apodtablehead{Schedule change} & \apodtablehead{Anchoring and overwrite} \\
\midrule
Darcy fwd / Solver & \mbox{-0.00222 \mbox{[-0.00374, -0.00093]}\enspace(100 \%)} & \mbox{-0.000018 \mbox{[-0.000066, 0.000029]}\enspace(1 \%)} \\
Darcy fwd / Raw & \mbox{-0.0165 \mbox{[-0.0226, -0.0106]}\enspace(101 \%)} & \mbox{+0.000098 \mbox{[-0.000002, 0.000219]}\enspace(-1 \%)} \\
Darcy inv / Cell error & \mbox{-0.0274 \mbox{[-0.0320, -0.0234]}\enspace(100 \%)} & \mbox{-0.000132 \mbox{[-0.000305, 0.000017]}\enspace(0 \%)} \\
Darcy inv / Coeff. $L_2$ & \mbox{-0.110 \mbox{[-0.117, -0.103]}\enspace(100 \%)} & \mbox{-0.000085 \mbox{[-0.000631, 0.000423]}\enspace(0 \%)} \\
\addlinespace[3pt]
Poisson fwd / Solver & \mbox{-0.00104 \mbox{[-0.00177, -0.00030]}} & \mbox{-0.000007 \mbox{[-0.000167, 0.000176]}} \\
Poisson fwd / Raw & \mbox{+0.0652 \mbox{[0.0531, 0.0775]}\enspace(91 \%)} & \mbox{+0.000380 \mbox{[-0.001524, 0.002727]}\enspace(1 \%)} \\
Poisson inv / Sample & \mbox{-0.0411 \mbox{[-0.0436, -0.0387]}\enspace(100 \%)} & \mbox{+0.000379 \mbox{[0.000138, 0.000629]}\enspace(-1 \%)} \\
\addlinespace[3pt]
Helmholtz fwd / Solver & \mbox{-0.000162 \mbox{[-0.000858, 0.000701]}} & \mbox{-0.000041 \mbox{[-0.000140, 0.000056]}} \\
Helmholtz fwd / Raw & \mbox{+0.0322 \mbox{[0.0271, 0.0377]}\enspace(99 \%)} & \mbox{-0.000057 \mbox{[-0.000171, 0.000043]}\enspace(-0 \%)} \\
\bottomrule
\end{tabularx}
\par\vspace{6pt}
\begin{tabularx}{\linewidth}{@{}l*{3}{>{\centering\arraybackslash}X}@{}}
\toprule
\multicolumn{4}{@{}l}{\textbf{(b) Physical guidance and total change}} \\
\apodtablehead{Task / stage} & \apodtablehead{\shortstack{Remove released\\PDE term}} & \apodtablehead{New correction} & \apodtablehead{Full difference} \\
\midrule
Darcy fwd / Solver & \apodpair{+0.000009}{[-0.000013, 0.000031]\enspace(-0 \%)} & \apodpair{+0.000010}{[-0.000037, 0.000059]\enspace(-0 \%)} & \apodpair{-0.00222}{[-0.00372, -0.00093]} \\[2pt]
Darcy fwd / Raw & \apodpair{+0.000036}{[-0.000028, 0.000106]\enspace(-0 \%)} & \apodpair{+0.000059}{[-0.000112, 0.000246]\enspace(-0 \%)} & \apodpair{-0.0163}{[-0.0224, -0.0104]} \\[2pt]
Darcy inv / Cell error & \apodpair{-0.000042}{[-0.000141, 0.000061]\enspace(0 \%)} & \apodpair{+0.000119}{[-0.000026, 0.000273]\enspace(-0 \%)} & \apodpair{-0.0275}{[-0.0320, -0.0234]} \\[2pt]
Darcy inv / Coeff. $L_2$ & \apodpair{-0.000137}{[-0.000547, 0.000285]\enspace(0 \%)} & \apodpair{+0.000423}{[-0.000088, 0.000940]\enspace(-0 \%)} & \apodpair{-0.110}{[-0.117, -0.103]} \\[2pt]
\addlinespace[3pt]
Poisson fwd / Solver & \apodpair{+0.000900}{[0.000494, 0.001315]} & \apodpair{-0.000129}{[-0.000315, 0.000033]} & \apodpair{-0.000280}{[-0.001170, 0.000668]} \\[2pt]
Poisson fwd / Raw & \apodpair{+0.00733}{[0.00645, 0.00825]\enspace(10 \%)} & \apodpair{-0.00104}{[-0.00331, 0.00046]\enspace(-1 \%)} & \apodpair{+0.0719}{[0.0594, 0.0844]} \\[2pt]
Poisson inv / Sample & \apodpair{-0.000297}{[-0.000585, -0.000006]\enspace(1 \%)} & \apodpair{+0.000105}{[-0.000172, 0.000378]\enspace(-0 \%)} & \apodpair{-0.0409}{[-0.0434, -0.0385]} \\[2pt]
\addlinespace[3pt]
Helmholtz fwd / Solver & \apodpair{+0.000554}{[-0.000043, 0.001177]} & \apodpair{-0.000002}{[-0.000140, 0.000126]} & \apodpair{+0.000349}{[-0.000480, 0.001315]} \\[2pt]
Helmholtz fwd / Raw & \apodpair{+0.000493}{[0.000279, 0.000712]\enspace(2 \%)} & \apodpair{-0.000108}{[-0.000179, -0.000043]\enspace(-0 \%)} & \apodpair{+0.0325}{[0.0274, 0.0380]} \\[2pt]
\bottomrule
\end{tabularx}
\end{table}

\begin{table}[!htbp]
\centering
\caption{Sequential decomposition in unscaled error units, continued from Table~\ref{tab:supp-path}. The final panel compares the two anchored samplers on bounded flow. Rounding can leave the shares short of or above $100\%$.}
\label{tab:supp-path-bounded}
\apodcomparisonsetup
\small
\setlength{\tabcolsep}{3pt}
\renewcommand{\arraystretch}{1.13}
\newcommand{\apodpair}[2]{%
  {\renewcommand{\arraystretch}{1}%
   \begin{tabular}[t]{@{}c@{}}\strut#1\\\strut#2\end{tabular}}}
\begin{tabularx}{\linewidth}{@{}l*{2}{>{\centering\arraybackslash}X}@{}}
\toprule
\multicolumn{3}{@{}l}{\textbf{(a) Observation operations}} \\
\apodtablehead{Task / stage} & \apodtablehead{Schedule change} & \apodtablehead{Anchoring and overwrite} \\
\midrule
Helmholtz inv / Sample & \mbox{-0.0151 \mbox{[-0.0161, -0.0141]}\enspace(102 \%)} & \mbox{+0.000002 \mbox{[-0.000005, 0.000010]}\enspace(-0 \%)} \\
\addlinespace[3pt]
Periodic fwd / Solver & \mbox{-0.000830 \mbox{[-0.000942, -0.000722]}\enspace(91 \%)} & \mbox{+0.000002 \mbox{[-0.000002, 0.000005]}\enspace(-0 \%)} \\
Periodic fwd / Raw & \mbox{-0.00193 \mbox{[-0.00238, -0.00154]}\enspace(51 \%)} & \mbox{-0.000004 \mbox{[-0.000018, 0.000007]}\enspace(0 \%)} \\
Periodic inv / Sample & \mbox{-0.00352 \mbox{[-0.00413, -0.00284]}\enspace(52 \%)} & \mbox{-0.000164 \mbox{[-0.000512, 0.000174]}\enspace(2 \%)} \\
\addlinespace[3pt]
Bnd. NS fwd / Grid & \mbox{-0.00868 \mbox{[-0.00947, -0.00789]}\enspace(97 \%)} & \mbox{-0.000348 \mbox{[-0.000565, -0.000175]}\enspace(4 \%)} \\
Bnd. NS fwd / Fluid & \mbox{-0.00624 \mbox{[-0.00704, -0.00544]}\enspace(96 \%)} & \mbox{-0.000304 \mbox{[-0.000518, -0.000132]}\enspace(5 \%)} \\
Bnd. NS inv / Grid & \mbox{-0.00934 \mbox{[-0.00990, -0.00878]}\enspace(96 \%)} & \mbox{-0.000443 \mbox{[-0.000558, -0.000340]}\enspace(5 \%)} \\
Bnd. NS inv / Fluid & \mbox{-0.00624 \mbox{[-0.00680, -0.00569]}\enspace(95 \%)} & \mbox{-0.000388 \mbox{[-0.000503, -0.000286]}\enspace(6 \%)} \\
\bottomrule
\end{tabularx}
\par\vspace{6pt}
\begin{tabularx}{\linewidth}{@{}l*{3}{>{\centering\arraybackslash}X}@{}}
\toprule
\multicolumn{4}{@{}l}{\textbf{(b) Physical guidance and total change}} \\
\apodtablehead{Task / stage} & \apodtablehead{\shortstack{Remove released\\PDE term}} & \apodtablehead{New correction} & \apodtablehead{Full difference} \\
\midrule
Helmholtz inv / Sample & \apodpair{+0.000334}{[0.000264, 0.000409]\enspace(-2 \%)} & \apodpair{-0.000008}{[-0.000015, -0.000002]\enspace(0 \%)} & \apodpair{-0.0148}{[-0.0158, -0.0138]} \\[2pt]
\addlinespace[3pt]
Periodic fwd / Solver & \apodpair{+0.000002}{[0.000000, 0.000004]\enspace(-0 \%)} & \apodpair{-0.000090}{[-0.000130, -0.000051]\enspace(10 \%)} & \apodpair{-0.000916}{[-0.001033, -0.000800]} \\[2pt]
Periodic fwd / Raw & \apodpair{+0.000004}{[-0.000002, 0.000009]\enspace(-0 \%)} & \apodpair{-0.00182}{[-0.00189, -0.00176]\enspace(49 \%)} & \apodpair{-0.00376}{[-0.00423, -0.00335]} \\[2pt]
Periodic inv / Sample & \apodpair{+0.000183}{[-0.000125, 0.000491]\enspace(-3 \%)} & \apodpair{-0.00328}{[-0.00363, -0.00293]\enspace(48 \%)} & \apodpair{-0.00678}{[-0.00732, -0.00619]} \\[2pt]
\bottomrule
\end{tabularx}
\par\vspace{6pt}
\begin{tabularx}{\linewidth}{@{}l*{3}{>{\centering\arraybackslash}X}@{}}
\toprule
\multicolumn{4}{@{}l}{\textbf{(c) Bounded NS controls and total change}} \\
\apodtablehead{Task / stage} & \apodtablehead{\shortstack{Difference between\\anchored samplers}} & \apodtablehead{New correction} & \apodtablehead{Full difference} \\
\midrule
Bnd. NS fwd / Grid & \apodpair{+0.000042}{[0.000015, 0.000068]\enspace(-0 \%)} & $0$ (inactive) & \apodpair{-0.00899}{[-0.00975, -0.00822]} \\[2pt]
Bnd. NS fwd / Fluid & \apodpair{+0.000042}{[0.000015, 0.000068]\enspace(-1 \%)} & $0$ (inactive) & \apodpair{-0.00650}{[-0.00728, -0.00572]} \\[2pt]
Bnd. NS inv / Grid & \apodpair{+0.000085}{[0.000074, 0.000099]\enspace(-1 \%)} & $0$ (inactive) & \apodpair{-0.00970}{[-0.01024, -0.00917]} \\[2pt]
Bnd. NS inv / Fluid & \apodpair{+0.000085}{[0.000074, 0.000099]\enspace(-1 \%)} & $0$ (inactive) & \apodpair{-0.00654}{[-0.00709, -0.00601]} \\[2pt]
\bottomrule
\end{tabularx}
\par\vspace{4pt}
\begin{minipage}{\linewidth}
\apodtablenote\raggedright
The first contrast subtracts the Anchored baseline error from the Uncorrected APOD error. The baseline retains the late raw-path speed surrogate described in Appendix~\ref{app:implementation}. Both configurations use terminal overwrite. The signed endpoint contrast compares the two samplers. The local APOD correction is identically inactive on bounded speed fields.
\end{minipage}
\end{table}

\begin{table}[!htbp]
\centering
\caption{Paired schedule effects in unscaled error units at fixed anchoring and terminal overwrite, with $95\%$ bootstrap intervals. In an overwrite-on column, \emph{Same} denotes agreement, to the precision shown, with the overwrite-off contrast immediately to its left. The main effect averages the four on-minus-off contrasts equally on records finite in all eight cells. Its interval resamples these per-record averages.}
\label{tab:supp-factor}
\apodcomparisonsetup
\small
\setlength{\tabcolsep}{3pt}
\renewcommand{\arraystretch}{0.98}
\newcommand{\apodpair}[2]{%
  {\renewcommand{\arraystretch}{0.98}%
   \begin{tabular}[t]{@{}c@{}}\strut#1\\[-1pt]\strut#2\end{tabular}}}
\begin{tabularx}{\linewidth}{@{}l*{2}{>{\centering\arraybackslash}X}@{}}
\toprule
\multicolumn{3}{@{}l}{\textbf{(a) Anchoring off}} \\
\apodtablehead{Task / stage} & \apodtablehead{Both off} & \apodtablehead{Overwrite only} \\
\midrule
Darcy fwd / Raw & \mbox{-0.0165 \mbox{[-0.0226, -0.0106]}} & Same \\
Darcy fwd / Solver & \mbox{-0.00222 \mbox{[-0.00374, -0.00093]}} & \mbox{-0.00179 \mbox{[-0.00299, -0.00074]}} \\
Darcy inv / Cell error & \mbox{-0.0274 \mbox{[-0.0320, -0.0234]}} & Same \\
\addlinespace[1.5pt]
Poisson fwd / Raw & \mbox{+0.0652 \mbox{[0.0531, 0.0775]}} & Same \\
Poisson fwd / Solver & \mbox{-0.00104 \mbox{[-0.00177, -0.00030]}} & \mbox{-0.00105 \mbox{[-0.00178, -0.00030]}} \\
Poisson inv / Sample & \mbox{-0.0411 \mbox{[-0.0436, -0.0387]}} & Same \\
\addlinespace[1.5pt]
Helmholtz fwd / Raw & \mbox{+0.0322 \mbox{[0.0271, 0.0377]}} & Same \\
Helmholtz fwd / Solver & \mbox{-0.000162 \mbox{[-0.000858, 0.000701]}} & \mbox{-0.000198 \mbox{[-0.000884, 0.000636]}} \\
Helmholtz inv / Sample & \mbox{-0.0151 \mbox{[-0.0161, -0.0141]}} & Same \\
\addlinespace[1.5pt]
Periodic fwd / Raw & \mbox{-0.00193 \mbox{[-0.00238, -0.00154]}} & Same \\
Periodic fwd / Solver & \mbox{-0.000830 \mbox{[-0.000942, -0.000722]}} & \mbox{-0.000827 \mbox{[-0.000938, -0.000720]}} \\
Periodic inv / Sample & \mbox{-0.00352 \mbox{[-0.00413, -0.00284]}} & Same to $3{\times}10^{-17}$ per problem \\
\addlinespace[1.5pt]
Bnd. NS fwd / Grid & \mbox{-0.00868 \mbox{[-0.00947, -0.00789]}} & \mbox{-0.00624 \mbox{[-0.00704, -0.00544]}} \\
Bnd. NS fwd / Fluid & \mbox{-0.00624 \mbox{[-0.00704, -0.00544]}} & Same \\
Bnd. NS inv / Grid & \mbox{-0.00934 \mbox{[-0.00990, -0.00878]}} & \mbox{-0.00624 \mbox{[-0.00680, -0.00569]}} \\
Bnd. NS inv / Fluid & \mbox{-0.00624 \mbox{[-0.00680, -0.00569]}} & Same \\
\bottomrule
\end{tabularx}
\par\vspace{2pt}
\begin{tabularx}{\linewidth}{@{}l*{3}{>{\centering\arraybackslash}X}@{}}
\toprule
\multicolumn{4}{@{}l}{\textbf{(b) Anchoring on and average effect}} \\
\apodtablehead{Task / stage} & \apodtablehead{Anchor only} & \apodtablehead{Both on} & \apodtablehead{Main effect} \\
\midrule
Darcy fwd / Raw & \apodpair{-0.0152}{[-0.0205, -0.0098]} & Same & \apodpair{-0.0158}{[-0.0213, -0.0104]} \\
Darcy fwd / Solver & \apodpair{-0.00171}{[-0.00274, -0.00074]} & \apodpair{-0.00169}{[-0.00271, -0.00073]} & \apodpair{-0.00185}{[-0.00293, -0.00085]} \\
Darcy inv / Cell error & \apodpair{-0.0274}{[-0.0319, -0.0234]} & Same & \apodpair{-0.0274}{[-0.0319, -0.0234]} \\
\addlinespace[1.5pt]
Poisson fwd / Raw & \apodpair{+0.0656}{[0.0534, 0.0780]} & Same & \apodpair{+0.0654}{[0.0532, 0.0777]} \\
Poisson fwd / Solver & \apodpair{-0.00106}{[-0.00175, -0.00034]} & \apodpair{-0.00105}{[-0.00174, -0.00034]} & \apodpair{-0.00105}{[-0.00176, -0.00033]} \\
Poisson inv / Sample & \apodpair{-0.0407}{[-0.0432, -0.0383]} & Same & \apodpair{-0.0409}{[-0.0434, -0.0385]} \\
\addlinespace[1.5pt]
Helmholtz fwd / Raw & \apodpair{+0.0321}{[0.0270, 0.0376]} & Same & \apodpair{+0.0321}{[0.0270, 0.0376]} \\
Helmholtz fwd / Solver & \apodpair{-0.000238}{[-0.000942, 0.000621]} & \apodpair{-0.000266}{[-0.000933, 0.000526]} & \apodpair{-0.000216}{[-0.000896, 0.000621]} \\
Helmholtz inv / Sample & \apodpair{-0.0151}{[-0.0161, -0.0141]} & Same & \apodpair{-0.0151}{[-0.0161, -0.0141]} \\
\addlinespace[1.5pt]
Periodic fwd / Raw & \apodpair{-0.00194}{[-0.00238, -0.00154]} & Same & \apodpair{-0.00194}{[-0.00238, -0.00154]} \\
Periodic fwd / Solver & \apodpair{-0.000831}{[-0.000943, -0.000723]} & \apodpair{-0.000826}{[-0.000937, -0.000717]} & \apodpair{-0.000829}{[-0.000940, -0.000721]} \\
Periodic inv / Sample & \apodpair{-0.00367}{[-0.00425, -0.00303]} & Same & \apodpair{-0.00359}{[-0.00416, -0.00295]} \\
\addlinespace[1.5pt]
Bnd. NS fwd / Grid & \apodpair{-0.0130}{[-0.0138, -0.0123]} & \apodpair{-0.00657}{[-0.00732, -0.00582]} & \apodpair{-0.00864}{[-0.00932, -0.00795]} \\
Bnd. NS fwd / Fluid & \apodpair{-0.00657}{[-0.00732, -0.00582]} & Same & \apodpair{-0.00641}{[-0.00710, -0.00571]} \\
Bnd. NS inv / Grid & \apodpair{-0.0136}{[-0.0141, -0.0131]} & \apodpair{-0.00622}{[-0.00674, -0.00570]} & \apodpair{-0.00884}{[-0.00927, -0.00841]} \\
Bnd. NS inv / Fluid & \apodpair{-0.00622}{[-0.00674, -0.00570]} & Same & \apodpair{-0.00623}{[-0.00666, -0.00579]} \\
\bottomrule
\end{tabularx}
\end{table}

\FloatBarrier
\begin{table}[!htb]
\centering
\caption{Signed paired differences in unscaled error units with $95\%$ intervals. Anchoring and overwrite each add just the named operation to the released reference, and correction is full APOD minus Uncorrected APOD. These contrasts condition on different settings. Negative values favor the added operation. The bounded-flow correction is inactive.}
\label{tab:supp-other}
\apodcomparisonsetup
\small
\setlength{\tabcolsep}{3pt}
\renewcommand{\arraystretch}{1.13}
\newcommand{\apodpair}[2]{%
  {\renewcommand{\arraystretch}{1}%
   \begin{tabular}[t]{@{}c@{}}\strut#1\\\strut#2\end{tabular}}}
\begin{tabularx}{\linewidth}{@{}ll>{\centering\arraybackslash}X>{\centering\arraybackslash}X>{\centering\arraybackslash}X@{}}
\toprule
\apodtablehead{Task} & \apodtablehead{Endpoint} & \apodtablehead{Anchoring} & \apodtablehead{Overwrite} & \apodtablehead{Physical correction}\\
\midrule
Darcy fwd & Solver & \apodpair{-0.0005}{[-0.0017, 0.0003]} & \apodpair{-0.000426}{[-0.001274, 0.000001]} & \apodpair{+0.00001}{[-0.00004, 0.00006]}\\[3pt]
Darcy inv & Misclass. & \apodpair{-0.0002}{[-0.0005, 0.0002]} & 0 (exact) & \apodpair{+0.000119}{[-0.000026, 0.000273]}\\[3pt]
Poisson fwd & Solver & \apodpair{-0.000001}{[-0.00004, 0.00004]} & \apodpair{+0.000006}{[-0.00001, 0.00003]} & \apodpair{-0.000129}{[-0.000315, 0.000033]}\\[3pt]
Poisson inv & Raw & \apodpair{+0.000004}{[-0.000002, 0.000009]} & 0 (exact) & \apodpair{+0.0001}{[-0.0002, 0.0004]}\\[3pt]
Helmholtz fwd & Solver & \apodpair{+0.00006}{[-0.00006, 0.00018]} & \apodpair{-0.00002}{[-0.00004, 0.00001]} & \apodpair{-0.000002}{[-0.00014, 0.00013]}\\[3pt]
Helmholtz inv & Raw & \apodpair{+0.000007}{[-0.000001, 0.000015]} & 0 (exact) & \apodpair{-0.000008}{[-0.000015, -0.000002]}\\[3pt]
Periodic fwd & Solver & \apodpair{+0.000004}{[-0.000005, 0.000012]} & \apodpair{-0.000003}{[-0.000007, 0.000002]} & \apodpair{-0.00009}{[-0.00013, -0.00005]}\\[3pt]
Periodic inv & Raw & \apodpair{-0.00001}{[-0.00002, -0.0000003]} & 0 (round-off) & \apodpair{-0.0033}{[-0.0036, -0.0029]}\\[3pt]
Bnd. NS fwd & Grid & \apodpair{+0.0041}{[0.0035, 0.0047]} & \apodpair{-0.0025}{[-0.0026, -0.0024]} & $0$ (inactive)\\[3pt]
Bnd. NS fwd & Fluid & \apodpair{+0.00003}{[-0.0007, 0.0007]} & 0 (exact) & \emph{Inactive}\\[3pt]
Bnd. NS inv & Grid & \apodpair{+0.0039}{[0.0033, 0.0045]} & \apodpair{-0.0032}{[-0.0033, -0.0030]} & $0$ (inactive)\\[3pt]
Bnd. NS inv & Fluid & \apodpair{-0.0004}{[-0.0010, 0.0002]} & 0 (exact) & \emph{Inactive}\\[3pt]
\bottomrule
\end{tabularx}
\end{table}

\paragraph{Full APOD against the Anchored baseline.}
Both pipelines use the same observation schedule, anchor and terminal overwrite. On 200 matched cases, full minus Anchored gives $+0.077$ percentage points for solved Poisson forward ($95\%$ interval $[0.034,0.120]$), $+0.033$ for sampled Helmholtz inverse ($[0.025,0.040]$), and $-0.310$ for sampled periodic inverse ($[-0.347,-0.272]$). We applied the paired resampling rule of Appendix~\ref{app:artifact-inventory} to the two errors on each problem. In periodic flow this comparison replaces terminal-only guidance on the raw path with the projected rollout update.

\paragraph{Bounded-flow replay.}\label{app:bounded-replay}
The Anchored baseline still differentiates the released scalar-speed surrogate on the raw denoiser path. We replayed 16 fixed scene--mask keys, eight per direction across both scenes. On every key the first differing tracked sampler tensor was the guidance gradient at update $i=1601$ (zero-based), producing different states $z_{1602}$. Setting just the surrogate weight to zero made the Anchored baseline agree bit for bit with Uncorrected APOD through all 2,000 steps. Across all 428 masks, Uncorrected APOD minus the Anchored baseline gives $+0.000042$ forward and $+0.000085$ inverse in fluid-only relative error. Both differences favor the retained surrogate. Each scene contributes masks to both directions.

\subsection{Darcy controls and external samplers}
\label{app:external-methods}
Table~\ref{tab:supp-darcy} gives final Darcy controls. The generator-consistent residual diverged at the released PDE weight on all 200 problems per direction. Its adjusted setting and the no-PDE control gave the same rounded errors. The full-study APOD configuration came from a cross-task study with 3,458 task--configuration evaluations. The released baseline uses its published defaults. Table~\ref{tab:supp-darcy} reports the separate Darcy comparison at eight candidates per method and direction. Adjusted $R$ retains the released operator and its $0.8N$ switch. The initial sensor weights in these configurations are $5$ forward and $10{,}000$ inverse, each multiplied by $0.1$ after the switch. For $R_{\rm CT}$, the final physical weights are $3.5302175\times10^{-3}$ and $3.5302175\times10^{-9}$, respectively.

The Darcy-specific APOD control uses initial sensor weights $5$ forward and $20{,}000$ inverse, late multiplier $0.1$, and displacement multipliers $\rho_{\rm pde}=2$ and $0.5$, respectively. Both directions use a logistic gate with $(f_{\rm gate},f_{\rm ref},\gamma_{\rm g})=(0.8,1,1)$, $(\ell_{\rm g},\epsilon_{\rm g})=(0.5,10^{-4})$, $\mu=1$ and $K=8$. Both selected DDNM configurations use 2,000 steps and $\eta_{\rm DDNM}=0.85$.

Our DDNM adaptation enforces noiseless measurements in the denoised estimate \citep{wang2023ddnm}. At state $z_i$ and noise level $\sigma_i$, let $q_i$ be the denoiser output, $\hat\epsilon_i=(z_i-q_i)/\sigma_i$ its implied noise, and $\tilde q_i=\freeproj q_i+\bar y$ the prediction after measurement overwrite. Let $\xi_i$ be fresh standard Gaussian noise and $\eta_{\rm DDNM}=0.85$ its mixing coefficient. We advance once per noise level using
\[
 z_{i+1}=\tilde q_i+\sigma_{i+1}\bigl(\sqrt{1-\eta_{\rm DDNM}^2}\,\hat\epsilon_i+\eta_{\rm DDNM}\,\xi_i\bigr).
\]
The last level has $\sigma_{i+1}=0$ and returns $\tilde q_i$. Each run follows a single descending schedule without revisiting a noise level. Table~\ref{tab:supp-external} gives results at 100 and 2,000 steps. Both use the schedule in Appendix~\ref{app:impl} at the indicated length. At 2,000 steps the direct/solved forward errors are $12.81/3.20\%$ for Poisson, $19.54/3.86\%$ for Helmholtz and $6.03/5.08\%$ for periodic flow. For raw Poisson response, the paired DDNM minus APOD difference is $-1.62$ percentage points ($95\%$ interval $[-3.16,-0.10]$). DAPS and Trust Sampling share the same frozen \DiffPDE prior. FunDPS uses its own checkpoint, normalization and 500-step sampler \citep{yao2025fundps}.

All DDNM outputs were finite. For Darcy inverse, $R$, $A_4$ and FunDPS share 197 finite cases. DAPS used 200 annealing levels from $100$ (capped at the checkpoint maximum) to $0.1$, with five Euler denoiser calls per level on a grid ending at $0.01$ and a final step to zero. Each level used 100 Langevin updates, a sensor likelihood scale of $0.01$ in model units and a linear learning-rate schedule with minimum ratio $0.01$. The initial rates were $5\times10^{-5}$ for Poisson inverse and $10^{-4}$ for periodic inverse flow. DAPS resets a non-finite sample to zero after a Langevin block. All 50 batch counters per task recorded zero resets.

Trust Sampling used 200 steps on the same noise schedule as DDNM, with stochastic noise coefficient $1$ and a unit-length gradient update for the masked observation loss. The expected number of inner updates rose linearly from zero to eight, with stochastic rounding to an integer. An update was allowed while the predicted-noise norm was at most $\sqrt d$, where $d$ counts entries in the two-channel field. Both Trust Sampling and DAPS returned 200 finite outputs per task. For these adaptations and DDNM, each problem's stochastic updates used its initial seed plus $7{,}000{,}003$. For stochastic rounding, Trust Sampling used the first such seed in the four-problem batch plus $17$.

The native FunDPS masks for periodic and Helmholtz inverse place 500 locations in each channel and assign the unobserved channel zero weight. In the one-channel adapter, its support is empty and differentiating the square root of its zero sum of squares produces a non-finite gradient. We take the square root on positive sums only and return zero loss and gradient at zero. This preserves the measured-channel loss. Both the repaired common-mask runs and the native convention give 200 finite outputs per direction. Mean errors with the native convention are $30.94\%$ on Helmholtz and $27.65\%$ on periodic flow. Native minus repaired differences are $+0.15$ percentage points ($95\%$ interval $[-0.11,0.43]$) and $-0.09$ ($[-0.27,0.09]$). On the 200 saved Poisson forward fields, FunDPS gives $14.48\%$ on the direct response and about $6.4\%$ after solving from its inferred source. As a separate check, we ran the published 500-step generation configurations on the first ten examples from each non-bounded test split, with the native batch mask and a $128\times128$ grid. Mean direct forward errors for Darcy, periodic flow, Poisson and Helmholtz were $4.72\%$, $15.03\%$, $14.71\%$ and $12.28\%$, respectively. These ten-case diagnostics use a different population from the published benchmark and from the 200 common-mask comparisons. The bounded runs retain the checkpoint's training normalization. Across the two fixed scenes, full-grid forward/inverse errors are $4.79/16.58\%$, and fluid-only errors are $4.77/16.43\%$. Table~\ref{tab:literature-and-locked} separately identifies the published results under the authors' sensor protocols.

\begingroup
\makeatletter
\setlength{\@fptop}{0pt}
\setlength{\@fpsep}{10pt}
\setlength{\@fpbot}{0pt plus 1fil}
\makeatother
\begin{table}[!htbp]
\centering
\caption{Darcy errors under operator and tuning controls, in unscaled units. Forward error is relative $L^2$ after the common solve. Inverse columns report the fraction of misclassified cells and the coefficient relative $L^2$ error. All entries score the 200 test problems 500--699. For the middle block, problems 340--371 were the 32 development cases. The development metric was mean solved error forward and mean cell misclassification inverse. Each method had eight candidates per direction.}
\label{tab:supp-darcy}
\apodcomparisonsetup
\setlength{\tabcolsep}{5pt}
\renewcommand{\arraystretch}{1.13}
\begin{tabularx}{\linewidth}{@{}>{\raggedright\arraybackslash}X*{3}{>{\centering\arraybackslash}p{59pt}}@{}}
\toprule
& \multicolumn{1}{c}{\apodtablehead{Forward}} & \multicolumn{2}{c}{\apodtablehead{Inverse}} \\
\cmidrule(lr){2-2}\cmidrule(l){3-4}
\apodtablehead{Sampler} & \multicolumn{1}{c}{\apodtablehead{Rel. $L^2$}} & \multicolumn{1}{c}{\apodtablehead{Cell error}} & \multicolumn{1}{c}{\apodtablehead{Coeff. $L^2$}}\\
\midrule
$R$ (released settings) & 0.0281 & 0.0795 & 0.338 \\
Released, PDE weight zero & 0.0276 & 0.0795 & 0.338 \\
$R_{\rm C}$ (corrected residual at released weight) & \multicolumn{3}{c}{Diverged on $200/200$ in each direction} \\
\addlinespace[3pt]
$R_{\rm CT}$ ($R_{\rm C}$ tuned) & 0.0276 & 0.0795 & 0.338 \\
Adjusted $R$ (released operator) & 0.0281 & 0.0655 & 0.397 \\
Darcy-specific APOD & 0.0292 & 0.0755 & 0.430 \\
DDNM-adapted (tuned) & 0.0779 & 0.476 & 0.696 \\
\addlinespace[3pt]
Uncorrected APOD (full study) & 0.0259 & 0.0519 & 0.228 \\
$A_4$ (full study) & 0.0259 & 0.0520 & 0.228 \\
\bottomrule
\end{tabularx}
\par\smallskip
\parbox{\linewidth}{\apodtablenote The four methods use the same number of candidates. Their parameter ranges and GPU times differ. Full-study APOD uses a separately selected configuration.}
\end{table}

\begin{table}[!htbp]
\centering
\caption{Mean target errors on common masks, in unscaled units. Darcy inverse reports the fraction of misclassified cells. Other tasks report relative $L^2$ error. Non-bounded forward scores follow the common solver, periodic inverse precedes refinement and bounded flow uses the full grid. Each non-bounded direction has 200 problems and each bounded direction has 428 masks on two scenes.}
\label{tab:supp-external}
\apodcomparisonsetup
\setlength{\tabcolsep}{4pt}
\renewcommand{\arraystretch}{1.13}
\begin{tabular*}{\linewidth}{@{\extracolsep{\fill}}lccrrr@{}}
\toprule
\multicolumn{6}{@{}l}{\textbf{(a) External samplers and paired diffusion controls}}\\
& \multicolumn{4}{c}{\apodtablehead{Released DiffusionPDE prior}} & \apodtablehead{Own prior}\\
\cmidrule(lr){2-5}\cmidrule(l){6-6}
\apodtablehead{Task} & \apodtablehead{$R$} & \apodtablehead{$A_4$} & \apodtablehead{DDNM, 100} & \apodtablehead{DDNM, 2,000} & \apodtablehead{FunDPS}\\
\midrule
Darcy fwd & 0.0281 & 0.0259 & 0.255 & 0.0779 & 0.0290\\
Darcy inv & 0.0785\textsuperscript{a} & 0.0514\textsuperscript{a} & 0.491 & 0.476 & 0.0978\textsuperscript{a}\\
\addlinespace[2pt]
Poisson fwd & 0.0223 & 0.0220 & 0.689 & 0.0320 & 0.0639\\
Poisson inv & 0.180 & 0.139 & 0.930 & 0.384 & 0.262\\
\addlinespace[2pt]
Helmholtz fwd & 0.0228 & 0.0231 & 0.653 & 0.0386 & 0.0530\\
Helmholtz inv & 0.182 & 0.167 & 0.929 & 0.403 & 0.308\textsuperscript{b}\\
\addlinespace[2pt]
Periodic fwd & 0.0332 & 0.0323 & 0.651 & 0.0508 & 0.0588\\
Periodic inv & 0.0998 & 0.0930 & 0.898 & 0.191 & 0.277\textsuperscript{b}\\
\addlinespace[2pt]
Bounded fwd & 0.0272 & 0.0182 & 0.646 & 0.241 & 0.0479\\
Bounded inv & 0.0261 & 0.0164 & 0.629 & 0.187 & 0.166\\
\bottomrule
\end{tabular*}
\par\vspace{6pt}
\noindent\makebox[\linewidth][l]{\textbf{(b) DAPS and Trust: released DiffusionPDE prior}}
\par\nobreak\vspace{3pt}
\noindent\makebox[\linewidth][l]{%
\begin{tabular}{@{}l@{\hspace{30pt}}cc@{}}
\toprule
\apodtablehead{Task} & \apodtablehead{DAPS} & \apodtablehead{Trust} \\
\midrule
Poisson inv & 0.804 & 0.176 \\
Periodic inv & 0.739 & 0.0981 \\
\bottomrule
\end{tabular}}

\par\vspace{4pt}
\begin{minipage}{\linewidth}
\apodtablenote\raggedright
\textsuperscript{a}In Darcy inverse, three non-finite FunDPS outputs leave 197 matched cases for $R$, APOD and FunDPS. Nine finite FunDPS outputs came from batches that stopped early. On the 188 completed cases its mean is 0.0961 and $R$'s is 0.0758. DDNM uses all 200.
\textsuperscript{b}Zero-loss handling for the empty channel gives 200 finite results in both directions. With the native two-channel masks and zero weight on the unobserved channel, the corresponding means are 0.309 and 0.277.
\end{minipage}
\end{table}

\clearpage
\endgroup

\subsection{Schedule-transplant inference cost}
\label{app:schedule-cost}
$R+Z$ retains $R$'s $3{,}999$ denoiser evaluations and $2{,}000$ backward passes per four-problem run. Recorded costs are $76.0$--$77.2$ allocated GPU-seconds per problem with three concurrent workers per Blackwell GPU (Table~\ref{tab:supp-time}). Table~\ref{tab:cost} gives times by device and workload. Table~\ref{tab:supp-steps} gives the Darcy step-count comparison.

\begin{table}[!htbp]
\centering
\caption{Darcy errors and inference costs on problems $500$--$563$. Forward error is relative $L^2$ after the common solve. Inverse error is the fraction of misclassified cells. Both errors are reported as dimensionless fractions. Parentheses give GPU-seconds per problem with three concurrent workers per GPU. $R_{\rm CT}$ uses the tuned generator-consistent residual.}
\label{tab:supp-steps}
\apodcomparisonsetup
\small
\setlength{\tabcolsep}{3pt}
\renewcommand{\arraystretch}{1.13}
\newcommand{\apodpair}[2]{%
  {\renewcommand{\arraystretch}{1}%
   \begin{tabular}[t]{@{}c@{}}\strut#1\\\strut#2\end{tabular}}}
\begin{tabularx}{\linewidth}{@{}r>{\centering\arraybackslash}X>{\centering\arraybackslash}X>{\centering\arraybackslash}X>{\centering\arraybackslash}X>{\centering\arraybackslash}X>{\centering\arraybackslash}X>{\centering\arraybackslash}X@{}}
\toprule
& \multicolumn{4}{c}{\apodtablehead{Forward error (allocated GPU-s)}} & \multicolumn{3}{c}{\apodtablehead{Inverse error (allocated GPU-s)}} \\
\cmidrule(lr){2-5}\cmidrule(l){6-8}
\apodtablehead{Steps} & \apodtablehead{$R$} & \apodtablehead{$A_4$} & \apodtablehead{$R_{\rm CT}$} & \apodtablehead{DDNM} & \apodtablehead{$R$} & \apodtablehead{$A_4$} & \apodtablehead{DDNM}\\
\midrule
250 & \apodpair{0.0892}{(7.6)} & \apodpair{0.0294}{(13.6)} & \apodpair{0.0892}{(9.6)} & \apodpair{0.196}{(2.2)} & \apodpair{0.315}{(7.4)} & \apodpair{0.155}{(14.3)} & \apodpair{0.478}{(2.3)}\\[3pt]
500 & \apodpair{0.0411}{(15.3)} & \apodpair{0.0279}{(26.8)} & \apodpair{0.0412}{(19.2)} & \apodpair{0.154}{(4.3)} & \apodpair{0.225}{(16.0)} & \apodpair{0.0957}{(29.2)} & \apodpair{0.482}{(4.5)}\\[3pt]
1000 & \apodpair{0.0316}{(31.1)} & \apodpair{0.0280}{(50.0)} & \apodpair{0.0316}{(38.5)} & \apodpair{0.113}{(8.8)} & \apodpair{0.143}{(31.4)} & \apodpair{0.0664}{(53.0)} & \apodpair{0.492}{(8.8)}\\[3pt]
2000 & \apodpair{0.0302}{(66.9)} & \apodpair{0.0280}{(111.9)} & \apodpair{0.0301}{(77.1)} & \apodpair{0.0759}{(17.8)} & \apodpair{0.0843}{(68.1)} & \apodpair{0.0537}{(119.5)} & \apodpair{0.457}{(17.7)}\\[3pt]
\bottomrule
\end{tabularx}
\end{table}

\begin{table}[!htbp]
\centering
\caption{\textbf{Schedule and anchoring costs on a shared GPU.} Times are arithmetic means over four-problem batches on one NVIDIA RTX PRO 6000 Blackwell Server Edition with three concurrent workers (PyTorch 2.9.1, CUDA 13.0). Allocated GPU-seconds per problem divide batch wall time by twelve (four problems times three workers). Table~\ref{tab:cost} divides by four and takes a median on a separate population.}
\label{tab:supp-time}
\apodcomparisonsetup
\begin{tabular}{@{}lrrrr@{}}
\toprule
& \multicolumn{2}{c}{Schedule transplant} & \multicolumn{2}{c}{Transplant with anchoring}\\
\cmidrule(lr){2-3}\cmidrule(l){4-5}
Task & GPU-s/problem & Min/batch & GPU-s/problem & Min/batch\\
\midrule
Darcy fwd. & 76.4 & 15.3 & 94.9 & 19.0\\
Darcy inv. & 76.2 & 15.2 & 94.6 & 18.9\\
Poisson fwd. & 77.1 & 15.4 & 95.3 & 19.1\\
Poisson inv. & 77.0 & 15.4 & 95.3 & 19.1\\
Helmholtz fwd. & 77.0 & 15.4 & 94.9 & 19.0\\
Helmholtz inv. & 77.2 & 15.4 & 95.0 & 19.0\\
Periodic NS fwd. & 76.2 & 15.2 & 94.5 & 18.9\\
Periodic NS inv. & 76.0 & 15.2 & 94.5 & 18.9\\
Bounded NS fwd. & 76.3 & 15.3 & 94.2 & 18.8\\
Bounded NS inv. & 76.4 & 15.3 & 94.1 & 18.8\\
\bottomrule
\end{tabular}
\par\smallskip
\parbox{.94\linewidth}{\apodtablenote Each non-bounded direction has 50 batches per arm and each bounded direction has 107 distinct four-mask batches. A repeat of the first bounded forward batch is excluded from the anchoring mean. Both arms retain released PDE guidance. Times include setup, sampling, scoring and any forward solve. The 50 full-APOD periodic inverse batches including refinement averaged 48.8 minutes, or 243.9 allocated GPU-s per problem.}
\end{table}

\FloatBarrier

\clearpage
\subsection{Where the rollout enters the sampler}
\label{app:rollout-controls}

All methods in Table~\ref{tab:rollout-controls} observe the same 500 terminal vorticity values on each periodic inverse problem numbered $500$--$699$. They share the checkpoint, latent, observation schedule and terminal overwrite. The Anchored baseline differentiates the released terminal-field surrogate through the denoiser. Two controls replace this surrogate with the norm of the mismatch between the rolled-out initial field and predicted terminal field, retaining the released normalization, look-ahead and timing. One uses the released physical weight. The other multiplies it by $0.106518$. To obtain this multiplier, we evaluated both unit-weight losses on the Anchored baseline trajectories for development problems $420$--$439$. At each active step $i=1601,\ldots,1999$, we divided the Euclidean norm of the terminal-surrogate gradient by the corresponding rollout-gradient norm, both taken with respect to the incoming noisy state $z_i$ through the same raw prediction, using the current denoised prediction at the terminal step. We fixed the multiplier before testing using the median rule over the $20\times399=7{,}980$ ratios. Each control evaluates the rollout at the same 399 steps.

APOD uses the same evolution operator in a squared energy on a detached field estimate. It projects the gradient onto free coordinates and integrates with the resulting estimate. The two orders differ only in whether the estimate used to evaluate that correction has already been anchored. In the before-anchor arm the integrator receives the corrected estimate after applying the usual anchor. Each sampler's inferred initial vorticity also undergoes the common refinement. For the correction-off comparison, four fields (problems 652--655) were regenerated on the same GPU type as the other runs before refinement.

\begin{table}[H]
\centering
\caption{\textbf{Rollout controls for periodic inverse flow.} Means are initial-vorticity errors in percent. Differences are first minus second in percentage points, with paired $95\%$ intervals over problems $500$--$699$.}
\label{tab:rollout-controls}
\apodcomparisonsetup
\small
\renewcommand{\arraystretch}{1.14}
\begin{tabular*}{\linewidth}{@{\extracolsep{\fill}}lrr@{}}
\toprule
\apodtablehead{Physical update} & \apodtablehead{Sampled} & \apodtablehead{Refined}\\
\midrule
Correction off (Uncorrected APOD) & 9.629 & 6.746\\
Released surrogate (Anchored baseline) & 9.611 & 6.746\\
Raw-path rollout, released weight & 9.597 & 6.737\\
Raw-path rollout, gradient-matched weight & 9.626 & 6.749\\
Projected rollout before anchor & 9.274 & 6.509\\
Projected rollout after anchor (full APOD) & 9.301 & 6.534\\
\midrule
\apodtablehead{Paired difference} & \apodtablehead{Sampled} & \apodtablehead{Refined}\\
\midrule
Raw rollout, released weight $-$ surrogate & $-0.014\;[-0.043,0.014]$ & $-0.009\;[-0.039,0.023]$\\
Raw rollout, matched weight $-$ surrogate & $+0.015\;[-0.015,0.044]$ & $+0.003\;[-0.030,0.036]$\\
Full APOD $-$ raw rollout, released weight & $-0.296\;[-0.329,-0.262]$ & $-0.203\;[-0.231,-0.174]$\\
Full APOD $-$ raw rollout, matched weight & $-0.325\;[-0.359,-0.290]$ & $-0.215\;[-0.244,-0.186]$\\
Projected after $-$ before anchor & $+0.027\;[0.001,0.054]$ & $+0.025\;[-0.007,0.057]$\\
\bottomrule
\end{tabular*}
\end{table}

Full APOD improves sampled error over the two raw-path rollout controls on 182 and 190 of the 200 problems, respectively. A second cohort (problems $700$--$899$) gives an after-minus-before difference of $+0.031$ points ($[0.004,0.058]$) at sampling and $+0.026$ ($[-0.003,0.056]$) after refinement. Correcting first gives the lower sampled mean in both cohorts.

On problems $700$--$899$, the noise gate admitted 272,400 of 799,800 denoiser estimates in each order. Every admitted estimate exceeded the energy threshold. The displacement cap shortened $1.99\%$ of the after-anchor steps and $10.01\%$ of the before-anchor steps. Every search accepted a step. Backtracking shortened 104 of the 272,400 before-anchor searches and none of the after-anchor searches. These counts measure how often a safeguard acts. Table~\ref{tab:ablation} compares endpoint errors when safeguards are removed.

\clearpage
\subsection{Forward solves and inverse initialization}
\label{app:solver-controls}

\begin{table}[H]
\centering
\caption{\textbf{Predicting the forward solution from 500 input observations.} Every inferred input enters the same task solver. Means are percentages on 1,000 problems per task. The last column gives interpolation minus APOD in percentage points and its paired $95\%$ interval.}
\label{tab:solver-controls}
\apodcomparisonsetup
\small
\renewcommand{\arraystretch}{1.14}
\begin{tabular*}{\linewidth}{@{\extracolsep{\fill}}llrrrr@{}}
\toprule
\apodtablehead{Task} & \apodtablehead{Interpolant} & \apodtablehead{Interp.} & \apodtablehead{Released} & \apodtablehead{APOD} & \apodtablehead{Difference [95\% interval]}\\
\midrule
Darcy & Nearest & 2.440 & 2.717 & 2.502 & $-0.062\;[-0.097,-0.027]$\\
Periodic flow & Cubic & 2.594 & 3.208 & 3.127 & $-0.533\;[-0.558,-0.509]$\\
Poisson & Cubic & 1.852 & 2.252 & 2.207 & $-0.355\;[-0.408,-0.302]$\\
Helmholtz & Cubic & 2.000 & 2.253 & 2.219 & $-0.220\;[-0.279,-0.162]$\\
\bottomrule
\end{tabular*}
\end{table}

We used the interpolants selected on development data for Table~\ref{tab:literature-and-locked}(d). Each paired comparison in Table~\ref{tab:solver-controls} uses one prediction per method and problem. The ordering persists after excluding previously used indices, leaving 791 Darcy and periodic problems and 871 Poisson and Helmholtz problems per task. In Poisson, a spectral diagnostic on 200 saved response pairs groups the interior Dirichlet eigenmodes by eigenvalue. For $n_{\rm int}=126$ interior nodes per side and spacing $h=1/127$, the six band boundaries are $4h^{-2}\sin^2(\pi k/[2(n_{\rm int}+1)])$ at mode indices $k=2,4,8,16,32,64$. The band shares in Section~\ref{sec:discussion} average the fraction of each problem's interior squared response error.

\paragraph{Inverting terminal measurements without a diffusion model.}
We minimize the same periodic terminal-sensor objective as in Section~\ref{sec:cost} with the same Adam optimizer and no regularization. We start once from zero, once from a periodic cubic interpolant of the terminal readings and once from that interpolant smoothed by a periodic Gaussian with standard deviation two grid cells. After 1,000 steps their mean errors are $16.392\%$, $10.256\%$ and $10.346\%$. At 5,086 steps the interpolated start reaches $7.879\%$. This matches 4,086 forward rollouts in APOD sampling and 1,000 in refinement. In each of 1,362 updates, Algorithm~\ref{alg:local-corrector} evaluates the reference, evaluates and accepts the first trial, then runs the simulator once more on the assembled output. This gradient-free third evaluation records any positive violation of the sufficient-decrease inequality after acceptance. The count excludes backward work and internal recomputation. At 6,128 steps the three errors are $10.676\%$, $7.621\%$ and $7.662\%$. The single interpolated start costs about 252 allocated GPU-seconds per problem, compared with about 255 for APOD sampling and refinement in the timing study. Refined APOD has lower error on 197 of the 200 paired cases. The mean difference, interpolated start minus refined APOD, is $1.087$ points ($95\%$ interval $[1.019,1.156]$).

\paragraph{Refining one draw or averaging several.}
After identical 1,000-step refinement on problems $0$--$999$, released minus APOD is $0.380$ percentage points ($[0.357,0.401]$), with lower APOD error on 893 problems. The original sampled gap was $0.574$ points ($[0.517,0.618]$). Released fields for cases $0$--$319$ were regenerated with the same sampler settings and initial seeds. The refined gaps on these 320 cases and the other 680 are $0.362$ and $0.388$ points, respectively.

A separate allocation study on problems $900$--$999$ compares one APOD draw with three draws each from $R$ and $R+Z$. For problem $j$, all draws use the same 500 terminal sensors with mask seed $20{,}261{,}128+j$. The latent seed is $20{,}261{,}128+j+10^6 k$, with $k=0,1,2$ for each ensemble and $k=0$ for APOD. The development-selected APOD uses 2,000 steps, $\rho_{\rm pde}=4$ and $\zeta_0=0.5$. Each ensemble member uses 1,785 steps. The observation and PDE weights are multiplied by $g(2000/1785)$ relative to the single-draw configuration, with $g=2$ for $R$ and $g=1$ for $R+Z$.

For each ensemble we average the decoded initial and terminal vorticity fields at sampler exit, before observation overwrite, by summing in float64 in draw order, dividing by three and casting back to the sample dtype. The sampled score uses the initial field of this mean. For refinement, we overwrite the terminal sensors in each arm's estimate and run the common 1,000-step refinement once from its initial field. The mean sampled errors for APOD, $R$ and $R+Z$ are $9.339\%$, $7.759\%$ and $8.430\%$, respectively. The refined means are $6.564\%$, $5.547\%$ and $5.784\%$. Sampling takes $213.1$, $200.3$ and $201.1$ allocated GPU-seconds per problem. Both ensembles fall below the planned $\pm5\%$ cost window for the single APOD draw.

\FloatBarrier
\endgroup
\section{Numerical calibration coefficients}
\label{app:calibration-values}
Table~\ref{tab:calibration-values} gives the coefficients in equation~\eqref{eq:floor} at their stored decimal precision. Between the listed noise levels, use the log-linear interpolation in Appendix~\ref{app:calibration}. For the periodic tasks the same reference discrepancy enters both thresholds, but the measured response to noise depends on which field is observed.
The residual normalizations in Appendix~\ref{app:numerical} are $c_r=1$ and $c_b=0.006743094120194937$ for Darcy and $c_\omega=0.26369256956080905\,\mathrm{s}^{-1}$ for periodic flow. For Poisson, $(c_f,c_u)=(0.2212795488345283,0.002911899678562129)$. For Helmholtz the corresponding pair is $(0.2447438812240595,0.0029264037481429982)$.
\begin{table}[!htbp]
\centering
\caption{\textbf{Calibration coefficients used in the sampler.} The row marked $c_{\rm disc}$ gives the reference discrepancy. Each noise row gives $c_{\rm unc}(\sigma)$ at the indicated $\sigma$. In both bounded-flow directions all coefficients are zero.}
\label{tab:calibration-values}
\footnotesize
\setlength{\tabcolsep}{4pt}
\renewcommand{\arraystretch}{0.99}
\begin{tabular*}{\linewidth}{@{\extracolsep{\fill}}llrr@{}}
\toprule
Equation & Scale or $\sigma$ & Forward & Inverse\\
\midrule
Darcy & $c_{\rm disc}$ & $1.6664707627950863\times 10^{-24}$ & $1.6664707627950863\times 10^{-24}$\\
 & $0.002$ & $11.807708470226203$ & $11.676271714205775$\\
 & $0.01$ & $12.506232830468901$ & $13.694184167897589$\\
 & $0.05$ & $17.55011057759091$ & $22.009372658664685$\\
 & $0.2$ & $60.97712925727224$ & $81.7411413709861$\\
 & $1$ & $848.5669824210553$ & $918.2615281813462$\\
 & $4$ & $466.9871614672335$ & $850.9459895258683$\\
 & $16$ & $1036.8982146827327$ & $8508.72139694008$\\
 & $80$ & $5194.114619170456$ & $32021.349271001982$\\
\addlinespace[4pt]
Poisson & $c_{\rm disc}$ & $9.622987220332759\times 10^{-27}$ & $9.622987220332759\times 10^{-27}$\\
 & $0.002$ & $1.2644825877602168$ & $1.2624275412643895$\\
 & $0.01$ & $2.118125866792019$ & $2.2099661667826447$\\
 & $0.05$ & $8.526429708962581$ & $9.67710375169834$\\
 & $0.2$ & $17.03112194085805$ & $36.33072289176916$\\
 & $1$ & $89.36088516441555$ & $492.53571024781223$\\
 & $4$ & $74.2402253897888$ & $3241.947571508823$\\
 & $16$ & $167.4948072246697$ & $11604.52410937879$\\
 & $80$ & $943.8292186682634$ & $19278.559915257687$\\
\addlinespace[4pt]
Helmholtz & $c_{\rm disc}$ & $5.550561034744926\times 10^{-27}$ & $5.550561034744926\times 10^{-27}$\\
 & $0.002$ & $6.29422243112791$ & $6.119945330475593$\\
 & $0.01$ & $14.289397057924408$ & $14.108119416946895$\\
 & $0.05$ & $20.526231005541348$ & $21.47191738710508$\\
 & $0.2$ & $39.030739279091236$ & $57.29483403219206$\\
 & $1$ & $276.18985483628126$ & $617.4674148623944$\\
 & $4$ & $189.8475633338179$ & $3868.42361532689$\\
 & $16$ & $4344.251078684469$ & $13679.756035466977$\\
 & $80$ & $11622.15722294851$ & $32105.890584814486$\\
\addlinespace[4pt]
Periodic NS & $c_{\rm disc}$ & $2.2353581894554296\times 10^{-7}$ & $2.2353581894554296\times 10^{-7}$\\
 & $0.002$ & $2.0012411079387375\times 10^{-6}$ & $1.954049873252818\times 10^{-6}$\\
 & $0.01$ & $1.4467591835042114\times 10^{-5}$ & $1.4288213810409798\times 10^{-5}$\\
 & $0.05$ & $5.791158027672397\times 10^{-5}$ & $6.034566520000525\times 10^{-5}$\\
 & $0.2$ & $0.00011008509702432136$ & $0.0001438221798430351$\\
 & $1$ & $0.00017536386634221988$ & $0.0006819473203306241$\\
 & $4$ & $0.00047684075391764925$ & $0.0034952341788876714$\\
 & $16$ & $0.0011501162818380018$ & $0.012175566785619249$\\
 & $80$ & $0.003258148527046699$ & $0.01721554322589914$\\
\bottomrule
\end{tabular*}
\end{table}

\end{document}